\documentclass[%
 preprint,superscriptaddress,
nofootinbib,
nobibnotes,
 amsmath,amssymb,
 aps,
 prl,
floatfix,
]{revtex4-2}

\usepackage{mathtools}

\usepackage{graphicx}
\usepackage[T1]{fontenc}
\usepackage{tgtermes}
\usepackage{dcolumn}
\usepackage{bm}
\usepackage{physics2}
\usepackage{fixdif, derivative}
\usephysicsmodule{ab}

\newcommand{\Tr}{\operatorname{Tr}}
\newcommand{\dd}{\mathrm d}

\makeatletter
\providecommand\Call@AfterLastShipout{}
\providecommand\do@check@aux{}
\makeatother

\newcommand{\diag}{\operatorname{diag}}
\newcommand{\ii}{\mathrm i}
\newcommand{\E}{\mathbb E}
\newcommand{\st}{\mathrm{st}}
\newcommand{\fp}{\mathrm{fp}}
\newcommand{\extr}{\operatorname*{extr}}
\usepackage{etoolbox}
\makeatletter
\patchcmd{\frontmatter@abstract@produce}{\preprintsty@sw}{\@secondoftwo}{}{\errmessage{REVTeX abstract patch failed}}
\makeatother
\begin{document}
\let\originaladdcontentsline\addcontentsline
\renewcommand{\addcontentsline}[3]{}

\title{Counting Fixed Points in Partially Symmetric Randomly Coupled Dynamics: A Replica Approach}

\author{Shuta Takeuchi}
\email{takesyu1928@g.ecc.u-tokyo.ac.jp}
 \affiliation{Department of Physics, The University of Tokyo, 7-3-1 Hongo, Tokyo 113-0033, Japan}
\author{Takashi Takahashi}
 \email{takashi-takahashi@g.ecc.u-tokyo.ac.jp}
\affiliation{
 Institute for Physics of Intelligence, The University of Tokyo, 7-3-1 Hongo, Tokyo 113-0033, Japan
}
\author{Yoshiyuki Kabashima}
\email{kaba@phys.s.u-tokyo.ac.jp}
\affiliation{
 Institute for Physics of Intelligence, The University of Tokyo, 7-3-1 Hongo, Tokyo 113-0033, Japan
}
\affiliation{Trans-Scale Quantum Science Institute, The University of Tokyo, 7-3-1 Hongo, Tokyo 113-0033, Japan}

\date{\today}

\begin{abstract}
We count all and stable fixed points in random recurrent neural networks characterized by coupling strength and correlations between reciprocal couplings. Assuming self-averaging of the Jacobian log-determinant, we combine the Kac--Rice formula and the replica method to derive the growth exponent of the mean fixed-point count. For nonnegative correlations, we count stable fixed points by fixing the Jacobian spectral edge; for negative correlations, a conditional bound excludes their exponential growth. Fixed points can be exponentially numerous even when stable ones are not.
\end{abstract}

\maketitle
\clearpage

\textit{Introduction}---%
Many real-world systems are high-dimensional and nonlinear. In the brain, ecosystems, economic and social systems, and artificial neural networks, interactions among many components give rise to complex collective phenomena~\cite{Bullmore2009,Schneidman2006,MAY1972,10.1257/aer.20130456,LeCun2015}. Understanding how such macroscopic behavior emerges from these interactions is a central problem.

Recurrent neural networks with random couplings (random RNNs) are a paradigmatic model of such systems~\cite{4309193,PhysRevLett.61.259}. Depending on the coupling strength and symmetry, random RNNs exhibit behaviors ranging from stationary states to chaos~\cite{PhysRevLett.61.259}. These networks have been studied using dynamical mean-field theory~\cite{PhysRevLett.61.259,PhysRevE.98.062120}, Lyapunov exponents~\cite{PhysRevE.98.062120,PhysRevResearch.5.043044}, and fixed-point analysis~\cite{PhysRevLett.110.118101,PhysRevResearch.7.023203,yang2026relationshipequilibriadynamicslarge}. Previous studies have examined how coupling symmetry and structure affect network dynamics~\cite{PhysRevLett.114.088101,PhysRevE.97.062314,rgjj-v32k}.

Fixed-point analysis characterizes the static structure of the state space.
Fixed points are stationary states of the dynamics.
Trajectories can converge to stable fixed points,
and unstable fixed points can still organize the flow.
Thus, the total number of fixed points characterizes the structural complexity of the state space,
whereas the number of stable fixed points quantifies how many states the system can converge to.

In high-dimensional random systems, the number of fixed points can grow exponentially with the system size $N$,
$\mathcal{N}_{\mathrm{fp}}\sim\exp(N\Sigma_{\mathrm{fp}})$.
The exponential growth rate $\Sigma_{\mathrm{fp}}$, called the complexity~\cite{Bray_1980}, is a fundamental quantity that characterizes the fixed-point structure of high-dimensional systems.

The extent to which the fixed-point structure of random RNNs is understood depends on the statistics of their couplings. The random RNN considered here is characterized by the coupling strength $g\geq0$ and the correlation $\tau\in[-1,1]$ between the two reciprocal couplings linking each pair of neurons: $\tau=1$, $0$, and $-1$ correspond to fully symmetric, independent, and fully antisymmetric couplings, respectively, and intermediate values to partially symmetric couplings. For $\tau=0$, the total fixed-point complexity has been analyzed~\cite{PhysRevLett.110.118101,PhysRevResearch.7.023203,yang2026relationshipequilibriadynamicslarge}. More recently, the total fixed-point complexity of networks with partially symmetric couplings has been analyzed near $g=1/(1+\tau)$, where the quiescent state $\bm x=\bm 0$ becomes unstable for a $\tanh$ activation~\cite{rgjj-v32k}.
However, a unified analysis of the total number of fixed points for general $g$ and $\tau$ has been lacking. Counting the linearly stable fixed points of partially symmetric random RNNs is even more difficult and remains an open problem.

The main technical obstacle lies in the analytical treatment of the Kac--Rice formula~\cite{bams/1183505112,6771565,azaisLevelSetsExtrema2009}, which counts the solutions of the fixed-point equations. In this formula, the absolute value of the Jacobian determinant at each fixed point appears together with the fixed-point condition. This absolute value is difficult to express in the exponential form needed for disorder averaging. The analytical treatment is further complicated by the structure of the Jacobian, which depends on the activation function and the random couplings. Various approaches have been developed to address this difficulty, including evaluations based on random matrix theory~\cite{PhysRevLett.92.240601,doi:10.1073/pnas.1601136113,doi:10.1073/pnas.2023719118,https://doi.org/10.1002/cpa.22146} and supersymmetric representations~\cite{PhysRevE.68.061103,kentdobias2026stationarypointcomplexityminimal}. Their applicability, however, depends on the symmetry and random-matrix structure of the Jacobian. In non-gradient random dynamics, total and stable equilibria have been counted when the Jacobian statistics are independent of the configuration~\cite{doi:10.1073/pnas.1601136113,doi:10.1073/pnas.2023719118}. In partially symmetric random RNNs, by contrast, the Jacobian depends on the fixed-point configuration through $\phi'(x_i)$, so these methods do not apply directly. Moreover, counting stable fixed points requires imposing a stability condition on the spectrum of the Jacobian in addition to evaluating the absolute value of its determinant. Since the Jacobian of a partially symmetric random RNN is asymmetric and can have complex eigenvalues, imposing this condition is itself nontrivial.

In this Letter, we propose an approach to address these two open problems. First, inspired by the Bray--Moore analysis of the number of metastable states in spin glasses
\cite{Bray_1980} and by the fixed-point counting for random RNNs by Stubenrauch \textit{et al.}
\cite{PhysRevResearch.7.023203}, we assume that the normalized logarithm of the absolute Jacobian determinant is self-averaging, i.e., that its fluctuations vanish as $N\to\infty$, and use the replica method to construct a framework for analyzing the total fixed-point complexity of partially symmetric random RNNs over the entire range $-1\leq\tau\leq1$.
Second, to count stable fixed points, we introduce a Kac--Rice formula that specifies the spectral support of the Jacobian rather than its individual eigenvalues, and we evaluate the stable fixed-point complexity directly for $0\leq\tau\leq1$.

At $\tau=-1$, the stable fixed-point complexity vanishes exactly. For $-1<\tau<0$, we derive the upper bound $\Sigma_{\mathrm{st}}\leq0$ under an additional self-averaging-type assumption at stable fixed points. At $\tau=0$, our expressions for the total complexity reduce to the known Kac--Rice results for independent couplings~\cite{PhysRevLett.110.118101,PhysRevResearch.7.023203}, and the stable fixed-point complexity is nonpositive. At $\tau=1$, where an energy function exists, our saddle-point equations for all and stable fixed points coincide with those of the annealed energy-landscape calculation based on Ref.~\cite{PhysRevX.14.031054} (see Secs.~E.1 and E.3 of the Supplemental Material).
We further show that the phase diagram in the $(g,\tau)$ plane consists of three regions: neither the total nor the stable fixed points are exponentially numerous, only the total ones are, or both are. In particular, the boundaries at which the two complexities become positive do not coincide in general.

\textit{Model}---%
We consider $N$ neurons whose states $\bm x = (x_1,\ldots,x_N)^\mathsf{T}\in \mathbb{R}^N$ obey the dynamics
\begin{align}
\label{eq:definition-of-RNN}
  \dot{x}_i = -x_i + \sum_{j = 1}^N J_{ij}\phi(x_j),\quad i = 1,\ldots,N,
\end{align}
where $\phi(x)$ is the activation function and $J_{ij}$ is the coupling from neuron $j$ to neuron $i$.

To study how the coupling symmetry affects the fixed-point structure,
we take the coupling matrix $J$ to be a partially symmetric Gaussian random matrix:
couplings of different neuron pairs are independent, and for $i\neq j$,
\begin{align}
\mathbb{E}_{J}[J_{ij}] &= 0,
&
\mathbb{E}_{J}[J_{ij}^{2}] &= \frac{g^{2}}{N},
&
\mathbb{E}_{J}[J_{ij}J_{ji}] &= \frac{\tau g^{2}}{N},
\end{align}
and $J_{ii}=0$.
Thus, $g \geq 0$ sets the typical magnitude of each coupling, $|J_{ij}|\sim g/\sqrt N$,
whereas $\tau\in[-1,1]$ is the correlation coefficient between the two couplings $J_{ij}$ and $J_{ji}$ linking the same pair of neurons.

Throughout this Letter, we assume that the activation function satisfies
$\phi\in C^1(\mathbb R)$ and $\phi'(x)\geq0$.
Additional conditions are stated where needed.

The fixed points $\bm{x}^*$ of Eq.~(\ref{eq:definition-of-RNN}) satisfy
\begin{align}
\label{eq:fixed-point-equation-of-RNN}
0
=
-x^*_i+\sum_{j=1}^{N}J_{ij}\phi(x^*_j),
\qquad
i=1,\ldots,N.
\end{align}

\textit{Kac--Rice formula}---%
To count the solutions of Eq.~(\ref{eq:fixed-point-equation-of-RNN}), we use the Kac--Rice formula.
We define the $i$th component of the vector field as
$F_i(\bm{x}):=-x_i+\sum_{j=1}^{N}J_{ij}\phi(x_j)$.
The Kac--Rice formula gives the total number of fixed points, $\mathcal{N}_{\mathrm{fp}}$, as
\begin{align}
\label{eq:Kac-Rice-formula-of-Random-RNN}
    \mathcal{N}_{\mathrm{fp}}
    =
    \int \dd \bm{x}\,
    \prod_{i=1}^{N}
    \delta\left(F_i(\bm{x})\right)
    \left|
        \det \mathcal{J}(\bm{x})
    \right|,
\end{align}
where $\mathcal{J}(\bm{x})$ is the Jacobian matrix of $\bm{F}(\bm{x})$,
with elements
\begin{align}
\label{eq:Jacobian-of-Random-RNN}
    \mathcal{J}_{ij}
    =
    \frac{\partial F_i}{\partial x_j}
    =
    -\delta_{ij}
    +
    J_{ij}\phi'(x_j).
\end{align}
The delta functions impose the fixed-point conditions, and the absolute value of the Jacobian determinant accounts for the change of volume under the map $\bm F$.

\textit{Annealed complexity}---%
Since the coupling matrix $J$ is random,
the number of fixed points $\mathcal{N}_{\mathrm{fp}}$ is also a random variable.
Because $\mathcal{N}_{\mathrm{fp}}$ scales exponentially with the system size $N$ in high-dimensional systems, we evaluate the annealed complexity
\begin{align}
\label{eq:annealed-complexity}
\Sigma_{\mathrm{fp}}
=
\lim_{N\to\infty}
\frac{1}{N}
\log
\mathbb{E}_{J}
\left[
\mathcal{N}_{\mathrm{fp}}
\right].
\end{align}
While the quenched complexity $\lim_{N\to \infty} N^{-1} {\mathbb E}_J [\log \mathcal{N}_{\mathrm{fp}}]$ characterizes the exponential growth rate of the number of fixed points in typical disorder realizations under the assumption of self-averaging, the annealed complexity characterizes that of the disorder-averaged number of fixed points. By Jensen's inequality, the annealed complexity provides an upper bound on the quenched complexity, and the two can differ, as shown for a model of non-reciprocal random dynamics~\cite{lacroixacheztoine2026typicalnumberstabilityequilibria}, reflecting the contribution of atypical disorder realizations. Importantly, the annealed complexity is of interest in its own right: a nonpositive annealed complexity rules out an exponential proliferation of fixed points with high probability, without requiring an evaluation of the quenched complexity.

\textit{Counting all fixed points}---%
We outline the calculation of $\mathcal{N}_{\mathrm{fp}}$.
Section~A of the Supplemental Material provides the detailed derivation.
To write Eq.~(\ref{eq:Kac-Rice-formula-of-Random-RNN}) in exponential form, we use the Fourier representation of the delta functions and exponentiate the Jacobian determinant, which gives
\begin{align}
\label{eq:Kac-Rice-exponential}
  \mathcal{N}_{\mathrm{fp}} &= \int \dd \bm{x}\int_{-i\infty}^{i\infty}\frac{\dd \hat{\bm{x}}}{(2\pi i)^N} \notag \\
  &\times\exp \ab(-\sum_i\hat{x}_i x_i + \sum_{i,j}J_{ij}\hat{x}_i\phi(x_j) + \log \ab|\det \mathcal{J}(\bm{x})|).
\end{align}
The main difficulty is the third term in the exponent, namely, the Jacobian determinant.
Because this term depends on $J$, it is correlated with the fixed-point constraint,
which complicates a naive disorder average.

By analogy with the free-energy density of spin glasses, which is known to be self-averaging, we assume that the normalized log-determinant of the Jacobian is self-averaging in the large-$N$ limit:
\begin{align}
\label{eq:self-averaging-assumption-of-det}
  \lim_{N\to\infty}
  \frac{1}{N}\log|\det\mathcal J(\bm x)|
  =
  \lim_{N\to\infty}
  \frac{1}{N}
  \mathbb E_J\left[
    \log|\det\mathcal J(\bm x)|
  \right].
\end{align}
The same assumption was made in a previous fixed-point analysis of random RNNs~\cite{PhysRevResearch.7.023203}.

Because $\bm x$ at a fixed point itself depends on $J$, examining sample-to-sample fluctuations at a fixed configuration does not validate this assumption within the Kac--Rice calculation, which includes the fixed-point constraint; a direct numerical test is therefore not straightforward.
Following Stubenrauch \textit{et al.}~\cite{PhysRevResearch.7.023203}, we instead examine the validity of the self-averaging assumption analytically within the replica method.
Specifically, we show that the fluctuations of the normalized log-determinant of the Jacobian
vanish in the large-$N$ limit
at the replica-symmetric saddle point at which different replicas are uncorrelated;
see Sec.~B of the Supplemental Material.

Since $\mathbb{E}_J\ab[\log \ab|\det \mathcal{J}(\bm{x})|]$ is difficult to compute directly, we rewrite it in a more tractable form. Using the identity $\ab|z| = \sqrt{z^2}$ and introducing a regularization term to obtain a Gaussian integral representation, we write $\ab|\det \mathcal{J}(\bm{x})| = \lim_{\epsilon \downarrow 0}\sqrt{\det (\mathcal{J}(\bm{x})^\mathsf{T}\mathcal{J}(\bm{x}) + \epsilon I)}$, which can be expressed as a Gaussian integral:
\begin{align}
  &\log \sqrt{\det (\mathcal{J}(\bm{x})^\mathsf{T}\mathcal{J}(\bm{x}) + \epsilon I)} \notag \\
   &=-\log \int \frac{\dd \bm{v}}{(\sqrt{2\pi})^N}\int_{-i\infty}^{i\infty}\frac{\dd \hat{\bm{v}}}{(i\sqrt{2\pi})^N} \notag \\
   &\qquad \qquad \times \exp \ab(\frac{1}{2} \hat{\bm{v}}^2 - \frac{\epsilon}{2}\bm{v}^2 + \hat{\bm{v}}^\mathsf{T}\mathcal{J}(\bm{x})\bm{v}).
\end{align}
Denoting the integral by $Z_{\mathcal{J},\epsilon}(\bm{x})$, the Jacobian part can be written as
$\mathbb{E}_J\ab[\log \ab|\det \mathcal{J}(\bm{x})|] = - \lim_{\epsilon \downarrow 0}\mathbb{E}_J\ab[\log Z_{\mathcal{J},\epsilon}(\bm{x})]$.
Since $Z_{\mathcal{J},\epsilon}(\bm{x})$ is an integral of an exponential, we compute the mean of its logarithm using the replica trick $\mathbb{E}_J\ab[\log Z_{\mathcal{J},\epsilon}(\bm{x})] = \lim_{n \to 0}(\mathbb{E}_J\ab[Z_{\mathcal{J},\epsilon}^n(\bm{x})] - 1)/n$~\cite{Kurchan_1991}.

After the Gaussian average,
the integral reduces for $N \to \infty$ to a saddle-point problem
for a finite number of order parameters.
For the fixed-point constraint, we introduce the order parameters
\begin{align}
Q_{\hat{x}}
&=
\frac{1}{N}\sum_i\mathbb{E}_J\ab[\ab<\hat{x}_i^2>_{\mathrm{KR}}],
Q_{\phi}
=
\frac{1}{N}\sum_i \mathbb{E}_J\ab[\ab<\phi(x_i)^2>_{\mathrm{KR}}],\notag \\
Q_{\hat{x}\phi}
&=
\frac{1}{N}\sum_i\mathbb{E}_J\ab[\ab<\hat{x}_i\phi(x_i)>_{\mathrm{KR}}],
\end{align}
where $\ab<A>_{\mathrm{KR}}=\int\dd\bm{x}\,A\prod_i\delta(F_i(\bm{x}))|\det\mathcal{J}(\bm{x})|/\mathbb{E}_J[\mathcal{N}_{\mathrm{fp}}]$ for a function $A$ of $\bm{x}$,
and averages involving $\hat{\bm{x}}$ are defined similarly with the integrand of Eq.~(\ref{eq:Kac-Rice-exponential}).
Normalizing by $\mathbb{E}_J[\mathcal{N}_{\mathrm{fp}}]$ reflects the annealed average:
$\mathbb{E}_J[\ab<A>_{\mathrm{KR}}]$ is the uniform average over fixed points pooled across realizations of $J$. $Q_{\phi}$ represents the dominant value of the
squared norm of the activations per neuron at fixed points, whereas $Q_{\hat{x}}$ and $Q_{\hat{x}\phi}$ are
order parameters associated with the conjugate variables $\hat{\bm{x}}$
introduced by the Fourier representation of the fixed-point constraint.

Using the replica-symmetric solution with vanishing inter-replica correlations for the Jacobian contribution,
we obtain, in the limit $\epsilon\downarrow0$,
two effective order parameters $G_R$ and $G_I$
(see Secs.~A.2 and A.4 of the Supplemental Material).

In terms of these order parameters, $\Sigma_{\mathrm{fp}}$ is given by
\begin{align}
\label{eq:all-fixed-point-complexity}
&\Sigma_{\mathrm{fp}}
= \underset{Q_{\hat{x}},Q_{\phi},Q_{\hat{x}\phi},G_R,G_I}{\operatorname{extr}} \notag \\
&\left\{
\frac{g^2}{2}
\left(
\tau G_R^2-Q_{\hat{x}}Q_{\phi}-\tau Q_{\hat{x}\phi}^2
\right)
-\frac{G_I}{2}
+\log I_{G_I}
\right\}.
\end{align}
The operator $\operatorname{extr}$ denotes extremization over the listed variables.
We define $D_{G_I}(x)$ and $I_{G_I}$ as follows.
\begin{align}
D_{G_I}(x)
=
\left(
1-\tau g^2G_R\phi'(x)
\right)^2
+
g^2G_I (\phi'(x))^2,
\end{align}
\begin{align}
I_{G_I}
=
&\int_{-\infty}^{\infty} \dd x
\frac{\sqrt{D_{G_I}(x)}}{\sqrt{2\pi g^2Q_{\phi}}} \notag \\
&\times \exp\left(
-\frac{
\left(x-\tau g^2Q_{\hat{x}\phi}\phi(x)\right)^2
}{2g^2Q_{\phi}}
+
\frac{g^2Q_{\hat{x}}\phi(x)^2}{2}
\right).
\end{align}

\textit{Counting stable fixed points}---%
A fixed point is linearly stable if every eigenvalue of its Jacobian has a negative real part.
The Jacobian is $\mathcal{J}(\bm{x})=-I+JD(\bm{x})$, where $D(\bm{x})=\operatorname{diag}\left(\phi'(x_1),\ldots,\phi'(x_N)\right)$.
Imposing this condition in the Kac--Rice formula gives the number of stable fixed points, but the resulting calculation is difficult.
Moreover, the typical behavior of the eigenvalues differs between negative and nonnegative $\tau$.
We therefore treat these two ranges separately.

We begin with negative $\tau$.
At $\tau=-1$, the stable fixed-point complexity vanishes exactly (see Sec.~E.2 of the Supplemental Material).
For $-1<\tau<0$, we bound the number of stable fixed points from above under a comparison assumption.
At a stable fixed point, $\det(I-JD)\leq\det(zI-JD)$ for $z>1$.
We use the decomposition in distribution $J\overset{\mathrm d}{=}A+\sqrt{1+\tau}\,Z$.
The antisymmetric Gaussian matrix $A$ accounts for the negative reciprocal correlation and has off-diagonal entry variance $|\tau|g^2/N$.
The matrix $Z$ is independent of $A$ and has the law of $J$ at $\tau=0$.
Since the entries of $Z$ are independent with zero mean and enter $\det(zI-JD)$ at most linearly, $Z$ drops out of the average at fixed $\bm{x}$:
$\mathbb{E}_J[\det(zI-JD(\bm{x}))]=\mathbb{E}_A[\det(zI-AD(\bm{x}))]$.
This does not hold for the logarithm, so we assume that at stable fixed points
$N^{-1}\log\det(zI-JD(\bm{x}))\simeq N^{-1}\mathbb{E}_A[\log\det(zI-AD(\bm{x}))]$.
This assumption is of self-averaging type in that the value for a single $J$ is replaced by an average over $A$;
it is distinct from Eq.~(\ref{eq:self-averaging-assumption-of-det}) and is tested numerically in Sec.~D.3 of the Supplemental Material.
Jensen's inequality, $\mathbb{E}_A[\log\det(zI-AD)]\leq\log\mathbb{E}_A[\det(zI-AD)]$, then bounds the Jacobian determinant by this averaged characteristic polynomial,
whose saddle-point action is nonpositive for $\tau<0$.
Hence, under this comparison assumption and provided that rare cases in which it fails contribute no positive complexity, $\Sigma_{\mathrm{st}}\leq0$ follows,
consistent with the nonpositive complexity at $\tau=0$ (see Secs.~D and E.1 of the Supplemental Material).

For $0\leq\tau\leq1$, we count stable fixed points by fixing the spectral edge.
Let $R$ denote the maximum real part over the limiting spectral support of $K(\bm{x})=JD(\bm{x})$.
We call $R$ the spectral edge and count fixed points with a prescribed value of $R$.
Since $\mathcal{J}=-I+K$, the largest real part of the Jacobian eigenvalues is $R-1$; hence, $R<1$ corresponds to stable fixed points.
Spectral-edge methods have also been used to count stable equilibria in non-gradient random dynamics with heterogeneous but configuration-independent relaxation rates~\cite{Lacroix-A-Chez-Toine_2022}; here, the edge depends on the fixed-point configuration through $\phi'(x_i)$.
In this range of $\tau$, the spectral edge lies on the real axis, as follows from previous work on random matrices with correlated reciprocal couplings~\cite{10.1214/22-AAP1886} and the properties of the fully symmetric limit (see Sec.~C.2 of the Supplemental Material); this is not guaranteed for $\tau<0$.

For each fixed-point configuration, we obtain the spectral edge $R$ of $K(\bm{x})=JD(\bm{x})$ from the extraspectral Dyson equation (EDE)~\cite{10.1214/22-AAP1886},
a self-consistent equation that characterizes the spectral support of non-Hermitian random matrices.
Applying the EDE to our model yields the following conditions for the spectral edge $R$:
\begin{align}
    &y \frac{1}{N}\sum_{i = 1}^N \frac{(\phi'(x_i))^2}
    {\left(1-y\phi'(x_i)\right)^2}
    =
    \tau \frac{1}{N}
    \sum_{i=1}^{N}
    \frac{\phi'(x_i)}{1-y\phi'(x_i)},
    \label{eq:EDE-y}
    \\
    &R
    =
    g\sqrt{\frac{1}{N}
    \sum_{i=1}^{N}
    \frac{(\phi'(x_i))^2}
    {\left(1-y\phi'(x_i)\right)^2}},
    \label{eq:EDE-R}
\end{align}
where the auxiliary variable $y$ is determined for each $\bm{x}$ by Eq.~(\ref{eq:EDE-y}). The physical solution of these nonlinear equations, continuously connected to $y=0$ as $R\to\infty$, satisfies $1-y\phi'(x_i)>0$ for $i=1,\ldots,N$, with $y>0$ for $0<\tau\leq1$ and $y=0$ for $\tau=0$; see Sec.~C.1 of the Supplemental Material.

Multiplying the integrand of Eq.~(\ref{eq:Kac-Rice-formula-of-Random-RNN}) by $\delta(R(\bm{x})-R)$, with $R(\bm{x})$ given by Eqs.~(\ref{eq:EDE-y}) and (\ref{eq:EDE-R}) and $y$ treated as an integration variable,
we obtain the number density $\mathcal{N}(R)$ of fixed points with spectral edge $R$ of $K(\bm{x})=JD(\bm{x})$ and its annealed complexity $\Sigma(R)$.

The number of stable fixed points is then $\mathcal{N}_{\mathrm{st}}=\int_0^1\dd R\,\mathcal{N}(R)$.
For $N \to \infty$, the saddle-point method gives
$\Sigma_{\mathrm{st}}=\sup_{0<R<1}\Sigma(R)$.

In principle, this maximization over $R$ should be carried out explicitly. However, in many high-dimensional random systems, the stable fixed-point complexity is known to be dominated by marginally stable states, for which the largest real part of the Jacobian eigenvalues approaches zero~\cite{PhysRevLett.92.087203,PhysRevB.74.134431,Biroli_2018}.
Motivated by this, we assume that
$\Sigma_{\mathrm{st}}=\lim_{R\uparrow1}\Sigma(R)=\Sigma(R = 1)$.
We confirmed this by numerically verifying that $\Sigma(R)$ increases monotonically on $0<R<1$ (see Sec.~C.4 of the Supplemental Material).

Evaluating $\Sigma(R = 1)$ explicitly, we obtain
\begin{align}
\label{eq:stable-fixed-point-complexity}
\Sigma_{\mathrm{st}}
&=
\sup_{y}
\underset{
Q_{\hat{x}},Q_{\phi},Q_{\hat{x}\phi},
G_R,G_I,\lambda_y,\lambda_R
}{\operatorname{extr}}
 \notag \\
 &\Bigg\{
\frac{g^2}{2}
\left(
\tau G_R^2
-
Q_{\hat{x}}Q_{\phi}
-
\tau Q_{\hat{x}\phi}^2
\right)
-\frac{G_I}{2}
-\frac{\lambda_R}{g^2}
+\log I_{G_I}^{(1)}(y)
\Bigg\},
\end{align}
with
\begin{align}
&I_{G_I}^{(1)}(y)
=
\int_{-\infty}^{\infty}
\dd x\,
\frac{\sqrt{D_{G_I}(x)}}{\sqrt{2\pi g^2Q_{\phi}}}
\Theta\left(1-y\phi'(x)\right) \notag \\
&\times \exp\Bigg(
-\frac{
\left(
x-\tau g^2Q_{\hat{x}\phi}\phi(x)
\right)^2
}{
2g^2Q_{\phi}
}
+
\frac{g^2Q_{\hat{x}}}{2}\phi(x)^2
\notag \\
&+
\lambda_y
\left\{
y\frac{(\phi'(x))^2}
{\left(1-y\phi'(x)\right)^2}
-
\tau\frac{\phi'(x)}
{1-y\phi'(x)}
\right\}
+
\lambda_R
\frac{(\phi'(x))^2}
{\left(1-y\phi'(x)\right)^2}
\Bigg),
\end{align}
where $\lambda_R$ and $\lambda_y$ are Lagrange multipliers that enforce the EDE conditions, and the supremum runs over physical EDE roots $y$, which are not fixed by stationarity.

\textit{Numerical validation}---%
We compare the theory with direct fixed-point searches in finite systems
with $\phi(x)=\tanh x$ and $g=3$
for $\tau=-1,-0.9,\ldots,1$.
For $N=8,16,32,64$, we averaged over $200$, $60$, $20$, and $10$ independent
realizations of $J$, respectively.
The stability of each fixed point was determined directly from the eigenvalues of its Jacobian.
Details are given in Sec.~F of the Supplemental Material.

\begin{figure}[htbp]
    \centering
    \includegraphics[width=0.72\columnwidth,height=0.48\textheight,keepaspectratio]{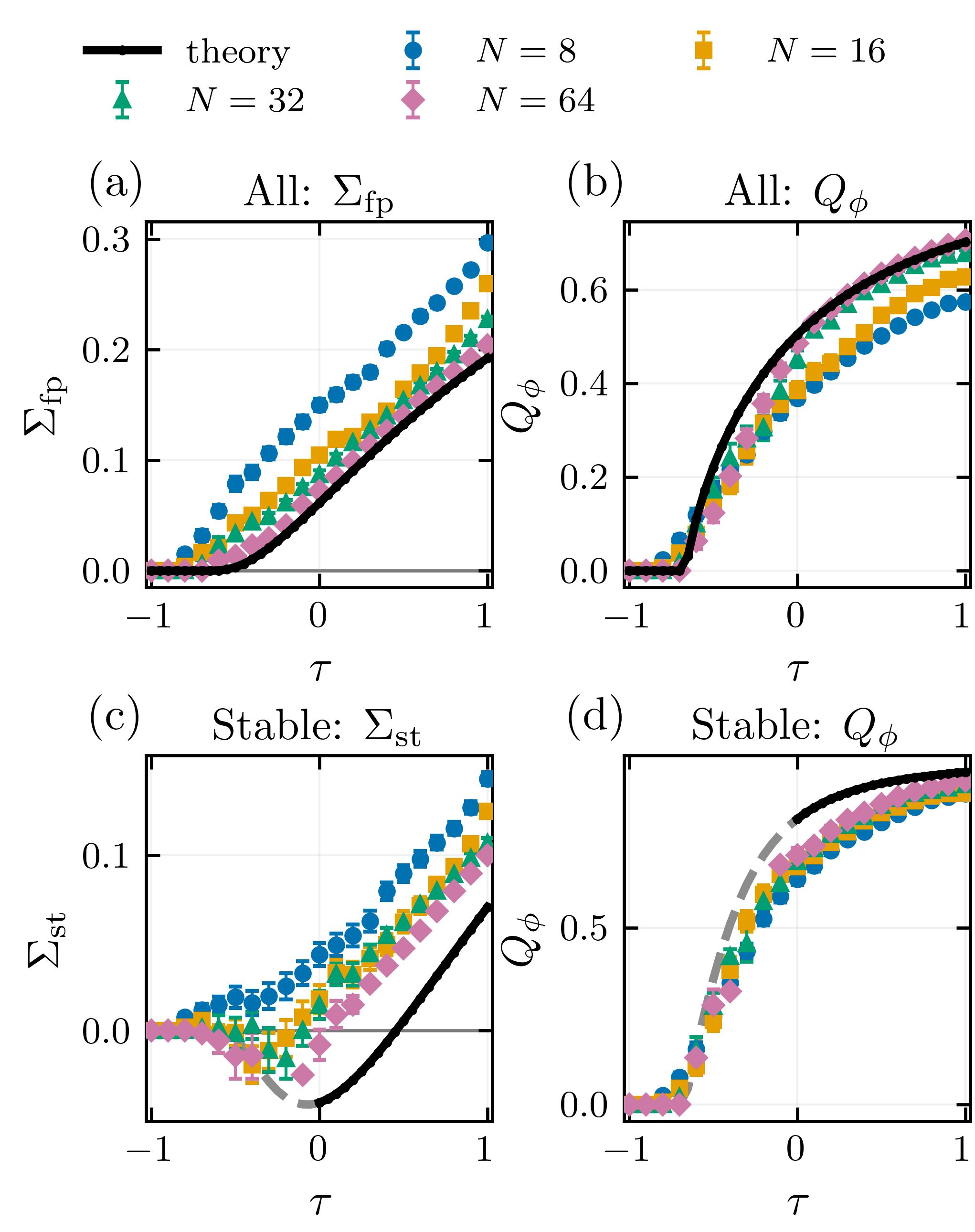}
    \caption{
    Comparison of large-$N$ theoretical predictions with results from direct fixed-point searches at finite $N$
    for $\phi(x)=\tanh x$ and $g=3$.
    (a) Total fixed-point complexity $\Sigma_{\mathrm{fp}}$.
    (b) $Q_{\phi}$ for all fixed points.
    (c) Stable fixed-point complexity $\Sigma_{\mathrm{st}}$.
    (d) $Q_{\phi}$ for stable fixed points.
    The solid black curves denote the large-$N$ theoretical predictions
    for $-1\leq\tau\leq1$ in panels (a) and (b) and for $0\leq\tau\leq1$ in panels (c) and (d).
    The gray dashed curves in panels (c) and (d) represent a formal extension of
    the $R=1$ saddle-point calculation to $\tau<0$ and are not
    validated predictions for stable fixed points.
    Finite-$N$ complexities are $N^{-1}\log$ of the $J$-averaged number of fixed points, with zero counts included;
    symbols are omitted where no realization has a stable fixed point.
    $Q_{\phi}$ is averaged over fixed points pooled across realizations.
    Error bars are delete-one-$J$ jackknife errors.
    }
    \label{fig:numerical-validation}
\end{figure}

Figure~\ref{fig:numerical-validation}(a) shows that the finite-$N$ estimates of $\Sigma_{\mathrm{fp}}$
systematically exceed the theoretical values and approach them as $N$ increases.
Figure~\ref{fig:numerical-validation}(b) shows a similar convergence for $Q_{\phi}$.
These results support the validity of the Kac--Rice analysis for all fixed points.

Figures~\ref{fig:numerical-validation}(c) and \ref{fig:numerical-validation}(d) show more pronounced finite-size effects in the results for stable fixed points at $0\leq\tau\leq1$.
At finite $N$, the estimates of $\Sigma_{\mathrm{st}}$ are positive even where the theory predicts negative values.
We attribute this discrepancy to the small magnitude of $\Sigma_{\mathrm{st}}$ itself,
which makes finite-size corrections relatively large.
By contrast, $Q_{\phi}$ approaches the theoretical values systematically as $N$ increases,
indicating a trend consistent with the large-$N$ theory for stable fixed points as well.

\begin{figure}[htbp]
    \centering
    \includegraphics[width=0.72\columnwidth,height=0.48\textheight,keepaspectratio]{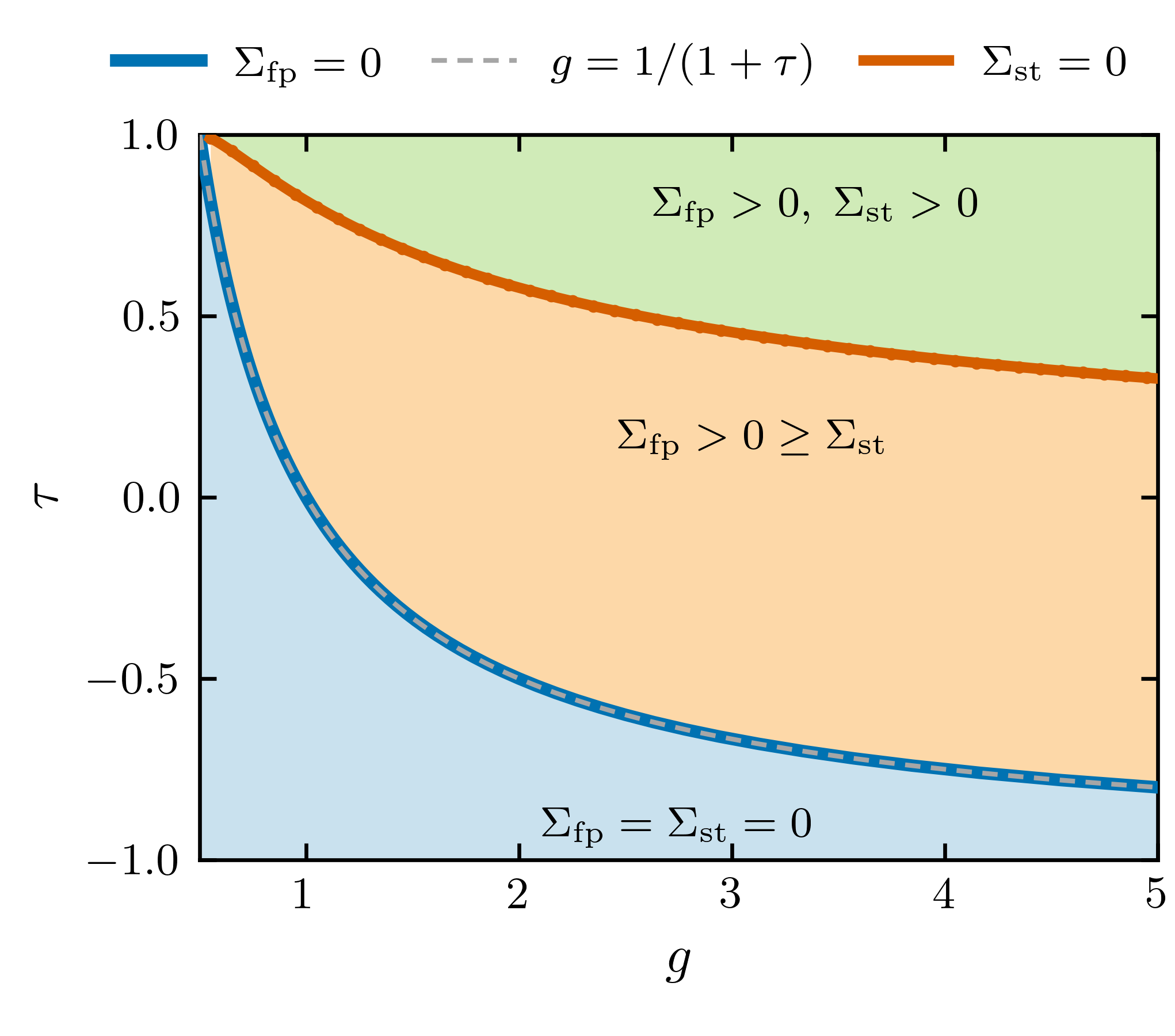}
    \caption{
    Phase diagram in the $(g,\tau)$ plane for $\phi(x)=\tanh x$.
    The three regions correspond to
    $\Sigma_{\mathrm{fp}}=\Sigma_{\mathrm{st}}=0$,
    $\Sigma_{\mathrm{fp}}>0\geq\Sigma_{\mathrm{st}}$,
    and
    $\Sigma_{\mathrm{fp}}>0,\ \Sigma_{\mathrm{st}}>0$.
    The blue curve, at which $\Sigma_{\mathrm{fp}}$ becomes positive, is obtained numerically and coincides with the dashed line $g=1/(1+\tau)$, below which the quiescent state is stable; the orange curve marks where $\Sigma_{\mathrm{st}}$ becomes positive.
    For $-1<\tau<0$, the classification $\Sigma_{\mathrm{st}}\leq0$ above the blue curve is based on the upper bound derived in Sec.~D of the Supplemental Material under a comparison assumption.
    }
    \label{fig:phase-diagram}
\end{figure}

\textit{Phase diagram of fixed-point complexity}---%
Figure~\ref{fig:phase-diagram} shows the phase diagram in the $(g,\tau)$ plane for $\phi(x)=\tanh x$.
Numerically, $\Sigma_{\mathrm{fp}}$ becomes positive at $g=1/(1+\tau)$, consistent with the known transition at $g=1$ for $\tau=0$~\cite{PhysRevLett.110.118101,PhysRevResearch.7.023203}.
On this line, the right edge $(1+\tau)g$ of the eigenvalue spectrum of $J$~\cite{PhysRevLett.60.1895} reaches $1$, and the quiescent state $\bm x=\bm 0$ becomes unstable.
Below this line, the quiescent state is a stable fixed point, so that $\Sigma_{\mathrm{st}}\geq0$; together with $\Sigma_{\mathrm{st}}\leq\Sigma_{\mathrm{fp}}\leq0$, this gives $\Sigma_{\mathrm{fp}}=\Sigma_{\mathrm{st}}=0$.
Above the line, the quiescent state is unstable, and $\Sigma_{\mathrm{st}}$ can be negative.
The two boundaries do not coincide: at $g=3$, $\Sigma_{\mathrm{fp}}$ becomes positive at $\tau_{\mathrm{fp}}\simeq-0.67$, whereas $\Sigma_{\mathrm{st}}$, obtained from the direct analysis for $0\leq\tau\leq1$, becomes positive at $\tau_{\mathrm{st}}\simeq0.455$.

\textit{Conclusion}---%
We used the Kac--Rice formula to analyze the fixed-point structure of partially symmetric random RNNs.
Assuming self-averaging of the Jacobian log-determinant and replica symmetry,
we evaluated the annealed total fixed-point complexity for $-1\leq\tau\leq1$.
For $0\leq\tau\leq1$, we estimated the stable fixed-point complexity
by fixing the spectral edge through the EDE and assuming marginal stability.
At $\tau=-1$, the stable fixed-point complexity vanishes exactly; for $-1<\tau<0$, we derived the upper bound $\Sigma_{\mathrm{st}}\leq0$ under a comparison assumption.
Direct fixed-point searches showed trends consistent with the theory, although finite-size effects remained.
Under these assumptions, the resulting phase diagram shows that the boundaries at which the total and stable fixed-point complexities become positive do not coincide in general.

We expect our approach to be applicable to other high-dimensional random dynamical systems
with asymmetric Jacobians.
Future work includes calculating the quenched complexity;
testing the self-averaging assumption beyond the replica framework, the comparison assumption used for $\tau<0$, and the marginal-stability assumption;
directly analyzing stable fixed points for $\tau<0$;
quantifying finite-size corrections;
and examining how the fixed-point structure relates to the dynamics.

\begin{acknowledgments}
This work was supported by the Forefront Physics and Mathematics Program to Drive Transformation (FoPM), a World-leading Innovative Graduate Study (WINGS) Program, the University of Tokyo (S.T.); MEXT KAKENHI Grant Number JP22H05117 (Y.K.); JSPS KAKENHI Grant Numbers JP23K16960 (T.T.) and JP26K02981 (Y.K. and T.T.); and JST ACT-X, Japan, Grant Number JPMJAX24CG (T.T.), JST PRESTO, Japan, Grant Number JPMJPR26K5 (T.T.), and JST, ARiSE, Japan, Grant Number JPMJAR2633 (Y.K.).
\end{acknowledgments}

\noindent\textbf{AI Use Disclosure.}
Generative AI tools (GPT-5.1 through GPT-5.6 and GPT-6 through GPT-6.3 (OpenAI), and Claude Opus 5.5 and 5.6 (Anthropic)) were used under the authors' direction for literature searches, verification of mathematical derivations, development and debugging of numerical and data analysis codes, interpretation of results, manuscript drafting and organization, translation, and language editing.
The authors independently performed the numerical computations and data analysis, verified the derivations and results, and take full responsibility for the content of the manuscript.

\clearpage
\begin{center}
{\Large\bfseries Supplemental Material}
\end{center}
\setcounter{section}{0}
\setcounter{equation}{0}
\setcounter{figure}{0}
\renewcommand{\theequation}{S\arabic{equation}}
\renewcommand{\thefigure}{S\arabic{figure}}
\setcounter{secnumdepth}{2}
\setcounter{tocdepth}{2}
\renewcommand{\thesection}{\Alph{section}}
\renewcommand{\thesubsection}{\arabic{subsection}}
\makeatletter
\renewcommand{\p@subsection}{\thesection.}
\providecommand\Call@AfterLastShipout{}
\providecommand\do@check@aux{}
\makeatother

\let\addcontentsline\originaladdcontentsline
\tableofcontents

In this Supplemental Material, we present the details of the theoretical
calculations, and the assumptions underlying them, for the annealed complexities
of all and stable fixed points in partially symmetric random RNNs reported in
the main text.
In particular, we describe in detail the evaluation of the Jacobian determinant
that appears in the Kac--Rice formula and the derivation of the spectral edge
that determines the stability of fixed points.
We also state explicitly the assumptions used in the analysis and their range of
validity, establish the correspondence with known results, and describe the
procedure for the finite-size numerical calculations.

In Sec.~\ref{sec:supp-all-fixed-points}, we derive the total fixed-point
complexity using the replica method and the saddle-point method.
In Sec.~\ref{sec:supp-self-averaging}, we examine, within the replica analysis,
the self-averaging assumption for the Jacobian determinant used in that
derivation.
In Sec.~\ref{sec:supp-stable-fixed-points}, we obtain the spectral edge from the
extraspectral Dyson equation (EDE) and construct the stable fixed-point
complexity from the complexity at a fixed spectral edge.
In Sec.~\ref{sec:supp-negative-tau-bound}, we consider $-1<\tau<0$, where this
EDE-based direct analysis does not apply. Using a comparison with antisymmetric
Gaussian matrices and Jensen's inequality, we construct an upper bound on the
number of stable fixed points and show that the corresponding action is
nonpositive under conditions that include a comparison assumption for the
stable sector.
In Sec.~\ref{sec:supp-known-limits}, we analyze the special limits
$\tau=0,-1,1$ and confirm agreement with known Kac--Rice calculations.
Finally, in Sec.~\ref{sec:supp-direct-search}, we describe the direct
fixed-point search in finite-size systems, the stability criterion, and
diagnostics of the exhaustiveness of the search.

Note that the EDE-based direct analysis of the stable fixed-point complexity is
restricted to $0\leq\tau\leq1$ and relies on the marginal-stability assumption,
namely, that the boundary of the stable region dominates exponentially;
we check this assumption numerically in Sec.~\ref{sec:supp-marginal}.
Open issues concerning this assumption and the validity of the replica analysis
are stated explicitly in the corresponding sections.

\section{Derivation of the total fixed-point complexity}
\label{sec:supp-all-fixed-points}

In this section, we express the absolute value of the Jacobian determinant appearing in the Kac--Rice formula as a Gaussian integral and perform the disorder average using the Hubbard--Stratonovich transformation and the replica method. We then introduce order parameters to decompose the problem into single-site integrals and apply the saddle-point method in the large-$N$ limit to derive the total fixed-point complexity.

We consider the continuous-time random RNN introduced in the main text,
\begin{align}
  \dot x_i
  =
  -x_i+\sum_{j=1}^{N}J_{ij}\phi(x_j)
  \label{eq:supp-dynamics}
\end{align}
The couplings are zero-mean, partially symmetric Gaussian variables satisfying, for $i\neq j$,
\begin{align}
  \E_J[J_{ij}^2]
  &=\frac{g^2}{N},
  &
  \E_J[J_{ij}J_{ji}]
  &=\frac{\tau g^2}{N},
  &
  -1\leq\tau\leq1,
  \label{eq:supp-coupling-covariance}
\end{align}
In what follows, we set $J_{ii}=0$; the choice of the diagonal elements does not
affect the limit of $N^{-1}\log\E_J[\mathcal N_{\fp}]$.
Throughout this Supplemental Material, we impose as basic assumptions on the
activation function that $\phi\in C^1(\mathbb R)$ and $\phi'(x)\geq0$ for all
$x\in\mathbb R$; that is, we consider continuously differentiable, monotonically
nondecreasing functions.
Additional conditions, such as $\phi(0)=0$ or $\phi'(x)>0$, are stated
explicitly wherever they are required.
In this section, we describe how to compute the total number of fixed points of
this random RNN.

\subsection{Kac--Rice formula and disorder average}
We first write the total number of fixed points using the Kac--Rice formula.
The fixed-point equation reads
\begin{align}
  -x_i+\sum_jJ_{ij}\phi(x_j) = 0
  \label{eq:supp-fixed-point-map}
\end{align}
and the corresponding Jacobian is given by
\begin{align}
  \mathcal J_{ij}(\bm x)
  =
  -\delta_{ij}+J_{ij}\phi'(x_j)
  \label{eq:supp-jacobian}
\end{align}
The total number of fixed points is therefore given by the Kac--Rice formula
\begin{align}
  \mathcal N_{\fp}(J)
  =
  \int_{\mathbb R^N}\dd\bm x\,
  \prod_{i=1}^{N}\delta\!\left(-x_i+\sum_jJ_{ij}\phi(x_j)\right)
  \left|\det\mathcal J(\bm x)\right|
  \label{eq:supp-kac-rice}
\end{align}
Representing the delta functions as Fourier integrals along the imaginary axis,
\begin{align}
  \prod_i\delta\!\left(-x_i+\sum_jJ_{ij}\phi(x_j)\right)
  &={}
  \int_{-\ii\infty}^{\ii\infty}
  \prod_i\frac{\dd\hat x_i}{2\pi\ii}
  \exp\!\left[
    \sum_i\hat x_i\left(-x_i+\sum_jJ_{ij}\phi(x_j)\right)
  \right].
  \notag
\end{align}
and exponentiating the Jacobian factor, we obtain
\begin{align}
  \mathcal N_{\fp}(J)
  ={}&
  \int\prod_i\dd x_i
  \int_{-\ii\infty}^{\ii\infty}
  \prod_i\frac{\dd\hat x_i}{2\pi\ii}
  \exp\!\left(
    -\sum_i\hat x_ix_i
    +\sum_{ij}J_{ij}\hat x_i\phi(x_j) + \log \left|\det\mathcal J(\bm x)\right|
  \right).
  \label{eq:supp-kac-rice-fourier}
\end{align}
We take this expression as the starting point for treating the absolute value of the Jacobian determinant and evaluating the Kac--Rice formula.

As mentioned in the main text, we assume that, for a fixed configuration $\bm x$, the logarithm of the absolute determinant is self-averaging:
\begin{align}
  \frac{1}{N}\log|\det\mathcal J(\bm x)|
  =
  \frac{1}{N}\E_J\!\left[
    \log|\det\mathcal J(\bm x)|
  \right]
  ,\qquad (N\to\infty)
  \label{eq:supp-self-averaging-assumption}
\end{align}
The motivation for this assumption is as follows. The quantity $N^{-1}\log \ab|\det \mathcal J|$ has a form analogous to the free-energy density of a spin glass, which is known to be self-averaging. It is therefore natural to expect that $N^{-1}\log \ab|\det \mathcal J|$ is self-averaging as well.

Under this assumption, we evaluate the contribution of the Jacobian determinant
in the large-$N$ limit using the disorder-averaged normalized log-determinant.

Since the Jacobian determinant depends on the configuration $\bm x$, however,
it is not easy to verify numerically the validity of self-averaging in the
presence of the fixed-point constraint.
In Sec.~\ref{sec:supp-self-averaging}, we therefore examine the
self-averaging assumption analytically for the partially symmetric couplings
considered here, following the replica analysis in the Supplemental Material of
Stubenrauch \textit{et al.}~\cite{PhysRevResearch.7.023203}.

\subsection{Evaluation of the absolute value of the Jacobian determinant}
We first evaluate the absolute value of the Jacobian determinant.
To average this determinant over the coupling matrix $J$, we rewrite it as a
Gaussian integral.
However, the Jacobian $\mathcal{J}(\bm{x})$ considered here is in general
asymmetric, and the determinant appears inside an absolute value, so that the
standard Gaussian-integral formula cannot be applied directly.
Using the identity $|a|=\sqrt{a^2}$ for real $a$, we write
\begin{align}
  \label{eq:transformation-of-jacobian-using-sqrt}
  |\det \mathcal{J}(\bm{x})|
  &= \sqrt{\det\left[
      \mathcal{J}(\bm{x})^{\mathsf{T}}
      \mathcal{J}(\bm{x})
    \right]}
\end{align}
This expresses the absolute determinant of an asymmetric matrix in terms of the
determinant of a symmetric positive-semidefinite matrix.
Hence,
\begin{align}
\label{eq:expression-of-jacobian-by-gaussian}
  \log \sqrt{\det \mathcal J(\bm x)^\mathsf{T}\mathcal J(\bm x)} = -\lim_{\epsilon\downarrow0}\log
      \int\frac{\dd\bm v}{(\sqrt{2\pi})^N}
      \exp\!\left(-\frac12\bm v^{\mathsf T}
        \ab(\mathcal J(\bm x)^\mathsf{T}\mathcal J(\bm x) + \epsilon I) \bm v\right)
\end{align}
where the shift by $\epsilon$ regularizes the Gaussian integral, which would break down if the Jacobian had zero singular values.

Although the Jacobian factor is now in exponential form, the presence of $\mathcal J(\bm x)^\mathsf{T} \mathcal{J}(\bm x)$ in the exponent makes the average over $J$ difficult. We therefore apply the Hubbard--Stratonovich transformation
\begin{align}
  \exp\!\left(-\frac12\bm v^{\mathsf T}
        \mathcal J(\bm x)^\mathsf{T}\mathcal J(\bm x) \bm v\right) = \int_{-\mathrm i\infty}^{\mathrm i\infty}
      \frac{\dd\hat{\bm v}}{(\mathrm i\sqrt{2\pi})^N}
      \exp\!\left(
        \frac12\hat{\bm v}^{2}
        +\hat{\bm v}^{\mathsf T}\mathcal{J}(\bm x)\bm v
      \right)
\end{align}
This transformation replaces the quadratic form by the bilinear term $\hat{\bm v}^{\mathsf T}\mathcal J(\bm x)\bm v$ involving the auxiliary variables. Moreover, since the Jacobian is linear in the coupling matrix $J$ by Eq.~\eqref{eq:supp-jacobian}, the dependence of the exponent on $J$, with the other variables held fixed, takes the form $\sum_{ij}c_{ij}J_{ij}$. For an exponent of this form, the Gaussian average is readily performed. Substituting this into Eqs.~\eqref{eq:transformation-of-jacobian-using-sqrt} and \eqref{eq:expression-of-jacobian-by-gaussian}, we obtain
\begin{align}
  \log \ab|\det \mathcal{J}(\bm{x})| = -\lim_{\epsilon \downarrow 0} \log Z_{\mathcal J,\epsilon}
\end{align}
where we have defined
\begin{align}
  Z_{\mathcal J,\epsilon}
  &:={}
  \int\frac{\dd\bm v}{(\sqrt{2\pi})^N}
  \int_{-\ii\infty}^{\ii\infty}
  \frac{\dd\hat{\bm v}}{(\ii\sqrt{2\pi})^N}
  \exp\!\left(
    \frac12\sum_i\hat v_i^2
    +\sum_{ij}\hat v_i\mathcal J_{ij}v_j
    -\frac\epsilon2\sum_i v_i^2
  \right) \notag \\
  &= 
    \int\frac{\dd\bm v}{(\sqrt{2\pi})^N}
  \int_{-\ii\infty}^{\ii\infty}
  \frac{\dd\hat{\bm v}}{(\ii\sqrt{2\pi})^N}
  \exp\!\left(
    \frac12\sum_i\hat v_i^2
    +\sum_{ij}J_{ij} \hat v_i \phi'(x_j)v_j - \sum_i \hat{v}_i v_i
    -\frac\epsilon2\sum_i v_i^2
  \right)
\end{align}
We thus have $\E_J \ab[\log \ab|\det \mathcal J (\bm x)|] = -\lim_{\epsilon \downarrow 0}\E_J \ab[\log Z_{\mathcal J,\epsilon}]$. The advantage of this rewriting is that the evaluation of the absolute determinant is reduced to computing the averaged logarithm of the Gaussian integral
$Z_{\mathcal J,\epsilon}$. Moreover, owing to the Hubbard--Stratonovich
transformation, $J$ appears only linearly in the exponent. The disorder average
over the partially symmetric Gaussian couplings can therefore be carried out by
ordinary Gaussian integration.
The problem of the absolute Jacobian determinant has thus been reduced to evaluating
\begin{align}
  \E_J\!\left[\log Z_{\mathcal J,\epsilon}\right]
\end{align}
and finally taking the limit $\epsilon\downarrow0$.

However, the quantity to be averaged contains $\log Z_{\mathcal J,\epsilon}$,
whose average is in general difficult to compute directly. We therefore use the
replica trick
\begin{align}
  \E_J\!\left[\log Z_{\mathcal J,\epsilon}\right]
  =
  \lim_{n\to0}
  \frac{
    \E_J\!\left[Z_{\mathcal J,\epsilon}^{\,n}\right]-1
  }{n}
\end{align}
which replaces the evaluation of the averaged logarithm by the disorder average
of the replicated partition function
$\E_J[Z_{\mathcal J,\epsilon}^{\,n}]$
for natural numbers $n$.
Following the standard replica procedure, we first perform the disorder average
for natural $n$ and then carry out the analytic continuation $n\to0$ under a
replica-symmetric ansatz~\cite{mezard1987spin}.
The replicated partition function reads
\begin{align}
  Z_{\mathcal J,\epsilon}^n = &\int\prod_{a = 1}^n\frac{\dd\bm v^a}{(\sqrt{2\pi})^N}
  \int_{-\ii\infty}^{\ii\infty}\prod_{a=1}^n
  \frac{\dd\hat{\bm v^a}}{(\ii\sqrt{2\pi})^N} \notag \\
  &\times\exp\!\left(
    \frac12\sum_{i,a}(\hat{v}_i^a)^2
    +\sum_{i,j,a}J_{ij} \hat v_i^a \phi'(x_j)v_j^a - \sum_{i,a} \hat{v}_i^a v_i^a
    -\frac\epsilon2\sum_{i,a} (v_i^a)^2
  \right)
\end{align}
which we now average over $J$. Using the covariance of the partially symmetric Gaussian couplings,
Eq.~\eqref{eq:supp-coupling-covariance}, we obtain
\begin{align}
  &\E_J
  \exp\!\left(
    \sum_{i,j,a}
    J_{ij}\hat v_i^a\phi'(x_j)v_j^a
  \right)
  \notag\\
  &=
  \exp\Bigg(
    \frac{g^2}{2N}
    \sum_{a,b}
    \left(\sum_i\hat v_i^a\hat v_i^b\right)
    \left(\sum_j\phi'(x_j)^2v_j^av_j^b\right)
  \notag\\
  &\qquad {}+
    \frac{\tau g^2}{2N}
    \sum_{a,b}
    \left(\sum_i\phi'(x_i)\hat v_i^av_i^b\right)
    \left(\sum_j\phi'(x_j)\hat v_j^bv_j^a\right)
  \Bigg).
  \label{eq:supp-replicated-J-average}
\end{align}
Here we have neglected the correction arising from the vanishing diagonal elements $J_{ii}=0$, since it does not contribute to the $O(N)$ action considered below.

Through this disorder average, the sums over the neuron indices $i,j$ become
coupled via macroscopic overlaps between replicas. We therefore introduce, for
general replica indices $a,b=1,\ldots,n$,
\begin{align}
  q_{ab}
  &:=
  \frac{1}{N}
  \sum_i
  \left(\phi'(x_i)\right)^2
  v_i^av_i^b,
  \label{eq:supp-qab-definition}\\
  p_{ab}
  &:=
  \frac{1}{N}
  \sum_i
  \hat v_i^a\hat v_i^b,
  \label{eq:supp-pab-definition}\\
  r_{ab}
  &:=
  \frac{1}{N}
  \sum_i
  \phi'(x_i)\hat v_i^av_i^b
  \label{eq:supp-rab-definition}
\end{align}
In terms of these, the two terms in Eq.~\eqref{eq:supp-replicated-J-average} can be written as
\begin{align}
  \frac{g^2}{2N}
  \sum_{i,j}
  \left(
    \sum_a
    \hat v_i^a\phi'(x_j)v_j^a
  \right)^2
  &=
  \frac{Ng^2}{2}
  \sum_{a,b}p_{ab}q_{ab},
  \label{eq:supp-variance-contraction}\\
  \frac{\tau g^2}{2N}
  \sum_{i,j}
  \left(
    \sum_a
    \hat v_i^a\phi'(x_j)v_j^a
  \right)
  \left(
    \sum_b
    \hat v_j^b\phi'(x_i)v_i^b
  \right)
  &=
  \frac{N\tau g^2}{2}
  \sum_{a,b}r_{ab}r_{ba}.
  \label{eq:supp-transpose-contraction}
\end{align}
The double sums over neuron indices thus reduce to products of order
parameters, and the interactions between neurons are condensed into macroscopic
variables.
To introduce these order parameters as independent integration variables, we
insert products of delta functions as resolutions of the identity.
Introducing the conjugate variables
$\hat q_{ab}$, $\hat p_{ab}$, and $\hat r_{ab}$ for the respective constraints,
we have, up to normalization constants,
\begin{align}
  1
  &\propto
  \int \mathcal Dq\,\mathcal D\hat q\,
  \exp\Bigg(
    -\frac{N}{2}\sum_{a,b}\hat q_{ab}q_{ab}
    +\frac12\sum_{i,a,b}
      \hat q_{ab}\left(\phi'(x_i)\right)^2v_i^av_i^b
  \Bigg),
  \label{eq:supp-q-constraint}\\
  1
  &\propto
  \int \mathcal Dp\,\mathcal D\hat p\,
  \exp\Bigg(
    -\frac{N}{2}\sum_{a,b}\hat p_{ab}p_{ab}
    +\frac12\sum_{i,a,b}
      \hat p_{ab}\hat v_i^a\hat v_i^b
  \Bigg),
  \label{eq:supp-p-constraint}\\
  1
  &\propto
  \int \mathcal Dr\,\mathcal D\hat r\,
  \exp\Bigg(
    -N\sum_{a,b}\hat r_{ab}r_{ab}
    +\sum_{i,a,b}
      \hat r_{ab}\phi'(x_i)\hat v_i^av_i^b
  \Bigg).
  \label{eq:supp-r-constraint}
\end{align}
Here the integration contours of the conjugate variables are taken along the
imaginary axis so that each expression gives the corresponding delta-function
representation.
Inserting these into the disorder-averaged replicated partition function
separates it into a macroscopic part independent of the neuron index $i$ and
single-site integrals that are independent for each $i$. Specifically,
\begin{align}
  &\E_J\!\left[Z_{\mathcal J,\epsilon}^{\,n}\right]
  \propto{}
  \int
  \mathcal Dq\,\mathcal Dp\,\mathcal Dr\,
  \mathcal D\hat q\,\mathcal D\hat p\,\mathcal D\hat r
  \nonumber\\
  &\times
  \exp\Bigg\{
    N\Bigg(
      \frac{g^2}{2}\sum_{a,b}p_{ab}q_{ab}
      +\frac{\tau g^2}{2}\sum_{a,b}r_{ab}r_{ba}
  \notag\\
  &\qquad {}-\frac12\sum_{a,b}\hat q_{ab}q_{ab}
      -\frac12\sum_{a,b}\hat p_{ab}p_{ab}
      -\sum_{a,b}\hat r_{ab}r_{ab}
    \Bigg)
  \Bigg\}
  \prod_{i=1}^{N}\mathcal I_i ,
  \label{eq:supp-replicated-order-parameter-form}
\end{align}
where the single-site integral is
\begin{align}
  &\mathcal I_i
  :={}
  \int
  \prod_{a=1}^{n}
  \frac{\dd v_i^a}{\sqrt{2\pi}}
  \int_{-\ii\infty}^{\ii\infty}
  \prod_{a=1}^{n}
  \frac{\dd\hat v_i^a}{\ii\sqrt{2\pi}}
  \nonumber\\
  &\times
  \exp\Bigg(
    \frac12\sum_a(\hat v_i^a)^2
    -\sum_a\hat v_i^av_i^a
    -\frac{\epsilon}{2}\sum_a(v_i^a)^2
    +\frac12\sum_{a,b}
      \hat q_{ab}\left(\phi'(x_i)\right)^2v_i^av_i^b \notag \\
    &+\frac12\sum_{a,b}
      \hat p_{ab}\hat v_i^a\hat v_i^b
    +\sum_{a,b}
      \hat r_{ab}\phi'(x_i)\hat v_i^av_i^b
  \Bigg).
  \label{eq:supp-replicated-one-site-integral}
\end{align}
.

In Eq.~\eqref{eq:supp-replicated-order-parameter-form}, the action depending on
the order parameters and their conjugates appears in the exponent multiplied by
$N$. The saddle-point method therefore applies in the limit $N\to\infty$, and
the original problem with $N$ degrees of freedom reduces to a saddle-point
problem for the order parameters
$q_{ab},p_{ab},r_{ab}$ on replica space and their conjugates. We thus obtain
\begin{align}
  \frac{1}{N}\log
  \E_J\!\left[Z_{\mathcal J,\epsilon}^{\,n}\right]
  =
  \extr_{\{q,p,r,\hat q,\hat p,\hat r\}}
  \mathcal S_n
  +o(1),
  \label{eq:supp-replicated-saddle-form}
\end{align}
where
\begin{align}
  \mathcal S_n
  ={}&
  \frac{g^2}{2}\sum_{a,b}p_{ab}q_{ab}
  +\frac{\tau g^2}{2}\sum_{a,b}r_{ab}r_{ba}
  -\frac12\sum_{a,b}\hat q_{ab}q_{ab}
  -\frac12\sum_{a,b}\hat p_{ab}p_{ab}
  -\sum_{a,b}\hat r_{ab}r_{ab}
  +\frac1N\sum_{i=1}^{N}\log\mathcal I_i .
  \label{eq:supp-replicated-action}
\end{align}

The saddle-point conditions with respect to $q_{ab},p_{ab},r_{ab}$ yield
\begin{align}
  \hat q_{ab}
  &=g^2p_{ab},
  &
  \hat p_{ab}
  &=g^2q_{ab},
  &
  \hat r_{ab}
  &=\tau g^2r_{ba}
  \label{eq:supp-general-conjugate-saddles}
\end{align}
Substituting these into the action eliminates the conjugate order parameters,
yielding
\begin{align}
  \mathcal S_n
  ={}&
  -\frac{g^2}{2}\sum_{a,b}p_{ab}q_{ab}
  -\frac{\tau g^2}{2}\sum_{a,b}r_{ab}r_{ba}
  +\frac1N\sum_{i=1}^{N}\log\widetilde{\mathcal I}_i ,
  \label{eq:supp-replicated-action-eliminated}
\end{align}
where $\widetilde{\mathcal I}_i$ denotes the single-site integral obtained by
substituting Eq.~\eqref{eq:supp-general-conjugate-saddles} into
Eq.~\eqref{eq:supp-replicated-one-site-integral}.
In what follows, we seek the saddle points of this action, in which the
conjugate variables have been eliminated.

Without further assumptions on the structure of the saddle point,
Eq.~\eqref{eq:supp-replicated-action-eliminated} still depends on the number of replicas $n$, which makes it difficult to evaluate. Since the action is invariant under any relabeling or permutation of the replica indices, it is natural to assume that all replicas are
equivalent. We therefore assume
replica symmetry (RS) for the order parameters.
Although the replica off-diagonal components can be nonzero in a general RS
ansatz, here we further adopt the replica-diagonal RS ansatz, in which the
replica off-diagonal components vanish:
\begin{align}
  q_{ab}
  &=
  \chi_q\delta_{ab},
  &
  p_{ab}
  &=
  \chi_p\delta_{ab},
  &
  r_{ab}
  &=
  G_R\delta_{ab},
  \label{eq:supp-replica-diagonal-ansatz}
\end{align}

We now confirm the self-consistency of the replica-diagonal ansatz using the
Gaussian integral before the disorder average.
Returning to the integral representation of $Z_{\mathcal J,\epsilon}^n$
introduced above, we note that, for a fixed coupling matrix $J$ and a fixed
configuration $\bm x$, the exponent contains no coupling between different
replicas, so that the Gaussian integral factorizes replica by replica.
Moreover, the exponent and the integration measure are invariant under the
transformation
$(\bm v^a,\hat{\bm v}^a)\mapsto
(-\bm v^a,-\hat{\bm v}^a)$
for any replica $a$.
Hence, the Gaussian integral for each replica is symmetric about the origin,
and the averages normalized by $Z_{\mathcal J,\epsilon}^n$ satisfy
\begin{align}
  \left\langle v_i^a\right\rangle
  =
  \left\langle\hat v_i^a\right\rangle
  =
  0
  \label{eq:supp-zero-first-moments}
\end{align}
Here the average is taken with respect to the Gaussian integral at fixed $J$.
Since this relation holds for any $J$, the first moments remain zero after the
disorder average.
Furthermore, since different replicas are independent at fixed $J$, we have,
for $a\neq b$,
\begin{align}
  \left\langle v_i^av_i^b\right\rangle
  &=
  \left\langle v_i^a\right\rangle
  \left\langle v_i^b\right\rangle
  =0,
  \notag\\
  \left\langle \hat v_i^a\hat v_i^b\right\rangle
  &=
  \left\langle\hat v_i^a\right\rangle
  \left\langle\hat v_i^b\right\rangle
  =0,
  \notag\\
  \left\langle\hat v_i^av_i^b\right\rangle
  &=
  \left\langle\hat v_i^a\right\rangle
  \left\langle v_i^b\right\rangle
  =0.
  \label{eq:supp-offdiagonal-overlaps-zero}
\end{align}
These relations also hold for any $J$.
Therefore, the solution in which the replica off-diagonal order parameters
defined in Eqs.~\eqref{eq:supp-qab-definition}--\eqref{eq:supp-rab-definition}
vanish is consistent with the structure of the original Gaussian integral.
The replica-diagonal ansatz thus provides a self-consistent solution of the
saddle-point equations.

Note, however, that this argument establishes only the existence and
self-consistency of the replica-diagonal saddle; it does not show that this
solution is globally dominant over other saddles with nonzero replica
off-diagonal components.
The existence and stability of replica-nondiagonal saddles, and the comparison
of their actions with that of the replica-diagonal saddle, are left for future
work. In what follows, we proceed with the analysis at the replica-diagonal
saddle.

Using the replica-diagonal ansatz and
Eq.~\eqref{eq:supp-general-conjugate-saddles}, the single-site integral
factorizes over replicas as
\begin{align}
  \widetilde{\mathcal I}_i
  ={}&
  \Bigg(
  \int\frac{\dd v}{\sqrt{2\pi}}
  \int_{-\ii\infty}^{\ii\infty}
  \frac{\dd\hat v}{\ii\sqrt{2\pi}}
  \notag\\
  &\quad \exp\Bigg\{
    \frac{1+g^2\chi_q}{2}\hat v^2
    -\left(1-\tau g^2G_R\phi'(x_i)\right)\hat vv
    -\frac12
    \left(
      \epsilon-g^2\chi_p\phi'(x_i)^2
    \right)v^2
  \Bigg\}
  \Bigg)^n .
  \label{eq:supp-local-integral-rs}
\end{align}
Performing the Gaussian integrals over $v$ and $\hat v$, we obtain
\begin{align}
  \widetilde{\mathcal I}_i
  =
  \left(D_\epsilon(x_i)\right)^{-n/2},
  \label{eq:supp-local-integral-diagonal}
\end{align}
where
\begin{align}
  D_\epsilon(x)
  =
  \left(1-\tau g^2G_R\phi'(x)\right)^2
  +
  \left(1+g^2\chi_q\right)
  \left(
    \epsilon-g^2\chi_p\phi'(x)^2
  \right)
  \label{eq:supp-local-determinant-epsilon}
\end{align}
Hence, under the replica-diagonal RS ansatz,
\begin{align}
  \frac1N
  \log\E_J\!\left[Z_{\mathcal J,\epsilon}^{\,n}\right]
  =
  n\,
  \extr_{\chi_q,\chi_p,G_R}
  \Bigg(
    -\frac{g^2}{2}\chi_p\chi_q
    -\frac{\tau g^2}{2}G_R^2
    -\frac{1}{2N}
    \sum_{i=1}^{N}\log D_\epsilon(x_i)
  \Bigg)
  +o(n)+o(1).
  \label{eq:supp-replicated-RS-action}
\end{align}
The replica trick then gives
\begin{align}
  \frac1N\E_J\!\left[\log Z_{\mathcal J,\epsilon}\right]
  =
  \extr_{\chi_q,\chi_p,G_R}
  \Bigg(
    -\frac{g^2}{2}\chi_p\chi_q
    -\frac{\tau g^2}{2}G_R^2
    -\frac{1}{2N}
    \sum_{i=1}^{N}\log D_\epsilon(x_i)
  \Bigg).
  \label{eq:supp-quenched-Z-RS}
\end{align}

Therefore, the normalized average log-determinant is given by
\begin{align}
  \frac1N\E_J\!\left[\log|\det\mathcal J(\bm x)|\right]
  =
  \lim_{\epsilon\downarrow0}
  \extr_{\chi_q,\chi_p,G_R}
  \Bigg(
    \frac{g^2}{2}\chi_p\chi_q
    +\frac{\tau g^2}{2}G_R^2
    +\frac{1}{2N}
    \sum_{i=1}^{N}\log D_\epsilon(x_i)
  \Bigg).
  \label{eq:supp-logdet-RS}
\end{align}
Thus, the disorder average of the Jacobian determinant for a fixed
configuration $\bm x$ has been expressed as a saddle-point problem for
$\chi_q,\chi_p,G_R$.
We do not yet specify the saddle-point structure in the limit
$\epsilon\downarrow0$.
Below, we incorporate this determinant sector into the Kac--Rice integral with
the fixed-point constraint, derive the saddle-point equations for all order
parameters, and then analyze the limit $\epsilon\downarrow0$.

\subsection{Incorporating the fixed-point constraint and large-$N$ saddle-point analysis}
So far, we have obtained the disorder average of the Jacobian determinant for a
fixed configuration $\bm x$. We now combine this result with the fixed-point
constraint to evaluate $\E_J[\mathcal N_{\fp}]$.

We apply the self-averaging assumption,
Eq.~\eqref{eq:supp-self-averaging-assumption}, to the Kac--Rice calculation.
By Eq.~\eqref{eq:supp-logdet-RS}, the contribution of the determinant sector
is, to exponential accuracy as $N\to\infty$,
\begin{align}
  \exp\!\left\{
    \E_J[\log|\det\mathcal J(\bm x)|]
  \right\}
  \asymp{}&
  \exp\!\left(
    \frac{Ng^2}{2}
    \left(
      \chi_p\chi_q+\tau G_R^2
    \right)
  \right)
  \prod_{i=1}^{N}\sqrt{D_\epsilon(x_i)},
  \label{eq:supp-determinant-site-factorization}
\end{align}
which shows that the $\bm x$ dependence of the determinant sector remains in the
form of the single-site factors $\sqrt{D_\epsilon(x_i)}$.
These factors must therefore be included in the $x_i$ integral at each site
when constructing the single-site integral for the fixed-point constraint.
In contrast, $\chi_q,\chi_p,G_R$ are macroscopic variables common to the entire
system and are extremized simultaneously with the order parameters arising from
the fixed-point constraint.

Using Eq.~\eqref{eq:supp-determinant-site-factorization} in
Eq.~\eqref{eq:supp-kac-rice-fourier}, we obtain, to exponential accuracy under
the self-averaging assumption, the following expression, in which the disorder
average arising from the fixed-point constraint remains:
\begin{align}
  &\E_J[\mathcal N_{\fp}(J)] \notag \\
  &\asymp{}
  \int_{\mathbb R^N}\dd\bm x
  \int_{-\ii\infty}^{\ii\infty}
  \prod_i\frac{\dd\hat x_i}{2\pi\ii}
  \notag\\
  &\quad \E_J\!\left[
    \exp\!\left(
      -\sum_i\hat x_ix_i
      +\sum_{ij}J_{ij}\hat x_i\phi(x_j)
      +\frac{Ng^2}{2}
      \left(
        \chi_p\chi_q+\tau G_R^2
      \right)
    \right)
    \prod_i\sqrt{D_\epsilon(x_i)}
  \right].
  \notag
\end{align}
The remaining disorder average in this expression concerns the term arising
from the fixed-point constraint,
\begin{align}
  \sum_{i,j}J_{ij}\hat x_i\phi(x_j)
\end{align}
which we perform in the same manner. Introducing
\begin{align}
  Q_{\hat x}&=\frac1N\sum_i\hat x_i^2,
  &
  Q_{\phi}&=\frac1N\sum_i\phi(x_i)^2,
  &
  Q_{\hat x\phi}&=\frac1N\sum_i\hat x_i\phi(x_i)
  \label{eq:supp-Q-definitions}
\end{align}
the partially symmetric Gaussian average yields
\begin{align}
  \E_J
  \exp\!\left(
    \sum_{ij}J_{ij}\hat x_i\phi(x_j)
  \right)
  =
  \exp\!\left(
    \frac{Ng^2}{2}
    \left(
      Q_{\hat x}Q_{\phi}
      +\tau Q_{\hat x\phi}^2
    \right)
  \right)
  \label{eq:supp-fixed-constraint-average}
\end{align}

To impose these definitions, we introduce the conjugate variables
$\widehat Q_{\hat x}$,
$\widehat Q_{\phi}$, and
$\widehat Q_{\hat x\phi}$.
Including also $\chi_q,\chi_p,G_R$ obtained from the determinant sector, we can
write the annealed complexity for $N\to\infty$ as
\begin{align}
  \lim_{N\to\infty}
  \frac1N\log\E_J[\mathcal N_{\fp}]
  =
  \lim_{\epsilon\downarrow0}
  \extr_{
    Q_{\hat x},Q_{\phi},Q_{\hat x\phi},
    \widehat Q_{\hat x},\widehat Q_{\phi},
    \widehat Q_{\hat x\phi},
    \chi_q,\chi_p,G_R
  }
  \mathcal S_\epsilon^{(0)},
  \label{eq:supp-full-KR-saddle}
\end{align}
where
\begin{align}
  \mathcal S_\epsilon^{(0)}
  ={}&
  \frac{g^2}{2}
  \left(
    \chi_p\chi_q+\tau G_R^2
  \right)
  +\frac{g^2}{2}
  \left(
    Q_{\hat x}Q_{\phi}
    +\tau Q_{\hat x\phi}^2
  \right)-
  \widehat Q_{\hat x}Q_{\hat x}
  -\widehat Q_{\phi}Q_{\phi}
  -\widehat Q_{\hat x\phi}Q_{\hat x\phi}
  +\log I_\epsilon^{(0)},
  \label{eq:supp-full-action-before-Qhat}
\end{align}
and the single-site integral is
\begin{align}
  I_\epsilon^{(0)}
  :={}&
  \int_{-\infty}^{\infty}\dd x
  \int_{-\ii\infty}^{\ii\infty}
  \frac{\dd\hat x}{2\pi\ii}\,
  \sqrt{D_\epsilon(x)}
  \exp\!\left(
    -\hat x x
    +\widehat Q_{\hat x}\hat x^2
    +\widehat Q_{\phi}\phi(x)^2
    +\widehat Q_{\hat x\phi}\hat x\phi(x)
  \right).
  \label{eq:supp-one-site-before-Qhat-elimination}
\end{align}
Since all order parameters are macroscopic variables without site indices and
the action $\mathcal S_\epsilon^{(0)}$ appears in the exponent multiplied by
$N$, these integrals are evaluated by the saddle-point method as
$N\to\infty$, and the annealed complexity is given by the extremum of the
corresponding action.

The saddle-point conditions with respect to $Q_{\hat x},Q_{\phi},Q_{\hat x\phi}$ are
\begin{align}
  \widehat Q_{\hat x}
  &=\frac{g^2}{2}Q_{\phi},
  &
  \widehat Q_{\phi}
  &=\frac{g^2}{2}Q_{\hat x},
  &
  \widehat Q_{\hat x\phi}
  &=\tau g^2Q_{\hat x\phi}.
  \label{eq:supp-Q-hat-relations}
\end{align}
Substituting these and performing the integral over $\hat{x}$, we obtain
\begin{align}
  I_\epsilon
  ={}&
  \int_{-\infty}^{\infty}
  \frac{\dd x}{\sqrt{2\pi g^2Q_{\phi}}}
  \exp\!\left(
    -\frac{
      \left(
        x-\tau g^2Q_{\hat x\phi}\phi(x)
      \right)^2
    }{2g^2Q_{\phi}}
    +\frac{g^2Q_{\hat x}}{2}\phi(x)^2
  \right)
  \sqrt{D_\epsilon(x)}.
  \label{eq:supp-one-site-epsilon}
\end{align}
Thus, the action with the conjugate variables
$\widehat Q_{\hat x},\widehat Q_{\phi},
\widehat Q_{\hat x\phi}$
eliminated is
\begin{align}
  \mathcal S_\epsilon
  =
  \frac{g^2}{2}
  \left(
    \chi_p\chi_q
    +\tau G_R^2
    -Q_{\hat x}Q_{\phi}
    -\tau Q_{\hat x\phi}^2
  \right)
  +\log I_\epsilon
  \label{eq:supp-full-action-epsilon}
\end{align}
Therefore,
\begin{align}
  \Sigma_{\fp}
  =
  \lim_{\epsilon\downarrow0}
  \extr_{
    Q_{\hat x},Q_{\phi},Q_{\hat x\phi},
    \chi_q,\chi_p,G_R
  }
  \mathcal S_\epsilon .
  \label{eq:supp-complexity-before-epsilon-limit}
\end{align}
In what follows, we examine the limit $\epsilon\downarrow0$ of this full
saddle-point problem.
\subsection{Saddle-point equations and the branch structure of solutions}

We now consider which solutions the order parameters should take.
We first derive the saddle-point equations for
Eq.~\eqref{eq:supp-full-action-epsilon} while keeping $\epsilon>0$.
We define the normalized average with respect to the measure in
Eq.~\eqref{eq:supp-one-site-epsilon} as
\begin{align}
  \langle A(x)\rangle_{\epsilon}
  :={}&
  \frac{1}{I_\epsilon}
  \int_{-\infty}^{\infty}
  \frac{\dd x}{\sqrt{2\pi g^2Q_{\phi}}}
  \exp\!\left(
    -\frac{
      \left(
        x-\tau g^2Q_{\hat x\phi}\phi(x)
      \right)^2
    }{2g^2Q_{\phi}}
    +\frac{g^2Q_{\hat x}}{2}\phi(x)^2
  \right)
  \sqrt{D_\epsilon(x)}\,A(x)
  \label{eq:supp-epsilon-average}
\end{align}
From Eq.~\eqref{eq:supp-complexity-before-epsilon-limit}, the saddle-point conditions with respect to $Q_{\hat x}$, $Q_{\phi}$, $Q_{\hat x\phi}$,
$G_R$, $\chi_q$, and $\chi_p$ are, respectively,
\begin{align}
  Q_{\phi}
  &=
  \left\langle\phi(x)^2\right\rangle_{\epsilon},
  \label{eq:supp-saddle-Qphi-epsilon}\\
  Q_{\hat x\phi}
  &=
  \left\langle
    \frac{
      \left(
        x-\tau g^2Q_{\hat x\phi}\phi(x)
      \right)\phi(x)
    }{g^2Q_{\phi}}
  \right\rangle_{\epsilon},
  \label{eq:supp-saddle-Qhatxphi-epsilon}\\
  Q_{\hat x}
  &=
  \left\langle
    \frac{
      \left(
        x-\tau g^2Q_{\hat x\phi}\phi(x)
      \right)^2
    }{g^4Q_{\phi}^2}
    -\frac{1}{g^2Q_{\phi}}
  \right\rangle_{\epsilon},
  \label{eq:supp-saddle-Qhatx-epsilon}\\
  G_R
  &=
  \left\langle
    \frac{
      \left(
        1-\tau g^2G_R\phi'(x)
      \right)\phi'(x)
    }{D_\epsilon(x)}
  \right\rangle_{\epsilon},
  \label{eq:supp-saddle-GR-epsilon}\\
  \chi_q
  &=
  \left(1+g^2\chi_q\right)
  \left\langle
    \frac{\phi'(x)^2}{D_\epsilon(x)}
  \right\rangle_{\epsilon},
  \label{eq:supp-saddle-chiq-epsilon}\\
  \chi_p
  &=
  -
  \left\langle
    \frac{
      \epsilon-g^2\chi_p\phi'(x)^2
    }{D_\epsilon(x)}
  \right\rangle_{\epsilon}.
  \label{eq:supp-saddle-chip-epsilon}
\end{align}

To take the limit $\epsilon \downarrow 0$, we analyze the saddle-point
equations. We first focus on the two equations for
$\chi_q$ and $\chi_p$.
Equations~\eqref{eq:supp-saddle-chiq-epsilon} and
\eqref{eq:supp-saddle-chip-epsilon} can be rewritten as
\begin{align}
  \chi_q\left(
    1-g^2\left\langle
      \frac{\phi'(x)^2}{D_\epsilon(x)}
    \right\rangle_{\epsilon}
  \right)
  &=
  \left\langle
    \frac{\phi'(x)^2}{D_\epsilon(x)}
  \right\rangle_{\epsilon},
  \label{eq:supp-chiq-compact}\\
  \chi_p\left(
    1-g^2\left\langle
      \frac{\phi'(x)^2}{D_\epsilon(x)}
    \right\rangle_{\epsilon}
  \right)
  &=
  -\epsilon\left\langle
    \frac{1}{D_\epsilon(x)}
  \right\rangle_{\epsilon}
  \label{eq:supp-chip-compact}
\end{align}
We now consider which solutions these two saddle-point equations admit.

As $\epsilon\downarrow0$, the right-hand side of Eq.~\eqref{eq:supp-chip-compact} vanishes. Accordingly, two types of solutions are possible:
\begin{enumerate}
  \item $\chi_p \to 0$
  \item $1-g^2\left\langle\phi'(x)^2/D_\epsilon(x)\right\rangle_{\epsilon} \to 0$
\end{enumerate}
We now examine the saddle-point equations in each case.

We first consider the solution with $\chi_p\to0$.
In this case, Eq.~\eqref{eq:supp-chiq-compact} requires
\begin{align}
  \lim_{\epsilon\downarrow0}
  \left(
    1-g^2\left\langle
      \frac{\phi'(x)^2}{D_\epsilon(x)}
    \right\rangle_{\epsilon}
  \right)
  \neq0
  \label{eq:supp-trivial-branch-condition}
\end{align}
Indeed, if the quantity in parentheses approached zero, $\chi_q$ would diverge
as long as the right-hand side of Eq.~\eqref{eq:supp-chiq-compact} remains
finite.

In this case, Eq.~\eqref{eq:supp-chiq-compact} gives
\begin{align}
  \chi_q
  =
  \lim_{\epsilon\downarrow0}
  \frac{
    \left\langle
      \dfrac{\phi'(x)^2}{D_\epsilon(x)}
    \right\rangle_{\epsilon}
  }{
    1-g^2\left\langle
      \dfrac{\phi'(x)^2}{D_\epsilon(x)}
    \right\rangle_{\epsilon}
  }
  <\infty
  \label{eq:supp-chiq-trivial}
\end{align}
This solution thus has $\chi_p = 0$ and $\chi_q < \infty$. We refer to it as the trivial branch.

Next, as the other possibility, we consider solutions satisfying
\begin{align}
  1-g^2\left\langle
    \frac{\phi'(x)^2}{D_\epsilon(x)}
  \right\rangle_{\epsilon}
  \longrightarrow0
  \qquad
  (\epsilon\downarrow0)
  \label{eq:supp-nontrivial-branch-condition}
\end{align}
In this case, $\chi_q$ diverges by Eq.~\eqref{eq:supp-chiq-compact}.
Let us identify the quantity that remains finite when $\chi_q$ diverges. From
Eqs.~\eqref{eq:supp-chiq-compact} and \eqref{eq:supp-chip-compact}, we have
\begin{align}
  -g^2\chi_q\chi_p
  =
  \frac{
    g^2\epsilon
    \left\langle
      \dfrac{\phi'(x)^2}{D_\epsilon(x)}
    \right\rangle_{\epsilon}
    \left\langle
      \dfrac{1}{D_\epsilon(x)}
    \right\rangle_{\epsilon}
  }{
    \left(
      1-g^2\left\langle
        \dfrac{\phi'(x)^2}{D_\epsilon(x)}
      \right\rangle_{\epsilon}
    \right)^2
  } .
  \label{eq:supp-chiq-chip-product}
\end{align}
This expression shows that, if the quantity in parentheses in the denominator
approaches zero as $\sqrt{\epsilon}$, there is an admissible solution in which
$\chi_q$ diverges, $\chi_p$ approaches zero, and their product remains finite.

We therefore define
\begin{align}
  G_I
  :=
  -g^2\chi_q\chi_p
  \label{eq:supp-GI-definition}
\end{align}
and consider the limit in which
\begin{align}
  0<G_I<\infty
\end{align}
We refer to this solution as the nontrivial branch.

This classification of branches refers to the limit $\epsilon\downarrow0$.
Indeed, for finite $\epsilon>0$, Eq.~\eqref{eq:supp-chip-compact} implies that
$\chi_p$ is in general nonzero at a regular saddle point.
The trivial and nontrivial branches are therefore distinguished by the limiting
value of $G_I$ as $\epsilon\downarrow0$.

In summary, in the limit $\epsilon\downarrow0$, the trivial and nontrivial
branches can be described in a unified manner by $G_I=0$ and $G_I>0$,
respectively. We adopt this notation in what follows.
We write the single-site integral as
\begin{align}
  I_{G_I}
  ={}&
  \int_{-\infty}^{\infty}
  \frac{\dd x}{\sqrt{2\pi g^2Q_{\phi}}}
  \exp\!\left(
    -\frac{
      \left(
        x-\tau g^2Q_{\hat x\phi}\phi(x)
      \right)^2
    }{2g^2Q_{\phi}}
    +\frac{g^2Q_{\hat x}}{2}\phi(x)^2
  \right)
  \sqrt{D_{G_I}(x)}
  \label{eq:supp-one-site-integral}
\end{align}
and define the corresponding normalized average as
\begin{align}
  \langle A(x)\rangle_{G_I}
  :={}&
  \frac{1}{I_{G_I}}
  \int_{-\infty}^{\infty}
  \frac{\dd x}{\sqrt{2\pi g^2Q_{\phi}}}
  \exp\!\left(
    -\frac{
      \left(
        x-\tau g^2Q_{\hat x\phi}\phi(x)
      \right)^2
    }{2g^2Q_{\phi}}
    +\frac{g^2Q_{\hat x}}{2}\phi(x)^2
  \right)
  \sqrt{D_{G_I}(x)}A(x)
  \label{eq:supp-branch-average}
\end{align}
where
\begin{align}
  D_{G_I}(x)
  =
  [1-\tau g^2G_R\phi'(x)]^2
  +g^2G_I\phi'(x)^2
\end{align}
In this notation, the saddle-point equations for
$Q_{\phi}$, $Q_{\hat x\phi}$, $Q_{\hat x}$, and $G_R$,
which are common to both branches, read
\begin{align}
  Q_{\phi}
  &=\langle\phi(x)^2\rangle_{G_I},
  \label{eq:supp-saddle-Qphi}\\
  Q_{\hat x\phi}
  &=
  \left\langle
    \frac{
      \left(
        x-\tau g^2Q_{\hat x\phi}\phi(x)
      \right)\phi(x)
    }{g^2Q_{\phi}}
  \right\rangle_{G_I},
  \label{eq:supp-saddle-Qhatxphi}\\
  Q_{\hat x}
  &=
  \left\langle
    \frac{
      \left(
        x-\tau g^2Q_{\hat x\phi}\phi(x)
      \right)^2
    }{g^4Q_{\phi}^2}
    -\frac{1}{g^2Q_{\phi}}
  \right\rangle_{G_I},
  \label{eq:supp-saddle-Qhatx}\\
  G_R
  &=
  \left\langle
    \frac{
      \left(
        1-\tau g^2G_R\phi'(x)
      \right)\phi'(x)
    }{D_{G_I}(x)}
  \right\rangle_{G_I}.
  \label{eq:supp-saddle-GR}
\end{align}
On the nontrivial branch, Eq.~\eqref{eq:supp-nontrivial-branch-condition}
further requires
\begin{align}
  1
  =
  g^2
  \left\langle
    \frac{\phi'(x)^2}{D_{G_I}(x)}
  \right\rangle_{G_I}
  \label{eq:supp-saddle-GI}
\end{align}
On the trivial branch, by contrast, $G_I=0$ and
Eq.~\eqref{eq:supp-saddle-GI} is not imposed.
Hence, the action after taking $\epsilon\downarrow0$, unified for both branches,
is
\begin{align}
  \mathcal S_\tau(G_I)
  =
  \frac{g^2}{2}
  \left(
    \tau G_R^2
    -Q_{\hat x}Q_{\phi}
    -\tau Q_{\hat x\phi}^2
  \right)
  -\frac{G_I}{2}
  +\log I_{G_I}
  \label{eq:supp-all-complexity-compact}
\end{align}
Therefore,
\begin{align}
  \Sigma_{\fp}
  =
  \extr_{
    Q_{\hat x},Q_{\phi},Q_{\hat x\phi},
    G_R,G_I
  }
  \mathcal S_\tau(G_I)
  \label{eq:supp-all-complexity-main-notation}
\end{align}
where $G_I=0$ corresponds to the trivial branch and
$G_I>0$ to the nontrivial branch.

We have thus expressed the total fixed-point complexity of partially symmetric
random RNNs as a saddle-point problem for
$Q_{\hat x},Q_{\phi},Q_{\hat x\phi},G_R,G_I$.
In the next section, we examine the self-averaging assumption used in this
derivation.

\section{Analytical examination of the self-averaging of the Jacobian determinant}
\label{sec:supp-self-averaging}

In this section, we examine analytically the validity of the self-averaging
assumption for the Jacobian determinant using the replica method.
Our approach is based on the replica analysis employed by Stubenrauch
\textit{et al.} for random RNNs~\cite{PhysRevResearch.7.023203}, which
we extend here to partially symmetric couplings.
Specifically, starting from the regularized Gaussian integral
$Z_{\mathcal J,\epsilon}$ introduced in the previous section in connection with
Eq.~\eqref{eq:expression-of-jacobian-by-gaussian}, we consider its replica
generating function.
We then consider the replica-decoupled saddle, at which the replica
off-diagonal order parameters vanish under the replica-symmetric ansatz.
In this saddle-point evaluation, the extensive coefficient proportional to $n^2$
in the replica generating function vanishes.
By the correspondence with Eq.~\eqref{eq:supp-cumulant-expansion}, this
suggests that, if this saddle dominates the generating function, the
fluctuations of the normalized log-Jacobian determinant vanish at fixed
$\epsilon>0$.
Note, however, that the present analysis is restricted to the replica-decoupled
RS saddle; it guarantees neither the global dominance of this saddle nor
uniform concentration in the limit of the regularization parameter.
The following argument is therefore an analytical check within the replica
method, not a rigorous probabilistic proof.

We now present the argument.
For a fixed configuration $\bm x$, consider the replica generating function of
$Z_{\mathcal J,\epsilon}$ introduced in
Eq.~\eqref{eq:expression-of-jacobian-by-gaussian},
\begin{align}
  \Lambda_{N,\epsilon}(n)
  :=
  \frac1N
  \log
  \E_J\!\left[
    Z_{\mathcal J,\epsilon}^{\,n}
  \right]
  \label{eq:supp-replica-generating-function}
\end{align}
Since $Z_{\mathcal J,\epsilon}^{\,n}=\exp[n\log Z_{\mathcal J,\epsilon}]$, the
cumulant expansion around $n=0$ gives
\begin{align}
  \Lambda_{N,\epsilon}(n)
  =
  \frac{n}{N}
  \E_J\!\left[
    \log Z_{\mathcal J,\epsilon}
  \right]
  +
  \frac{n^2}{2N}
  \operatorname{Var}_J\!\left(
    \log Z_{\mathcal J,\epsilon}
  \right)
  +O(n^3).
  \label{eq:supp-cumulant-expansion}
\end{align}
The term proportional to $n^2$ is the variance of $\log Z_{\mathcal J,\epsilon}$.
Therefore, if the extensive term proportional to $n^2$ vanishes in the large-$N$
replica action, we obtain
\begin{align}
  \frac1N
  \operatorname{Var}_J\!\left(
    \log Z_{\mathcal J,\epsilon}
  \right)
  \longrightarrow0
  \qquad
  (N\to\infty).
  \label{eq:supp-logZ-variance-vanishing}
\end{align}
Note that the argument so far holds for fixed $\epsilon>0$.
Accordingly, we first take the limit $N\to\infty$ at fixed $\epsilon>0$ and
then consider the limit $\epsilon\downarrow0$.
When this holds, we have
\begin{align}
  \operatorname{Var}_J\!\left[
    \frac1N\log Z_{\mathcal J,\epsilon}
  \right]
  =
  \frac1{N^2}
  \operatorname{Var}_J\!\left(
    \log Z_{\mathcal J,\epsilon}
  \right)
  \longrightarrow0
  \qquad
  (N\to\infty)
  \label{eq:supp-normalized-logZ-self-averaging}
\end{align}
Furthermore,
\begin{align}
  -\frac1N\log Z_{\mathcal J,\epsilon}
  =
  \frac{1}{2N}
  \log\det\!\left(
    \mathcal J^{\mathsf T}\mathcal J+\epsilon I
  \right)
\end{align}
and
\begin{align}
  \frac1N\log|\det\mathcal J|
  =
  -\lim_{\epsilon\downarrow0}
  \frac1N\log Z_{\mathcal J,\epsilon}
\end{align}
Therefore, if the extensive coefficient of $n^2$ vanishes for fixed
$\epsilon>0$ and, in addition, this concentration is assumed to persist in the
limit $\epsilon\downarrow0$, then
\begin{align}
  \operatorname{Var}_J\!\left[
    \frac1N\log|\det\mathcal J|
  \right]
  \longrightarrow0
  \qquad
  (N\to\infty)
\end{align}
which implies self-averaging of the original normalized log-determinant.
Thus, if Eq.~\eqref{eq:supp-logZ-variance-vanishing} can be established, it follows that the original quantity $N^{-1}\log \ab|\det \mathcal J|$ is also self-averaging.
In what follows, we show by a replica analysis that the term proportional to $n^2$ vanishes at fixed $\epsilon>0$; taking the limit $\epsilon\downarrow0$ afterwards then yields self-averaging of the original Jacobian determinant.

The disorder average, the introduction of replica order parameters, and the
saddle-point representation with conjugate variables required below are
identical to those derived in detail in Sec.~\ref{sec:supp-all-fixed-points}.
We therefore do not repeat these calculations here; after a brief summary, we
focus only on the replica off-diagonal sector relevant to self-averaging.
Introducing $n$ replicas, we defined the order parameters as
\begin{align}
  q_{ab}
  &=\frac1N\sum_i (\phi'(x_i))^2v_i^av_i^b,
  &
  p_{ab}
  &=\frac1N\sum_i\hat v_i^a\hat v_i^b,
  &
  r_{ab}
  &=\frac1N\sum_i \phi'(x_i)\hat v_i^av_i^b
  \label{eq:supp-replica-matrices}
\end{align}
The replicated partition function with these order parameters is given by
Eq.~\eqref{eq:supp-replicated-order-parameter-form}.
Its single-site integral is Eq.~\eqref{eq:supp-replicated-one-site-integral},
which also contains the usual Gaussian and Jacobian contributions.
The full replicated action is given by Eq.~\eqref{eq:supp-replicated-action},
and its form with the conjugate variables eliminated by
Eq.~\eqref{eq:supp-replicated-action-eliminated}.
To examine self-averaging, we need to evaluate the $n^2$ coefficient of the
replica generating function, as Eq.~\eqref{eq:supp-cumulant-expansion} shows.
With general replica order parameters, the number of terms in the sums over the
replica indices $a,b$ in the action itself depends on $n$, which makes an
explicit expansion around $n\to0$ difficult.
On the other hand, imposing the replica-diagonal ansatz from the outset would
remove the replica off-diagonal sector beforehand, making it impossible to
evaluate the $n^2$ coefficient including its contribution.
Since the replicated action is invariant under simultaneous permutations of all
replica indices, we use the replica-symmetric parametrization as an ansatz
motivated by this permutation symmetry.
Note, however, that permutation symmetry alone does not guarantee the global
dominance of this ansatz.
Using the replica-symmetric parametrization
\begin{align}
  \mathsf Q&=\chi_qI_n+q\bm1\bm1^{\mathsf T},
  &
  \mathsf P&=\chi_pI_n+p\bm1\bm1^{\mathsf T},
  &
  \mathsf R&=G_RI_n+r\bm1\bm1^{\mathsf T}
  \label{eq:supp-rs-ansatz}
\end{align}
the conjugate variables for the off-diagonal components satisfy
\begin{align}
  \hat q=g^2p,
  \qquad
  \hat p=g^2q,
  \qquad
  \hat r=\tau g^2r
  \label{eq:supp-offdiagonal-hat-relations}
\end{align}
Performing the sums over replica indices under this ansatz, we obtain
\begin{align}
  \sum_{a,b}p_{ab}q_{ab}
  &=n\chi_p\chi_q+n\chi_pq+n\chi_qp+n^2pq,
  \nonumber\\
  \sum_{a,b}r_{ab}r_{ba}
  &=nG_R^2+2nG_Rr+n^2r^2.
  \notag
\end{align}
The global terms in Eq.~\eqref{eq:supp-replicated-action-eliminated} are therefore
\begin{align}
  &-\frac{g^2}{2}\sum_{a,b}p_{ab}q_{ab}
   -\frac{\tau g^2}{2}\sum_{a,b}r_{ab}r_{ba}
  \notag\\
  &=-\frac{ng^2}{2}\left(\chi_p\chi_q+\chi_pq+\chi_qp\right)
    -\frac{n^2g^2}{2}pq
    -\frac{n\tau g^2}{2}\left(G_R^2+2G_Rr\right)
    -\frac{n^2\tau g^2}{2}r^2.
  \notag
\end{align}
Denoting by $\mathcal C_{2,\mathrm{glob}}$ the $n^2$ coefficient of the global terms and using the saddle-point conditions for the off-diagonal components, we obtain
\begin{align}
  \mathcal C_{2,\mathrm{glob}}
  &=
  \frac{g^2}{2}(pq+\tau r^2)
  -\frac12(\hat q q+\hat p p+2\hat r r)
  =-\frac{g^2}{2}(pq+\tau r^2),
  \label{eq:supp-global-n2}
\end{align}
where we have used Eq.~\eqref{eq:supp-offdiagonal-hat-relations} in the last equality.

This gives the $n^2$ coefficient of the global terms. The $n^2$ coefficient of the full action, however, also includes the contribution of the single-site integral, whose value at the replica-decoupled saddle we now examine.
Substituting the RS ansatz and the saddle-point conditions for the conjugate
variables into Eq.~\eqref{eq:supp-replicated-one-site-integral}, we find that
the quadratic form in replica space decomposes into the direction parallel to
$\bm1$ and the directions orthogonal to it.
The former is one-dimensional and the latter is $(n-1)$-dimensional.
Performing the Gaussian integrals, we obtain
\begin{align}
  \widetilde{\mathcal I}_i
  ={}&
  D_\epsilon(x_i)^{-(n-1)/2}
  \Big[
    \big(
      1-\tau g^2(G_R+nr)\phi'(x_i)
    \big)^2
  \notag\\
  &\qquad {}+\big(
      1+g^2(\chi_q+nq)
    \big)
    \big(
      \epsilon-g^2(\chi_p+np)\phi'(x_i)^2
    \big)
  \Big]^{-1/2}
  \notag
\end{align}
Expanding the logarithm around $n=0$ with the RS order parameters held fixed,
we obtain
\begin{align}
  &\frac1N\sum_i\log\widetilde{\mathcal I}_i
  \notag\\
  &=
  -\frac{n}{2N}\sum_i
  \log D_\epsilon(x_i)-
  \frac{n}{2N}\sum_i
  \frac{
    g^2q\big(\epsilon-g^2\chi_p\phi'(x_i)^2\big)
    -g^2p\phi'(x_i)^2(1+g^2\chi_q)
  }{
    D_\epsilon(x_i)
  }
  \notag\\
  &\quad+
  \frac{n}{N}\sum_i
  \frac{
    \tau g^2r\phi'(x_i)
    \big(1-\tau g^2G_R\phi'(x_i)\big)
  }{
    D_\epsilon(x_i)
  }
  \notag\\
  &\quad+
  \frac{n^2}{4N}\sum_i
  \frac{
    \begin{aligned}
    &\Big[
      g^2q\big(\epsilon-g^2\chi_p\phi'(x_i)^2\big)
      -g^2p\phi'(x_i)^2(1+g^2\chi_q)
      \\
      &\quad {}-2\tau g^2r\phi'(x_i)
      \big(1-\tau g^2G_R\phi'(x_i)\big)
    \Big]^2
    \end{aligned}
  }{
    D_\epsilon(x_i)^2
  }
  \notag\\
  &\quad-
  \frac{n^2g^4}{2N}\sum_i
  \frac{
    \phi'(x_i)^2(\tau^2r^2-pq)
  }{
    D_\epsilon(x_i)
  }
  +O(n^3).
  \notag
\end{align}
From this, we define the $n^2$ coefficient of the single-site term as
\begin{align}
  \mathcal C_{2,\mathrm{site}}
  ={}&
  \frac{1}{4N}\sum_i
  \frac{
    \begin{aligned}
    &\Big[
      g^2q\big(\epsilon-g^2\chi_p\phi'(x_i)^2\big)
      -g^2p\phi'(x_i)^2(1+g^2\chi_q)
      \\
      &\quad {}-2\tau g^2r\phi'(x_i)
      \big(1-\tau g^2G_R\phi'(x_i)\big)
    \Big]^2
    \end{aligned}
  }{
    D_\epsilon(x_i)^2
  }
  \nonumber\\
  &-
  \frac{g^4}{2N}\sum_i
  \frac{
    \phi'(x_i)^2(\tau^2r^2-pq)
  }{
    D_\epsilon(x_i)
  }
\end{align}
Combining this with the global term in Eq.~\eqref{eq:supp-global-n2}, we find that the total $n^2$ coefficient is
\begin{align}
  \mathcal C_2
  =
  \mathcal C_{2,\mathrm{glob}}
  +
  \mathcal C_{2,\mathrm{site}}
\end{align}
This is the $n^2$ coefficient of the replicated action with the conjugate variables eliminated.

Next, we evaluate $\mathcal C_2$ at the replica-decoupled saddle. Substituting the replica-decoupled saddle
\begin{align}
  q=p=r=0
  \label{eq:supp-replica-decoupled}
\end{align}
into Eq.~\eqref{eq:supp-global-n2} and into the single-site coefficient defined above, we obtain
\begin{align}
  \left.\mathcal C_{2,\mathrm{glob}}\right|_{q=p=r=0}
  =0,
  \qquad
  \left.\mathcal C_{2,\mathrm{site}}\right|_{q=p=r=0}
  =0,
  \qquad
  \left.\mathcal C_2\right|_{q=p=r=0}
  =0.
\end{align}
Therefore, the large-$N$ evaluation at the replica-decoupled saddle gives
\begin{align}
  \Lambda_{N,\epsilon}(n)
  =
  n\ell_{N,\epsilon}+o(n^2).
  \label{eq:supp-self-averaging-replica-result}
\end{align}
that is, the coefficient of $n^2$ vanishes.
According to Eq.~\eqref{eq:supp-cumulant-expansion}, the $n^2$ coefficient of
$\Lambda_{N,\epsilon}(n)$ is
$\operatorname{Var}_J(\log Z_{\mathcal J,\epsilon})/(2N)$.
Hence, if the above replica-decoupled saddle dominates the replica generating
function, self-averaging of the normalized log-determinant at fixed
$\epsilon>0$ is predicted.

Note, however, that what we have shown here is the vanishing of fluctuations in
the evaluation at the replica-decoupled saddle.
We do not analyze the possible existence of other saddles with nonzero replica
off-diagonal order parameters, nor whether the replica-decoupled saddle is
globally dominant over them; these questions are left for future work.

Moreover, using this result as Eq.~\eqref{eq:supp-self-averaging-assumption} in
the Kac--Rice calculation requires two further assumptions: that concentration
is preserved in the limit $\epsilon\downarrow0$ taken after $N\to\infty$, and
that no additional extensive fluctuations arise from the dependence of both the
fixed-point constraint and the determinant sector on the same $J$.
The argument in this section is therefore a saddle-point-level analytical check
of self-averaging, not a rigorous probabilistic proof.

\section{Complexity at a fixed spectral edge and stable fixed points}
\label{sec:supp-stable-fixed-points}

So far, we have counted all fixed points.
In this section, we introduce a method for counting fixed points with a prescribed spectral property of the Jacobian, and we obtain the stable fixed-point complexity from this spectrally constrained complexity.
Since the direct analysis of the stable fixed-point complexity below relies on the spectral edge lying on the real axis, it is restricted to $0\leq\tau\leq1$. Stable fixed points for negative $\tau$ are not covered by the direct analysis based on the real-axis EDE in this section.

The Jacobian at a fixed point $\bm x$ is
\begin{align}
  \mathcal J(\bm x)=-I+K(\bm x),
  \qquad
  K(\bm x)=J D(\bm x),
  \qquad
  D(\bm x)=\diag\!\left(
    \phi'(x_1),\ldots,\phi'(x_N)
  \right)
\end{align}
Hence, if $R_{\mathrm{K}}(\bm x)$ denotes the spectral edge of $K(\bm x)$, the
spectral edge of the Jacobian is
$-1+R_{\mathrm{K}}(\bm x)$.
In the sense of the large-$N$ bulk spectrum, the stability condition is
therefore
\begin{align}
  R_{\mathrm{K}}(\bm x)<1
\end{align}
.

If $R_{\mathrm K}(\bm x)$ could be obtained explicitly for each fixed-point
configuration $\bm x$, one could count only the fixed points whose spectral
edge equals $R$ by inserting into the Kac--Rice formula the constraint
\begin{align}
  \delta\!\left(
    R_{\mathrm K}(\bm x)-R
  \right)
\end{align}
which fixes the spectral edge to a given value $R$.
Counting fixed points for each $R$ in this way would yield the annealed
complexity $\Sigma(R)$, and imposing the stability condition $R<1$ would then
give the complexity of stable fixed points.

In general, however, it is not easy to obtain $R_{\mathrm K}(\bm x)$ directly
as a function of the fixed-point configuration $\bm x$.
First, since
\begin{align}
  K(\bm x)=J D(\bm x),
  \qquad
  D(\bm x)
  =
  \diag\!\left(
    \phi'(x_1),\ldots,\phi'(x_N)
  \right)
\end{align}
the statistical structure of $K$ itself depends on the fixed-point
configuration $\bm x$.
That is, the distribution of $\phi'(x_i)$ differs between fixed points, and the
spectral support of $K$ changes accordingly.

Second, since $K_{ij}=J_{ij}\phi'(x_j)$, its entries do not share a common
variance; instead, they have an inhomogeneous structure in which the variances
and transpose correlations depend on the site indices.
Indeed, for fixed $\bm x$,
\begin{align}
  \E_J[|K_{ij}|^2]
  &=
  \frac{g^2}{N}\phi'(x_j)^2,
  \\
  \E_J[K_{ij}K_{ji}]
  &=
  \frac{\tau g^2}{N}
  \phi'(x_i)\phi'(x_j)
\end{align}
Hence, $R_{\mathrm K}(\bm x)$ cannot be read off directly from the standard
circular or elliptic law.

We therefore use the extraspectral Dyson equation
(EDE)~\cite{10.1214/22-AAP1886}, which describes the spectral
support of non-Hermitian random matrices with entrywise inhomogeneous variance
and correlation profiles.
We first solve the EDE for a fixed configuration $\bm x$ to obtain the spectral
edge $R_{\mathrm K}(\bm x)$ of $K(\bm x)$.
We then incorporate the condition on $R_{\mathrm K}(\bm x)$ given by the EDE
into the Kac--Rice formula to construct the fixed-point complexity at a
prescribed spectral edge.

Below, we first derive a method for obtaining
$R_{\mathrm K}(\bm x)$ for a fixed configuration $\bm x$ using the EDE.
Next, we incorporate into the Kac--Rice formula the constraint
\begin{align}
  \delta\!\left(
    R_{\mathrm K}(\bm x)-R
  \right)
\end{align}
which fixes the spectral edge to an externally prescribed value $R$, and
construct the complexity $\Sigma(R)$ at given $R$.
Finally, we define the stable fixed-point complexity as
\begin{align}
  \Sigma_{\st}
  =
  \sup_{0<R<1}\Sigma(R)
\end{align}
.

\subsection{Extraspectral Dyson equation and the spectral edge}

In this subsection, we derive the equations that determine the spectral edge
of $K(\bm x)$ using the extraspectral Dyson equation
(EDE)~\cite{10.1214/22-AAP1886}, which can handle
inhomogeneous variance and transpose-correlation profiles.

We first derive the EDE boundary on the real axis.
In Sec.~\ref{sec:supp-real-axis-edge}, we show directly that, for
$0\leq\tau\leq1$, which is the range used here for the direct analysis of the
stable fixed-point complexity, this boundary coincides with the rightmost point
of the spectral domain determined by the EDE.
We also assume that the activation functions considered here are monotonically
nondecreasing, i.e.,
\begin{align}
  \phi'(x)\geq0
\end{align}
.

We first briefly summarize the general framework of the EDE used in
Ref.~\cite{10.1214/22-AAP1886}.
Consider a non-Hermitian random matrix $X$, and denote the variance of each
entry and the correlation between the transposed entries
$X_{ij}$ and $X_{ji}$ by
\begin{align}
  S_{ij}
  &:=
  \E\!\left[|X_{ij}|^2\right],
  &
  T_{ij}
  &:=
  \E\!\left[X_{ij}X_{ji}\right]
  \label{eq:supp-general-ST}
\end{align}
For the original coupling matrix $J$, the variances of the entries and the
correlations between transposed entries are independent of the site indices.
The EDE, however, can also handle inhomogeneous cases in which $S_{ij}$ and
$T_{ij}$ depend on $i,j$, such as $K(\bm x)=JD(\bm x)$ considered here.

We now consider the spectrum of $X$. We first fix a point $\zeta\in\mathbb C$
in the complex plane.
Here $\zeta$ is not an eigenvalue of $X$ itself but a probe point in the
complex spectral plane, used to determine whether that point lies outside the
spectral support or on its boundary.
For $\zeta$ outside the spectral support, we introduce the $\zeta$-dependent
auxiliary vector
\begin{align}
  \bm b(\zeta)
  =
  \left(
    b_1(\zeta),\ldots,b_N(\zeta)
  \right)^{\mathsf T}
\end{align}
This vector $\bm b(\zeta)$ encodes information corresponding to the resolvent and, for given $\zeta$, is determined as the solution
of~\cite{10.1214/22-AAP1886}
\begin{align}
  1+
  \left[
    \zeta+(T\bm b)_i
  \right]b_i
  =
  0,
  \qquad
  i=1,\ldots,N
  \label{eq:supp-ede-vector}
\end{align}
Equation~\eqref{eq:supp-ede-vector} does not directly give the spectral boundary
itself; rather, it determines the auxiliary vector $\bm b(\zeta)$ for a fixed
candidate point $\zeta$ in the complex plane.
We then introduce an additional condition that determines whether the resulting
$\bm b(\zeta)$ satisfies the spectral boundary condition.
For this boundary criterion, we use
\begin{align}
  D_{|\bm b|^2}
  :=
  \diag\!\left(
    |b_1|^2,\ldots,|b_N|^2
  \right)
\end{align}
We also denote the spectral radius of a matrix $M$ by
\begin{align}
  \rho(M)
  :=
  \max_{\lambda\in\sigma(M)}|\lambda|
\end{align}
In terms of these quantities, the physical solution of the EDE
satisfies~\cite{10.1214/22-AAP1886}
\begin{align}
  \rho\!\left(
    D_{|\bm b|^2}S
  \right)<1
\end{align}
for $\zeta$ outside the limiting spectral support, whereas at the spectral
boundary
\begin{align}
  \rho\!\left(
    D_{|\bm b|^2}S
  \right)=1
  \label{eq:supp-ede-boundary-general}
\end{align}
.

The procedure for determining the spectral boundary is therefore as follows:
first solve Eq.~\eqref{eq:supp-ede-vector} for each $\zeta$ to obtain
$\bm b(\zeta)$, and then search for $\zeta$ satisfying
Eq.~\eqref{eq:supp-ede-boundary-general}.
The set of $\zeta$ satisfying both conditions simultaneously gives the limiting
spectral boundary, and the point on it with the largest real part is the
spectral edge.

We now apply this general framework to the matrix used in this work,
\begin{align}
  K(\bm x)
  =
  JD(\bm x),
  \qquad
  D(\bm x)
  =
  \diag\!\left(
    \phi'(x_1),\ldots,\phi'(x_N)
  \right)
  \label{eq:supp-K-definition}
\end{align}
Throughout, the fixed-point configuration $\bm x$ is held fixed.
Since the matrix elements are $K_{ij}=J_{ij}\phi'(x_j)$,
the variance and transpose-correlation profiles defined in
Eq.~\eqref{eq:supp-general-ST} are
\begin{align}
  S_{ij}
  &=
  \E_J\!\left[|K_{ij}|^2\right]
  =
  \frac{g^2}{N}\phi'(x_j)^2,
  \label{eq:supp-S-profile}\\
  T_{ij}
  &=
  \E_J\!\left[K_{ij}K_{ji}\right]
  =
  \frac{\tau g^2}{N}
  \phi'(x_i)\phi'(x_j).
  \label{eq:supp-T-profile}
\end{align}
We substitute these into the general EDE,
Eq.~\eqref{eq:supp-ede-vector}, and the boundary condition,
Eq.~\eqref{eq:supp-ede-boundary-general}.
First, the quantity $(T\bm b)_i$ appearing in
Eq.~\eqref{eq:supp-ede-vector} is
\begin{align}
  (T\bm b)_i
  &=
  \sum_jT_{ij}b_j
  \nonumber\\
  &=
  \tau g^2\phi'(x_i)
  \left(
    \frac1N
    \sum_j\phi'(x_j)b_j
  \right).
\end{align}
We define
\begin{align}
  q
  :=
  \frac1N
  \sum_{j=1}^{N}
  \phi'(x_j)b_j
  \label{eq:supp-ede-q-definition}
\end{align}
Equation~\eqref{eq:supp-ede-vector} then becomes
\begin{align}
  1+
  \left[
    \zeta+\tau g^2\phi'(x_i)q
  \right]b_i
  =
  0
\end{align}
so that
\begin{align}
  b_i
  =
  -\frac{1}{
    \zeta+\tau g^2\phi'(x_i)q
  }.
  \label{eq:supp-ede-bi}
\end{align}
Substituting this back into Eq.~\eqref{eq:supp-ede-q-definition}, we obtain
\begin{align}
  q
  =
  -\frac1N
  \sum_{i=1}^{N}
  \frac{
    \phi'(x_i)
  }{
    \zeta+\tau g^2\phi'(x_i)q
  }.
  \label{eq:supp-ede-q-selfconsistency}
\end{align}
Thus, for the present model, the $N$-component EDE reduces to a
self-consistent equation for a single scalar variable $q$.

Next, we simplify
Eq.~\eqref{eq:supp-ede-boundary-general}
for the present model.
From Eq.~\eqref{eq:supp-S-profile},
\begin{align}
  \left(
    D_{|\bm b|^2}S
  \right)_{ij}
  =
  |b_i|^2
  \frac{g^2}{N}
  \phi'(x_j)^2.
\end{align}
This matrix has rank one, and its only nonzero eigenvalue is
\begin{align}
  \frac{g^2}{N}
  \sum_{i=1}^{N}
  \phi'(x_i)^2|b_i|^2
\end{align}
The spectral radius is therefore equal to this value, and the boundary
condition $\rho(D_{|\bm b|^2}S)=1$ becomes
\begin{align}
  1
  =
  \frac{g^2}{N}
  \sum_{i=1}^{N}
  \phi'(x_i)^2|b_i|^2
\end{align}
Substituting Eq.~\eqref{eq:supp-ede-bi} further gives
\begin{align}
  1
  =
  \frac{g^2}{N}
  \sum_{i=1}^{N}
  \frac{
    \phi'(x_i)^2
  }{
    \left|
      \zeta+\tau g^2\phi'(x_i)q
    \right|^2
  }.
  \label{eq:supp-ede-side}
\end{align}

In summary, the spectral boundary of $K(\bm x)$ for a fixed configuration
$\bm x$ is determined by the pairs $(\zeta,q)$ that simultaneously satisfy
\begin{align}
  q
  &=
  -\frac1N
  \sum_{i=1}^{N}
  \frac{
    \phi'(x_i)
  }{
    \zeta+\tau g^2\phi'(x_i)q
  },
  \label{eq:supp-ede-boundary-q}\\
  1
  &=
  \frac{g^2}{N}
  \sum_{i=1}^{N}
  \frac{
    \phi'(x_i)^2
  }{
    \left|
      \zeta+\tau g^2\phi'(x_i)q
    \right|^2
  }
  \label{eq:supp-ede-boundary-side}
\end{align}
The first equation is the self-consistency condition of the EDE for given
$\zeta$, and the second is the condition for that $\zeta$ to lie on the
spectral boundary.

We have thus derived the relations that determine whether an arbitrary point in the complex plane lies on the spectral boundary.
Below, we determine the boundary point on the physical branch on the real
axis; that this point is the rightmost point of the entire EDE spectral domain
is shown in Sec.~\ref{sec:supp-real-axis-edge}.
We denote this boundary point on the real axis by
\begin{align}
  \zeta
  =
  R_{\mathrm K}(\bm x)
\end{align}
We first consider the case $R_{\mathrm K}(\bm x)>0$ and treat the case
$R_{\mathrm K}=0$ as its limit.

When $\zeta$ is real, all coefficients in Eq.~\eqref{eq:supp-ede-boundary-q}
are also real.
Moreover, as described below, the physical EDE solution is selected by
continuously following the real solution from $R_{\mathrm K}\to+\infty$, so that
$q$ can also be taken real on the physical branch.
Equations~\eqref{eq:supp-ede-boundary-q}--\eqref{eq:supp-ede-boundary-side}
therefore become
\begin{align}
  q
  &=
  -\frac1N
  \sum_{i=1}^{N}
  \frac{
    \phi'(x_i)
  }{
    R_{\mathrm K}
    +\tau g^2\phi'(x_i)q
  },
  \label{eq:supp-ede-real-q}\\
  1
  &=
  \frac{g^2}{N}
  \sum_{i=1}^{N}
  \frac{
    \phi'(x_i)^2
  }{
    \left[
      R_{\mathrm K}
      +\tau g^2\phi'(x_i)q
    \right]^2
  }.
  \label{eq:supp-ede-real-boundary}
\end{align}
By solving these two equations simultaneously, we can thus obtain the EDE
boundary $R_{\mathrm K}(\bm x)$ on the real axis for a fixed configuration
$\bm x$. We show later that, for $0\leq\tau\leq1$, this is the rightmost point
of the spectral domain in the complex plane.

These are, however, nonlinear equations that can in general have multiple
algebraic solutions.
Therefore, merely selecting a solution of
Eqs.~\eqref{eq:supp-ede-real-q} and \eqref{eq:supp-ede-real-boundary}
does not determine which one is the physical EDE solution corresponding to the
exterior of the spectrum.
We therefore select the physical branch by continuously following the EDE
solution from $R_{\mathrm K}\to+\infty$, far away from the spectrum.

To this end, we first examine how each quantity scales with $R_{\mathrm K}$ when $R_{\mathrm K}$ is sufficiently large.
From Eq.~\eqref{eq:supp-ede-bi}, $b_i=O(R_{\mathrm K}^{-1})$, and hence
$q=O(R_{\mathrm K}^{-1})$ by Eq.~\eqref{eq:supp-ede-q-definition}.
Equation~\eqref{eq:supp-ede-bi} then gives
\begin{align}
  b_i
  =
  -\frac1{R_{\mathrm K}}
  +O(R_{\mathrm K}^{-3})
  <0
\end{align}
Since $\phi'(x_i)\geq0$, we obtain
\begin{align}
  q
  =
  \frac1N
  \sum_i
  \phi'(x_i)b_i
  <0
\end{align}

Next, we rewrite the simultaneous equations~\eqref{eq:supp-ede-real-q} and
\eqref{eq:supp-ede-real-boundary} by a change of variables that makes their structure more transparent.
Both equations share the denominator
$R_{\mathrm K}+\tau g^2\phi'(x_i)q$.
We therefore factor $R_{\mathrm K}$ out of this denominator, with the aim of
eventually eliminating $R_{\mathrm K}$ and reducing the problem to an equation
for a single variable.
Specifically, since $q<0$ on the physical branch, we define
\begin{align}
  m:=-q>0,
  \qquad
  y:=
  \frac{\tau g^2m}{R_{\mathrm K}}
  \label{eq:supp-y-definition}
\end{align}
We then have
\begin{align}
  R_{\mathrm K}
  +\tau g^2\phi'(x_i)q
  =
  R_{\mathrm K}
  \left[
    1-y\phi'(x_i)
  \right]
  \label{eq:supp-ede-denominator-y}
\end{align}
This transformation extracts the dependence on $R_{\mathrm K}$ from the
denominator and expresses the dependence on the fixed-point configuration
$\bm x$ as a sum of single-site functions at fixed $y$.
Consequently, the condition obtained by eventually eliminating $R_{\mathrm K}$
can be incorporated into the Kac--Rice formula as a macroscopic constraint.
Next, we consider the admissible range of $y$ on the physical branch.
As $R_{\mathrm K}\to+\infty$, we have
$q=O(R_{\mathrm K}^{-1})$, and hence
\begin{align}
  y
  =
  O(R_{\mathrm K}^{-2})
  \longrightarrow0 .
\end{align}
Therefore, for sufficiently large $R_{\mathrm K}$,
\begin{align}
  1-y\phi'(x_i)>0
  \qquad(\forall i)
\end{align}
We now decrease $R_{\mathrm K}$ from there while continuously following the same EDE solution.
If the sign of $1-y\phi'(x_i)$ were to change along the way, it would have to
pass through
\begin{align}
  1-y\phi'(x_i)=0
\end{align}
at some point.
By Eqs.~\eqref{eq:supp-ede-bi} and \eqref{eq:supp-ede-denominator-y}, however,
$b_i$ diverges at this point, so that the solution cannot be continuously
connected to a finite EDE solution outside the spectrum.
Hence, on the physical branch,
\begin{align}
  1-y\phi'(x_i)>0,
  \qquad
  i=1,\ldots,N
  \label{eq:supp-physical-denominator}
\end{align}

Furthermore, although we have introduced $y$ as an independent variable, its sign on the physical branch must be determined, since the conditions $m > 0$ and $R_{\mathrm K} > 0$ prevent it from taking arbitrary values.
From Eq.~\eqref{eq:supp-y-definition} with
$m>0$, $R_{\mathrm K}>0$, and $\tau\geq0$, we obtain
\begin{align}
  y\geq0
  \label{eq:supp-y-sign}
\end{align}
Therefore, $y$ on the physical branch must satisfy
Eqs.~\eqref{eq:supp-physical-denominator} and \eqref{eq:supp-y-sign}.
Below, we use these conditions to define the admissible domain of $y$.

We now summarize the results.
To obtain the spectral edge $R_{\mathrm K}(\bm x)$ for a fixed configuration
$\bm x$, we first define
\begin{align}
  A_N(\bm x,y)
  &:=
  \frac1N
  \sum_{i=1}^{N}
  \frac{
    \phi'(x_i)
  }{
    1-y\phi'(x_i)
  },
  \label{eq:supp-AN-definition}\\
  B_N(\bm x,y)
  &:=
  \frac1N
  \sum_{i=1}^{N}
  \frac{
    \phi'(x_i)^2
  }{
    [1-y\phi'(x_i)]^2
  }
  \label{eq:supp-BN-definition}
\end{align}
Equations~\eqref{eq:supp-ede-real-q} and
\eqref{eq:supp-ede-real-boundary} can then be written as
\begin{align}
  yR_{\mathrm K}^2
  &=
  \tau g^2A_N(\bm x,y),
  \label{eq:supp-ede-y-equation}\\
  R_{\mathrm K}^2
  &=
  g^2B_N(\bm x,y)
  \label{eq:supp-ede-R-equation}
\end{align}
Eliminating $R_{\mathrm K}$ from these equations yields
\begin{align}
  C_N(\bm x,y)
  &:=
  yB_N(\bm x,y)
  -\tau A_N(\bm x,y)
  =0
  \label{eq:supp-CN-definition}
\end{align}

In practice, therefore, the spectral edge is obtained by first solving
\begin{align}
  C_N(\bm x,y)=0
\end{align}
for $y$ and selecting, among its solutions, the physical root $y_*(\bm x)$ satisfying
\begin{align}
  y
  &\geq0,
  &
  1-y\phi'(x_i)
  &>0
  \qquad(\forall i)
  \label{eq:supp-physical-ede-root}
\end{align}
The spectral edge is then obtained from
\begin{align}
  R_{\mathrm K}(\bm x)
  =
  g\sqrt{
    B_N\!\left(
      \bm x,y_*(\bm x)
    \right)
  }
  \label{eq:supp-REDE-from-BN}
\end{align}
.

\subsection{Verification that the spectral edge lies on the real axis}
\label{sec:supp-real-axis-edge}

In the previous subsection, we obtained the EDE boundary on the real axis, but
in general it need not be the rightmost point of the entire spectral domain in
the complex plane.
In this subsection, exploiting the special structure of the scalar EDE of the
present model, we show directly that, for any fixed configuration $\bm x$ with
$\phi'(x_i)\geq0$ and $0\leq\tau\leq1$, the EDE boundary on the real axis
coincides with the rightmost point of the entire spectral domain.

The strategy of the proof is to show that, for the boundary $R_{\mathrm K}$
obtained on the positive real axis, every complex number $\zeta$ with
$|\zeta|>R_{\mathrm K}$ lies outside the EDE spectral domain.
Specifically, we construct the physical solution of the EDE in this region and
show that the left-hand side of the spectral boundary condition is less than
$1$.
Since $\zeta=R_{\mathrm K}$ satisfies the boundary condition, we can then
conclude that the rightmost point of the spectral domain lies on the positive
real axis.

Consider an arbitrary fixed configuration $\bm x$ and $0\leq\tau\leq1$, and take
the positive real-axis boundary $R_{\mathrm K}(\bm x)>0$ obtained on the
physical branch from
Eqs.~\eqref{eq:supp-ede-real-q}--\eqref{eq:supp-ede-real-boundary}.
In terms of $m=-q>0$ introduced in Eq.~\eqref{eq:supp-y-definition}, we have at
this point
\begin{align}
  m
  &=\frac1N\sum_{i=1}^{N}
    \frac{\phi'(x_i)}{R_{\mathrm K}-\tau g^2\phi'(x_i)m},
  \label{eq:supp-real-axis-proof-m}\\
  1
  &=\frac{g^2}{N}\sum_{i=1}^{N}
    \frac{\phi'(x_i)^2}
    {[R_{\mathrm K}-\tau g^2\phi'(x_i)m]^2}.
  \label{eq:supp-real-axis-proof-boundary}
\end{align}
Moreover, the physical-branch condition~\eqref{eq:supp-physical-denominator} gives
\begin{align}
  R_{\mathrm K}-\tau g^2\phi'(x_i)m>0
  \qquad (\forall i)
  \label{eq:supp-real-axis-proof-positive}
\end{align}
In what follows, $R_{\mathrm K}$ denotes $R_{\mathrm K}(\bm x)$.

Next, consider a complex number $\zeta$, not necessarily on the real axis, with
$|\zeta|>R_{\mathrm K}$.
As a trial value for the map defined below, we take an arbitrary complex number
$w$ with $|w|\leq m$.
This trial value is chosen independently of the real-axis solution $q=-m$ and
is also to be distinguished from the EDE solution $q(\zeta)$ for complex
$\zeta$.
For this $w$, using $\tau\geq0$ and
Eq.~\eqref{eq:supp-real-axis-proof-positive}, we obtain
\begin{align}
  |\zeta+\tau g^2\phi'(x_i)w|
  &\geq |\zeta|-\tau g^2\phi'(x_i)|w|\\
  &\geq |\zeta|-\tau g^2\phi'(x_i)m\\
  &>R_{\mathrm K}-\tau g^2\phi'(x_i)m>0
  \label{eq:supp-real-axis-proof-denominator}
\end{align}
where we have used the reverse triangle inequality, $|w|\leq m$, and
$|\zeta|>R_{\mathrm K}$, in that order. The final positivity follows from the
physical-branch condition~\eqref{eq:supp-real-axis-proof-positive}.

Equation~\eqref{eq:supp-ede-q-selfconsistency} is a fixed-point equation
stating that, for fixed $\zeta$, substituting $q$ into the right-hand side
returns $q$.
We therefore consider the map obtained by substituting an arbitrary trial value
$w$ into the right-hand side.
If this map sends the disk $|w|\leq m$ into itself and is a contraction, the
Banach fixed-point theorem guarantees a unique EDE solution in the disk.
Indeed, using the above bound on the denominator, the map satisfies
\begin{align}
  \left| -\frac1N\sum_{i=1}^{N}
    \frac{\phi'(x_i)}{\zeta+\tau g^2\phi'(x_i)w} \right|
  &\leq \frac1N\sum_{i=1}^{N}
    \frac{\phi'(x_i)}{|\zeta|-\tau g^2\phi'(x_i)m}\\
  &<\frac1N\sum_{i=1}^{N}
    \frac{\phi'(x_i)}{R_{\mathrm K}-\tau g^2\phi'(x_i)m}
   =m
  \label{eq:supp-real-axis-proof-selfmap}
\end{align}
so that the disk $|w|\leq m$ is mapped into itself.

Moreover, within the same disk, the complex derivative of this map with respect
to $w$ satisfies
\begin{align}
  &\left|
    \frac{\partial}{\partial w}
    \left[-\frac1N\sum_{i=1}^{N}
      \frac{\phi'(x_i)}{\zeta+\tau g^2\phi'(x_i)w}
    \right]\right|\\
  &\qquad\leq\frac{\tau g^2}{N}\sum_{i=1}^{N}
    \frac{\phi'(x_i)^2}
    {[|\zeta|-\tau g^2\phi'(x_i)m]^2}
    <1
  \label{eq:supp-real-axis-proof-contraction}
\end{align}
The last inequality follows from
Eq.~\eqref{eq:supp-real-axis-proof-boundary} and
$|\zeta|>R_{\mathrm K}$ for $\tau>0$, whereas for $\tau=0$ the left-hand side
vanishes.
The right-hand side of Eq.~\eqref{eq:supp-real-axis-proof-contraction} is
independent of $w$ and bounds the modulus of the derivative uniformly below $1$
over the entire disk.
Since the disk is convex, integrating the derivative along the segment
connecting any two points in the disk shows that the distance between their
images is smaller than the original distance.
Hence, this map is a contraction on $|w|\leq m$.
By the Banach fixed-point theorem, a unique EDE solution $q(\zeta)$ therefore
exists in this disk for $|\zeta|>R_{\mathrm K}$.
Moreover, since $q(\zeta)\to0$ as $|\zeta|\to\infty$, this solution corresponds
to the physical branch of the EDE that is continuously connected to infinity.

Since this physical-branch solution satisfies $|q(\zeta)|\leq m$, the quantity
appearing in the EDE spectral boundary criterion satisfies
\begin{align}
  &\frac{g^2}{N}\sum_{i=1}^{N}
    \frac{\phi'(x_i)^2}
    {|\zeta+\tau g^2\phi'(x_i)q(\zeta)|^2}\\
  &\qquad\leq\frac{g^2}{N}\sum_{i=1}^{N}
    \frac{\phi'(x_i)^2}
    {[|\zeta|-\tau g^2\phi'(x_i)m]^2}\\
  &\qquad<\frac{g^2}{N}\sum_{i=1}^{N}
    \frac{\phi'(x_i)^2}
    {[R_{\mathrm K}-\tau g^2\phi'(x_i)m]^2}
  =1
  \label{eq:supp-real-axis-proof-exterior}
\end{align}
This means that the condition for lying outside the spectral support is
satisfied. Hence, all $\zeta$ with $|\zeta|>R_{\mathrm K}$ lie outside the EDE
spectral domain. At $\zeta=R_{\mathrm K}$, on the other hand, the boundary
condition holds by Eq.~\eqref{eq:supp-real-axis-proof-boundary}.
Therefore, the spectral domain determined by the EDE is contained in
$|\zeta|\leq R_{\mathrm K}$, and the point with the largest real part is
$R_{\mathrm K}$ on the positive real axis.
This argument applies to any fixed configuration $\bm x$ satisfying
$\phi'(x_i)\geq0$ and requires no additional regularity conditions on the index
dependence of $\phi'(x_i)$.
When all $\phi'(x_i)$ vanish, $K(\bm x)=0$ and the edge is zero, consistent with
the above result.

In particular, for $\tau=1$, we have $J=J^{\mathsf T}$, and
$JD$ has the same eigenvalues as the real symmetric matrix $D^{1/2}JD^{1/2}$.
All eigenvalues are therefore real, so that the spectral edge lies on the real
axis even at any finite $N$, as can be seen directly without using the EDE.
The case $\tau=1$ is also covered by the above proof for the EDE.
For $\tau<0$, in contrast, the comparison in
Eq.~\eqref{eq:supp-real-axis-proof-denominator} cannot be used in the same
form, and this case lies outside the scope of the proof in this subsection.

What we have shown directly here concerns the rightmost point of the spectral
domain determined by the scalar EDE of the present model for fixed $\bm x$.
The correspondence between the EDE and the spectrum of the actual random matrix
$JD(\bm x)$ under the fixed-point condition, as well as a probabilistic
justification that includes the corrections arising from the diagonal elements
$J_{ii}=0$, are separate issues.
In our calculation of the stable fixed-point complexity, we follow the
standard EDE-based framework on these points and adopt the above real-axis edge
for $0\leq\tau\leq1$.

\subsection{Complexity $\Sigma(R)$ at a fixed spectral edge $R$}
\label{sec:supp-R-complexity}

We now construct the number of fixed points whose spectral edge is fixed to an
externally prescribed value $R$.
Denoting by $R_{\mathrm{K}}(\bm x)$ the actual spectral edge determined by the
fixed-point configuration $\bm x$, we formally define
\begin{align}
  \mathcal N_N(R)
  :=
  \int_{\mathbb R^N}
  \dd\bm x\,
  |\det\mathcal J(\bm x)|
  \prod_{i=1}^{N}
  \delta\!\left(
    F_i(\bm x)
  \right)
  \delta\!\left(
    R_{\mathrm{K}}(\bm x)-R
  \right)
  \label{eq:supp-R-resolved-definition}
\end{align}
where $F_i(\bm x):=-x_i+\sum_jJ_{ij}\phi(x_j)$ is the left-hand side of the fixed-point equation~\eqref{eq:supp-fixed-point-map}.
The corresponding annealed complexity is
\begin{align}
  \Sigma(R)
  :=
  \lim_{N\to\infty}
  \frac1N
  \log
  \E_J[\mathcal N_N(R)].
  \label{eq:supp-R-complexity-definition}
\end{align}
However, Eq.~\eqref{eq:supp-R-resolved-definition} as it stands is not suitable
for an actual Kac--Rice calculation, because $R_{\mathrm K}(\bm x)$ is not an
explicit single-site function of $\bm x$ but is defined implicitly through the
physical root $y_*(\bm x)$ of the EDE introduced in the previous subsections.

In what follows, we therefore use the expressions obtained above,
\begin{align}
  C_N(\bm x,y_*)=0,
  \qquad
  R_{\mathrm K}(\bm x)
  =
  g\sqrt{
    B_N(\bm x,y_*)
  }
\end{align}
to transform $\delta(R_{\mathrm K}(\bm x)-R)$ step by step into a form suitable
for the Kac--Rice calculation.
Specifically, we first introduce $y$ as an independent integration variable and
then rewrite the self-consistency condition $C_N=0$ of the EDE and the
spectral-edge condition $B_N=R^2/g^2$ as macroscopic constraints expressed by
delta functions.
This eventually yields a form that can be reduced to single-site integrals by
introducing the usual conjugate variables.
From the results above, if, for fixed $\bm x$, $y_*(\bm x)$ denotes the physical
simple root of
\begin{align}
  C_N\!\left(
    \bm x,y_*(\bm x)
  \right)=0
\end{align}
the spectral edge is
\begin{align}
  R_{\mathrm{K}}(\bm x)
  =
  g\sqrt{
    B_N\!\left(
      \bm x,y_*(\bm x)
    \right)
  }.
\end{align}
Hence, the chain of dependence is
\begin{align}
  \bm x
  \longmapsto
  y_*(\bm x)
  \longmapsto
  B_N\!\left(\bm x,y_*(\bm x)\right)
  \longmapsto
  R_{\mathrm{K}}(\bm x)
\end{align}
Since $y_*(\bm x)$ is an implicit function of $\bm x$, however, it is difficult
to incorporate
$\delta(R_{\mathrm{K}}(\bm x)-R)$
into the Kac--Rice integral as it stands.

We therefore introduce the auxiliary variable $y$ as an independent integration
variable. Inserting the identity
\begin{align}
  1
  =
  \int_{-\infty}^{\infty}
  \dd y\,
  \delta\!\left(
    y-y_*(\bm x)
  \right)
\end{align}
we obtain
\begin{align}
  \delta\!\left(
    R_{\mathrm{K}}(\bm x)-R
  \right)
  =
  \int_{-\infty}^{\infty}
  \dd y\,
  \delta\!\left(
    y-y_*(\bm x)
  \right)
  \delta\!\left(
    g\sqrt{B_N(\bm x,y)}-R
  \right).
  \label{eq:supp-R-delta-y-insertion}
\end{align}
This allows us to treat $y$ as an independent integration variable instead of
dealing directly with the implicit function $y_*(\bm x)$ of $\bm x$.

Although $y$ itself is now an independent integration variable, the implicitly
defined, $\bm x$-dependent root still remains in
\begin{align}
  \delta\!\left(
    y-y_*(\bm x)
  \right)
\end{align}
in the form of $y_*(\bm x)$.
Therefore, even at this stage, it is difficult to decompose the Kac--Rice
integral into single-site integrals.

We therefore use the fact that $y_*(\bm x)$ is defined as the physical root of
\begin{align}
  C_N(\bm x,y)=0
\end{align}
and rewrite $\delta(y-y_*(\bm x))$ as $\delta(C_N(\bm x,y))$ using the
change-of-variables formula for delta functions.

Denoting all simple roots of $C_N(\bm x,y)=0$ by $y_\alpha(\bm x)$, we have
\begin{align}
  \left|
    \partial_yC_N(\bm x,y)
  \right|
  \delta\!\left(
    C_N(\bm x,y)
  \right)
  =
  \sum_\alpha
  \delta\!\left(
    y-y_\alpha(\bm x)
  \right).
\end{align}
This suggests that $\delta(y - y_*(\bm x))$ could be rewritten in terms of $\delta\ab(C_N(\bm x,y))$.
However, the right-hand side also includes algebraic roots that do not belong to the physical branch, so this rewriting cannot be performed naively.
To select only the physical root $y_*(\bm x)$ of the EDE, we must
simultaneously impose the physical-branch conditions derived above.

As shown above, the physical root for $0<\tau\leq1$ considered here satisfies
\begin{align}
  y>0,
  \qquad
  1-y\phi'(x_i)>0
  \quad(\forall i)
\end{align}
We therefore define the indicator function for these conditions as
\begin{align}
  \chi_{\mathrm{phys}}(\bm x,y)
  :=
  \mathbf1_{\mathcal D_\tau}(y)
  \prod_{i=1}^{N}
  \Theta\!\left(
    1-y\phi'(x_i)
  \right),
  \label{eq:supp-physical-indicator}
\end{align}
where
\begin{align}
  \mathcal D_\tau
  :=
  [0,\infty),
  \qquad 0<\tau\leq1
  \label{eq:supp-y-domain}
\end{align}
Here we consider $0<\tau\leq1$; for $\tau=0$, $y=0$ is determined directly, as
shown above, so that the following selection of the physical root is
unnecessary.

Assuming that a unique simple root exists inside the physical domain
$\chi_{\mathrm{phys}}=1$, we can single out the physical root $y_*(\bm x)$ as
\begin{align}
  \delta\!\left(
    y-y_*(\bm x)
  \right)
  =
  \chi_{\mathrm{phys}}(\bm x,y)
  \left|
    \partial_yC_N(\bm x,y)
  \right|
  \delta\!\left(
    C_N(\bm x,y)
  \right).
  \label{eq:supp-delta-physical-root}
\end{align}
We have thus rewritten the delta function in $y_*(\bm x)$ as a delta function in $C_N(\bm x, y)$.

To proceed further, we also transform the delta function involving $B_{N}$ and $R$. For $R>0$,
\begin{align}
  \delta\!\left(
    g\sqrt{B_N(\bm x,y)}-R
  \right)
  =
  \frac{2R}{g^2}
  \delta\!\left(
    B_N(\bm x,y)-\frac{R^2}{g^2}
  \right).
  \label{eq:supp-R-delta-B}
\end{align}
Hence, when the physical root is a unique simple root, we can write
\begin{align}
  \mathcal N_N(R)
  ={}&
  \frac{2R}{g^2}
  \int\dd\bm x
  \int_{-\infty}^{\infty}\dd y\,
  |\det\mathcal J(\bm x)|
  \prod_i\delta\!\left(F_i(\bm x)\right)
  \nonumber\\
  &\times
  \mathbf1_{\mathcal D_\tau}(y)
  \prod_i
  \Theta\!\left(
    1-y\phi'(x_i)
  \right)
  \left|
    \partial_yC_N(\bm x,y)
  \right|
  \nonumber\\
  &\times
  \delta\!\left(
    C_N(\bm x,y)
  \right)
  \delta\!\left(
    B_N(\bm x,y)-\frac{R^2}{g^2}
  \right).
  \label{eq:supp-R-resolved-KR-exact}
\end{align}

Here
$C_N(\bm x,y)=O(1)$, and
$|\partial_yC_N|=O(1)$ as long as the physical root does not approach a
multiple root or a pole.
The factor $2R/g^2$ is also subexponential in $N$.
These factors can therefore be omitted as $\exp[o(N)]$ prefactors when only the
leading exponent of the complexity is sought.

To exponential accuracy, we thus have
\begin{align}
  \mathcal N_N(R)
  \asymp{}&
  \int\dd\bm x
  \int_{\mathcal D_\tau}\dd y\,
  |\det\mathcal J(\bm x)|
  \prod_i\delta\!\left(F_i(\bm x)\right)
  \nonumber\\
  &\times
  \prod_i
  \Theta\!\left(
    1-y\phi'(x_i)
  \right)
  \delta\!\left(
    C_N(\bm x,y)
  \right)
  \delta\!\left(
    B_N(\bm x,y)-\frac{R^2}{g^2}
  \right).
  \label{eq:supp-R-resolved-KR}
\end{align}
The two EDE constraints
$\delta(C_N)$ and
$\delta(B_N-R^2/g^2)$ are constraints on empirical averages and can therefore
be incorporated into the single-site integral by introducing conjugate
variables.
Specifically, using $O_A(x;y)$ and $O_B(x;y)$ defined below, we can write
$C_N=N^{-1}\sum_i[yO_B(x_i;y)-\tau O_A(x_i;y)]$ and
$B_N=N^{-1}\sum_iO_B(x_i;y)$.
Representing the two delta functions exponentially with the conjugate variables
$\lambda_y,\lambda_R$, we find that the exponent becomes
\begin{align}
  &N\lambda_y C_N
  +N\lambda_R\left(B_N-\frac{R^2}{g^2}\right)
  \nonumber\\
  &\quad={}
  \sum_{i=1}^{N}\Bigl\{
    \lambda_y[yO_B(x_i;y)-\tau O_A(x_i;y)]
    +\lambda_R O_B(x_i;y)
  \Bigr\}
  -N\lambda_R\frac{R^2}{g^2}
\end{align}
Incorporating the $x_i$-dependent terms into the single-site integral, we
obtain $I_{G_I}^{(R)}(y)$ and
$\mathcal S_{G_I}^{(R)}(y)$ as follows:
\begin{align}
  O_A(x;y)
  &:=
  \frac{\phi'(x)}{1-y\phi'(x)},
  &
  O_B(x;y)
  &:=
  \frac{\phi'(x)^2}{[1-y\phi'(x)]^2}.
  \label{eq:supp-OA-OB}
\end{align}
\begin{align}
  &I_{G_I}^{(R)}(y)
   \notag \\
  &=\int_{-\infty}^{\infty}
  \frac{\dd x}{\sqrt{2\pi g^2Q_{\phi}}}
  \Theta\!\left(1-y\phi'(x)\right)
  \sqrt{D_{G_I}(x)}
  \nonumber\\
  &\times
  \exp\!\left(
    -\frac{
      [x-\tau g^2Q_{\hat x\phi}\phi(x)]^2
    }{2g^2Q_{\phi}}
    +\frac{g^2Q_{\hat x}}{2}\phi(x)^2
    +\lambda_y
  \left(
    yO_B(x;y)-\tau O_A(x;y)
  \right)
  +
  \lambda_R O_B(x;y)
  \right).
  \label{eq:supp-R-one-site-integral}
\end{align}
\begin{align}
  \mathcal S_{G_I}^{(R)}(y)
  =
  \frac{g^2}{2}
  \left(
    \tau G_R^2
    -Q_{\hat x}Q_{\phi}
    -\tau Q_{\hat x\phi}^2
  \right)
  -\frac{G_I}{2}
  +\log I_{G_I}^{(R)}(y)
  -\lambda_R\frac{R^2}{g^2}.
  \label{eq:supp-R-action}
\end{align}
Here $\mathcal S_{G_I}^{(R)}(y)$ is the saddle-point action, which depends on
the order parameters and their conjugates and represents the function before
the saddle-point evaluation. In contrast, $\Sigma(R)$ is the exponential growth
rate of the number of fixed points obtained after finding the saddle point of
this action and selecting the physical root of the EDE and the appropriate
branch of solutions. In what follows, we use $\mathcal S$ for actions before the
saddle-point evaluation and $\Sigma$ for the complexities obtained from them.
We define the normalized average corresponding to
Eq.~\eqref{eq:supp-R-one-site-integral} as
\begin{align}
  &\langle A(x)\rangle_{G_I,R,y} \notag \\
  &:={}
  \frac{1}{I_{G_I}^{(R)}(y)}
  \int_{-\infty}^{\infty}
  \frac{\dd x}{\sqrt{2\pi g^2Q_{\phi}}}
  \Theta\!\left(1-y\phi'(x)\right)
  \sqrt{D_{G_I}(x)}
  \nonumber\\
  &\times
  \exp\!\left(
    -\frac{
      [x-\tau g^2Q_{\hat x\phi}\phi(x)]^2
    }{2g^2Q_{\phi}}
    +\frac{g^2Q_{\hat x}}{2}\phi(x)^2\right.
  \notag\\
  &\qquad \left.{}+\lambda_y
  \left(
    yO_B(x;y)-\tau O_A(x;y)
  \right)
  +
  \lambda_R O_B(x;y)
  \right)
  A(x)
  \label{eq:supp-R-average}
\end{align}
For fixed $y$ and $R$, the saddle-point equations for
$Q_{\hat x}$, $Q_{\phi}$, $Q_{\hat x\phi}$, $G_R$,
$\lambda_y$, and $\lambda_R$ are
\begin{align}
  Q_{\phi}
  &=
  \left\langle
    \phi(x)^2
  \right\rangle_{G_I,R,y},
  \label{eq:supp-R-saddle-Qphi}\\
  Q_{\hat x\phi}
  &=
  \left\langle
    \frac{
      [x-\tau g^2Q_{\hat x\phi}\phi(x)]\phi(x)
    }{
      g^2Q_{\phi}
    }
  \right\rangle_{G_I,R,y},
  \label{eq:supp-R-saddle-Qhatxphi}\\
  Q_{\hat x}
  &=
  \left\langle
    \frac{
      [x-\tau g^2Q_{\hat x\phi}\phi(x)]^2
    }{
      g^4Q_{\phi}^2
    }
    -\frac{1}{g^2Q_{\phi}}
  \right\rangle_{G_I,R,y},
  \label{eq:supp-R-saddle-Qhatx}\\
  G_R
  &=
  \left\langle
    \frac{
      [1-\tau g^2G_R\phi'(x)]\phi'(x)
    }{
      D_{G_I}(x)
    }
  \right\rangle_{G_I,R,y},
  \label{eq:supp-R-saddle-GR}\\
  0
  &=
  \left\langle
    yO_B(x;y)-\tau O_A(x;y)
  \right\rangle_{G_I,R,y},
  \label{eq:supp-R-saddle-lambda-y}\\
  \frac{R^2}{g^2}
  &=
  \left\langle
    O_B(x;y)
  \right\rangle_{G_I,R,y}.
  \label{eq:supp-R-saddle-lambda-R}
\end{align}
On the nontrivial branch $G_I>0$, the saddle-point condition for $G_I$,
\begin{align}
  1
  =
  g^2
  \left\langle
    \frac{\phi'(x)^2}{D_{G_I}(x)}
  \right\rangle_{G_I,R,y}
  \label{eq:supp-R-GI-saddle}
\end{align}
must additionally be satisfied.
On the trivial branch, by contrast, we set $G_I=0$ and do not impose
Eq.~\eqref{eq:supp-R-GI-saddle}.
Note that $y$ is not a variable determined from the usual stationarity
equations as an order parameter of the fixed-point distribution, but an
auxiliary variable representing the physical root of the EDE at finite $N$.
Moreover, the integration domain of the single-site integral itself depends on
$y$ through
$\Theta(1-y\phi'(x))$.
Therefore, rather than selecting the physical root merely by formal
differentiation with respect to $y$, we solve the inner saddle-point problem
with each $y$ treated as an external parameter, and then select the largest
exponent among the solutions that satisfy the physical conditions.

\subsection{Stable fixed-point complexity and marginal stability}
\label{sec:supp-marginal}

Building on the results above, we now consider how to obtain the stable fixed-point complexity from the complexity at prescribed $R$.
Since $\mathcal J=-I+JD$, linearly stable fixed points satisfy $R<1$.
The stable fixed-point complexity is therefore, in principle, given by
\begin{align}
  \Sigma_{\st}
  =
  \sup_{0<R<1}\Sigma(R).
  \label{eq:supp-stable-exact}
\end{align}
Indeed, if the spectral edge of $K=JD$ satisfies $R<1$, the spectral edge of the
Jacobian is $-1+R<0$, and the fixed point is linearly stable.

Strictly speaking, the above maximization must be performed. However, it is difficult to determine the order parameters under the constraint $0<R<1$ and then maximize over $R$ analytically for general parameters.
We therefore further assume that, in the large-$N$ limit, the fixed points that
exponentially dominate the stable sector accumulate not in the interior of the
stable region but at the boundary
$R\uparrow1$, where linear stability is lost.
That is, we assume that the most numerous stable fixed points are marginally
stable, with the spectral edge of the Jacobian approaching $0^{-}$.
Under this assumption, the supremum in Eq.~\eqref{eq:supp-stable-exact} is
attained at the boundary of the stable region, and
\begin{align}
  \Sigma_{\st}
  =
  \lim_{R\uparrow1}\Sigma(R)
  =
  \Sigma(1)
  \label{eq:supp-marginal-assumption}
\end{align}
This marginal-stability assumption is independent of the argument in the
previous subsection that identifies the spectral edge on the real axis.
In this work, we use this assumption to evaluate the stable fixed-point
complexity. At the end of this subsection, we check it numerically by
evaluating $\Sigma(R)$ over $0<R\leq1$.

We now examine the relations among the variables under this assumption,
focusing on the relation between the physical root $y$ of the EDE at $R=1$ and
$G_R$ in the determinant sector.
We first consider the trivial branch $G_I=0$.
At $R=1$,
Eq.~\eqref{eq:supp-R-saddle-lambda-R} gives
\begin{align}
  1
  =
  g^2
  \left\langle
    \frac{
      \phi'(x)^2
    }{
      [1-y\phi'(x)]^2
    }
  \right\rangle_{0,1,y}.
  \label{eq:supp-R1-ede-boundary}
\end{align}
and
Eq.~\eqref{eq:supp-R-saddle-lambda-y} gives
\begin{align}
  0
  &=
  y
  \left\langle
    \frac{
      \phi'(x)^2
    }{
      [1-y\phi'(x)]^2
    }
  \right\rangle_{0,1,y}
  -
  \tau
  \left\langle
    \frac{
      \phi'(x)
    }{
      1-y\phi'(x)
    }
  \right\rangle_{0,1,y}.
\end{align}
Using the first equation, we obtain
\begin{align}
  y
  =
  \tau g^2
  \left\langle
    \frac{
      \phi'(x)
    }{
      1-y\phi'(x)
    }
  \right\rangle_{0,1,y}.
  \label{eq:supp-y-selfconsistency-R1}
\end{align}

On the trivial branch $G_I=0$, on the other hand,
Eq.~\eqref{eq:supp-R-saddle-GR} becomes
\begin{align}
  G_R
  =
  \left\langle
    \frac{
      \phi'(x)
    }{
      1-\tau g^2G_R\phi'(x)
    }
  \right\rangle_{0,1,y},
\end{align}
that is,
\begin{align}
  \tau g^2G_R
  =
  \tau g^2
  \left\langle
    \frac{
      \phi'(x)
    }{
      1-\tau g^2G_R\phi'(x)
    }
  \right\rangle_{0,1,y}.
  \label{eq:supp-GR-selfconsistency-R1}
\end{align}

Thus, $y$ and $\tau g^2G_R$ satisfy physical self-consistent equations of the
same form under the same single-site measure.
Assuming that the physical root is unique, we obtain
\begin{align}
  y=\tau g^2G_R
  \label{eq:supp-y-equals-GR}
\end{align}
Substituting Eq.~\eqref{eq:supp-y-equals-GR} into the EDE boundary condition at
$R=1$, Eq.~\eqref{eq:supp-R1-ede-boundary}, we obtain
\begin{align}
  1
  =
  g^2
  \left\langle
    \frac{
      \phi'(x)^2
    }{
      [1-\tau g^2G_R\phi'(x)]^2
    }
  \right\rangle_{0,1,y}.
\end{align}
On the trivial branch $G_I=0$,
\begin{align}
  D_0(x)
  =
  [1-\tau g^2G_R\phi'(x)]^2
\end{align}
so that
\begin{align}
  1
  =
  g^2
  \left\langle
    \frac{\phi'(x)^2}{D_0(x)}
  \right\rangle_{0,1,y}.
  \label{eq:supp-R1-branch-contact}
\end{align}

This coincides with the condition for the emergence of the nontrivial branch
obtained in Eq.~\eqref{eq:supp-nontrivial-branch-condition}.
Hence, at the marginal saddle $R=1$, the EDE boundary condition reads
\begin{align}
  1
  =g^2\left\langle
    \frac{\phi'(x)^2}{(1-\tau g^2G_R\phi'(x))^2}
  \right\rangle_{0,1,y}
  \label{eq:supp-R1-C0}
\end{align}
so that $\chi_q$ on the trivial branch, also called the regular branch, diverges, and this branch reaches its contact point with the nontrivial, or singular, branch at $G_I=0$.
Furthermore, comparing the EDE condition with Eq.~\eqref{eq:supp-R-GI-saddle} for the same measure, we find that the integrand of the latter is strictly smaller pointwise when $G_I>0$.
Therefore, on the marginal branch consistent with the physical EDE root,
\begin{align}
  G_I=0,
  \qquad
  \Sigma_{\mathrm{sing}}(1)=\Sigma_{\mathrm{reg}}(1).
  \label{eq:supp-R1-GI-zero}
\end{align}

Using Eq.~\eqref{eq:supp-y-equals-GR} and $G_I=0$, we eliminate $y$ on the
marginal physical branch for $0<\tau\leq1$.
The stable fixed-point complexity, obtained from
Eq.~\eqref{eq:supp-R-action} at $R=1$, is evaluated as
\begin{align}
  \Sigma_{\st}
  =
  \left.
  \extr_{Q_{\hat x},Q_{\phi},Q_{\hat x\phi},G_R,\lambda_y,\lambda_R}
  \mathcal S_{\st}
  \right|_{\mathrm{physical\ branch}}
  \label{eq:supp-stable-final-complexity}
\end{align}
where
\begin{align}
  \mathcal S_{\st}
  ={}&
  \frac{g^2}{2}
  \left(
    \tau G_R^2-Q_{\hat x}Q_{\phi}
    -\tau Q_{\hat x\phi}^2
  \right)
  +\log I_{\st}
  -\frac{\lambda_R}{g^2},
  \label{eq:supp-stable-final-action}
\end{align}
\begin{align}
  I_{\st}
  ={}&
  \int_{-\infty}^{\infty}
  \frac{\dd x}{\sqrt{2\pi g^2Q_{\phi}}}
  \max\!\left\{0,1-\tau g^2G_R\phi'(x)\right\}
  \nonumber\\
  &\times
  \exp\!\Biggl[
    -\frac{[x-\tau g^2Q_{\hat x\phi}\phi(x)]^2}{2g^2Q_{\phi}}
    +\frac{g^2Q_{\hat x}}{2}\phi(x)^2
  \nonumber\\
  &\qquad
    +\lambda_y\bigl[\tau g^2G_R O_B(x;\tau g^2G_R)
                    -\tau O_A(x;\tau g^2G_R)\bigr]
    +\lambda_RO_B(x;\tau g^2G_R)
  \Biggr]
  \label{eq:supp-stable-final-one-site}
\end{align}
and $O_A,O_B$ are the functions defined in Eq.~\eqref{eq:supp-OA-OB}.
Below, we abbreviate $O_A=O_A(x;\tau g^2G_R)$ and $O_B=O_B(x;\tau g^2G_R)$, and
denote by $\langle\cdot\rangle_{\st}$ the average with respect to the integrand
of Eq.~\eqref{eq:supp-stable-final-one-site} normalized by $I_{\st}$.

The saddle-point conditions for Eq.~\eqref{eq:supp-stable-final-action} are
\begin{align}
  Q_{\phi}
  &=\langle\phi(x)^2\rangle_{\st},
  \\
  Q_{\hat x\phi}
  &=\left\langle
    \frac{[x-\tau g^2Q_{\hat x\phi}\phi(x)]\phi(x)}{g^2Q_{\phi}}
  \right\rangle_{\st},
  \\
  Q_{\hat x}
  &=\left\langle
    \frac{[x-\tau g^2Q_{\hat x\phi}\phi(x)]^2}{g^4Q_{\phi}^2}
    -\frac1{g^2Q_{\phi}}
  \right\rangle_{\st},
  \\
  0
  &=\left\langle\tau g^2G_R O_B-\tau O_A\right\rangle_{\st},
  \\
  \frac1{g^2}
  &=\langle O_B\rangle_{\st},
  \\
  0
  &=G_R-\langle O_A\rangle_{\st}
  +\lambda_y\left\langle
      (1-\tau)O_B+2\tau g^2G_R O_AO_B
    \right\rangle_{\st}
  +2\lambda_R\langle O_AO_B\rangle_{\st}
  \label{eq:supp-stable-final-saddles}
\end{align}
Since the fourth and fifth equations imply $G_R=\langle O_A\rangle_{\st}$,
the last equation can be written as
\begin{align}
  0
  =\lambda_y\left\langle
       (1-\tau)O_B+2\tau g^2G_R O_AO_B
     \right\rangle_{\st}
   +2\lambda_R\langle O_AO_B\rangle_{\st}
  \label{eq:supp-stable-final-multiplier-relation}
\end{align}
For $\tau=0$, we have $y=0$, and this case is evaluated separately using
Eq.~\eqref{eq:supp-tau-zero-R-boundary}.

\begin{figure}[t]
  \centering
  \includegraphics[width=\textwidth]{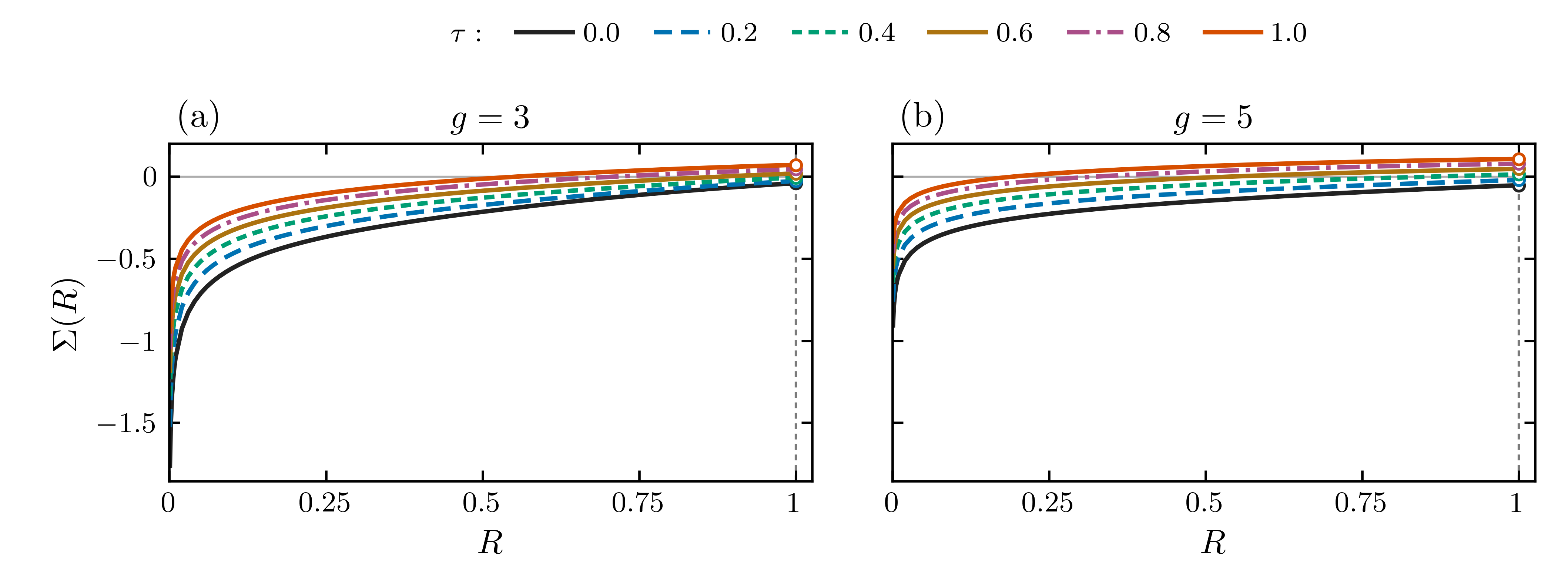}
  \caption{Complexity $\Sigma(R)$ of fixed points with prescribed spectral edge
    $R$ on the stable side, $0<R\leq1$, for $\phi(x)=\tanh x$ with (a) $g=3$
    and (b) $g=5$ and $\tau=0,0.2,\ldots,1$.
    Each curve is the saddle-point solution followed continuously from $R=1$
    along the same branch.
    Open circles mark $R=1$, that is, the values of $\Sigma_{\st}$ used in the
    main text.}
  \label{fig:supp-sigma-R}
\end{figure}

\begin{figure}[t]
  \centering
  \includegraphics[width=\textwidth]{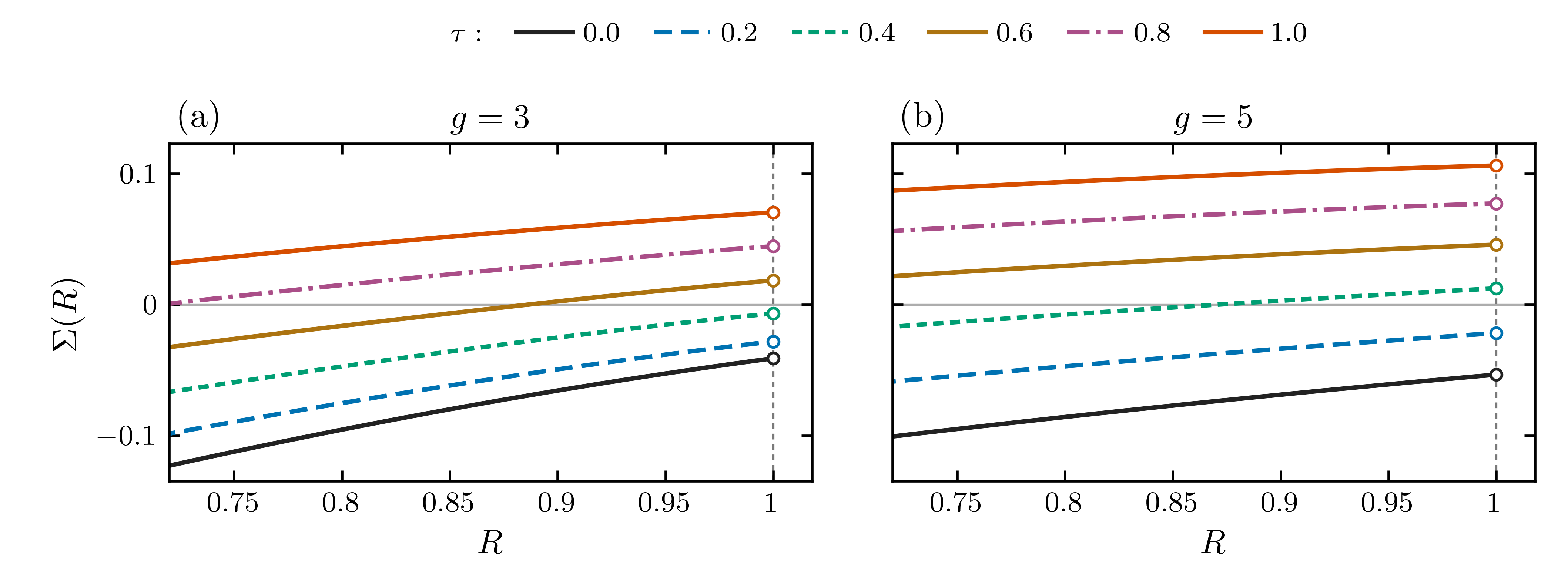}
  \caption{Enlargement of Fig.~\ref{fig:supp-sigma-R} near $R=1$.}
  \label{fig:supp-sigma-R-zoom}
\end{figure}

Finally, we examine the marginal-stability assumption~\eqref{eq:supp-marginal-assumption}
numerically. We evaluated $\Sigma(R)$ for $0<R\leq1$ for $\phi(x)=\tanh x$,
$g=3$ and $5$, and $\tau=0,0.2,\ldots,1$; see
Figs.~\ref{fig:supp-sigma-R} and \ref{fig:supp-sigma-R-zoom}.
For each $(g,\tau)$, we first solved the saddle-point equations of the
action~\eqref{eq:supp-R-action} at $R=1$ on the physical branch used in the
main text and then followed the same branch continuously down to $R=10^{-3}$
on $111$ values of $R$, with additional points near $R=0$ and $R=1$.
The maximum residual of the saddle-point equations was below $10^{-7}$, and
refining the Gauss--Legendre quadrature of the single-site integral among
$420$, $880$, and $1260$ nodes changed $\Sigma(R)$ by less than $10^{-7}$.
We also confirmed that
$1-g^2\langle\phi'(x)^2/D_0(x)\rangle_{0,R,y}>0$ for all $R<1$, so that the
solution remains on the trivial branch $G_I=0$ with finite $\chi_q$ [see
Eq.~\eqref{eq:supp-trivial-branch-condition}]; this quantity vanishes at
$R=1$, in agreement with Eq.~\eqref{eq:supp-R1-branch-contact}.
By the envelope theorem applied to Eq.~\eqref{eq:supp-R-action}, the slope at
the saddle point is
\begin{align}
  \frac{\dd\Sigma}{\dd R}
  =-\frac{2R\lambda_R}{g^2}.
  \label{eq:supp-sigma-R-slope}
\end{align}
This slope is positive over the whole range for all $(g,\tau)$ examined, with
minimum values between $0.093$ and $0.22$ for $g=3$ and between $0.038$ and
$0.14$ for $g=5$; the values of $\Sigma(R)$ on the grid also increase
monotonically.
Hence, $\Sigma(R)$ increases monotonically in $R$, and the supremum in
Eq.~\eqref{eq:supp-stable-exact} is attained as $R\uparrow1$.
The values at $R=1$ coincide with $\Sigma_{\st}$ used in the main text, and
for $\tau=0$ all values are negative, consistent with $\Sigma(R)\leq0$ shown in
Sec.~\ref{sec:supp-tau-zero}.
This calculation verifies the marginal-stability assumption on the branch
continuously connected to $R=1$ for the parameters examined; it does not
exclude the possibility that another branch dominates.


\section{Nonpositivity of the stable fixed-point complexity for negative $\tau$}
\label{sec:supp-negative-tau-bound}

In this section, we bound the number of stable fixed points for $-1<\tau<0$
from above without using the EDE.
Defining the annealed complexity of the number of stable fixed points
$\mathcal N_{\st}(J)$ as
\begin{align}
  \Sigma_{\st}(g,\tau)
  :=\lim_{N\to\infty}\frac1N\log\E_J[\mathcal N_{\st}(J)]
  \label{eq:supp-negtau-Sigma-st-def}
\end{align}
we derive, under the self-averaging-type comparison assumption and the auxiliary conditions described below,
\begin{align}
  \Sigma_{\st}(g,\tau)\leq0
  \qquad(-1<\tau<0)
  \label{eq:supp-negtau-goal}
\end{align}
Note that in this section we obtain an upper bound on the complexity rather than its value itself.
We impose on the activation function only the basic assumptions of this Supplemental Material,
\begin{align}
  \phi\in C^1(\mathbb R),\qquad \phi'(x)\geq0
  \label{eq:supp-negtau-phi-conditions}
\end{align}
and do not assume global boundedness of $\phi$ or $\phi'$.
We first bound the determinant from above using stability at fixed $J$, and
then remove the stability condition by a comparison with antisymmetric Gaussian
matrices and Jensen's inequality.
We then take the $J$ average of the fixed-point constraint and reduce the upper
bound to a single-site integral using Grassmann integration and completing the
square.
Finally, we show by the saddle-point method that the corresponding action is
nonpositive.

\subsection{Number of stable fixed points and a regularized upper bound on the determinant}
\label{sec:supp-negtau-z-bound}

For a configuration $\bm x$, let
$D(\bm x)=\diag(\phi'(x_1),\ldots,\phi'(x_N))$.
As in Sec.~\ref{sec:supp-stable-fixed-points},
the Jacobian at a fixed point $\bm x$ is $\mathcal J(\bm x)=-I+JD(\bm x)$, and
linear stability of the fixed point is equivalent to
\begin{align}
  \operatorname{Re}\lambda_k\!\left(JD(\bm x)\right)<1
  \qquad(k=1,\ldots,N)
  \label{eq:supp-negtau-stability}
\end{align}
Here we consider the eigenvalues of $JD(\bm x)$ at finite $N$ and do not use the EDE.
We denote by $\Theta_{\st}(\bm x;J)$ the function that equals $1$ if this stability condition is satisfied and $0$ otherwise.

The number of stable fixed points is obtained by multiplying the integrand of
the Kac--Rice formula~\eqref{eq:supp-kac-rice} by $\Theta_{\st}$:
\begin{align}
  \mathcal N_{\st}(J)
  =
  \int_{\mathbb R^N}\dd\bm x\,
  \prod_{i=1}^{N}\delta\!\left(-x_i+\sum_jJ_{ij}\phi(x_j)\right)
  \det\!\left(I-JD(\bm x)\right)
  \Theta_{\st}(\bm x;J)
  \label{eq:supp-negtau-kac-rice-stable}
\end{align}
Here $|\det\mathcal J(\bm x)|=|\det(I-JD(\bm x))|$, and we have removed the
absolute value for stable fixed points. Indeed,
under condition~\eqref{eq:supp-negtau-stability}, the real eigenvalues $1-\lambda$ of $I-JD$ are positive, and
the complex eigenvalues come in conjugate pairs contributing $|1-\lambda|^2>0$, so that
$\det(I-JD(\bm x))>0$.
Moreover, since stable fixed points are nondegenerate,
Eq.~\eqref{eq:supp-negtau-kac-rice-stable} counts each stable fixed point exactly once.

As in the analysis of the total number of fixed points, we introduce a regularization parameter $\epsilon>0$. In this section, however, we exploit stability and add $\epsilon I$ directly to $I-JD$. Stability implies
\begin{align}
  \det\!\left(I-JD(\bm x)\right)\Theta_{\st}(\bm x;J)
  \leq
  \det\!\left(I-JD(\bm x)+\epsilon I\right)\Theta_{\st}(\bm x;J)
  \label{eq:supp-negtau-z-monotone}
\end{align}

For real eigenvalues $\lambda<1$ of $JD(\bm x)$, we have $0<1-\lambda\leq 1+\epsilon-\lambda$, and
for complex-conjugate pairs $a\pm\ii b$ with $a<1$, the inequality $0<1-a\leq 1+\epsilon-a$ implies
$(1-a)^2+b^2\leq(1+\epsilon-a)^2+b^2$.
Taking the product of these factors yields Eq.~\eqref{eq:supp-negtau-z-monotone}.
This inequality is exact at finite $N$.

For unstable fixed points, the sign of $\det(I-JD+\epsilon I)$ is not fixed, so
$\Theta_{\st}$ cannot be removed at this stage.

\subsection{Evaluation of the averaged characteristic polynomial via antisymmetric Gaussian matrices}
\label{sec:supp-negtau-antisymmetric}

To evaluate the right-hand side of Eq.~\eqref{eq:supp-negtau-z-monotone},
we consider the average of the determinant over $J$. Jensen's inequality provides a convenient way of bounding the log-determinant from above. For general $J$, however, the determinant can become negative once the stability condition is removed, so that Jensen's inequality cannot be applied directly to the log-determinant.
For an antisymmetric matrix $A$, on the other hand, the eigenvalues of $AD$ are purely imaginary or zero when $\phi'(x)\geq0$, so that
$\det(I-AD+\epsilon I)$ is always positive. We therefore represent the negative transpose correlation by an antisymmetric component and
supply the remaining variance by an independent Gaussian component, thereby
reducing the averaged determinant over $J$ to that over antisymmetric matrices.
For $-1<\tau<0$, the coupling matrix $J$ can be written, in distribution, as
\begin{align}
  J=A+\sqrt{1+\tau}\,Z
  \label{eq:supp-negtau-decomposition}
\end{align}
where $A$ is a real antisymmetric Gaussian matrix satisfying $A^{\mathsf T}=-A$,
with $A_{ii}=0$ and independent entries $A_{ij}$ for $i<j$ of mean $0$ and variance $|\tau|g^2/N$.
The matrix $Z$ is a Gaussian matrix with $Z_{ii}=0$ and independent off-diagonal entries $Z_{ij}$ of
mean $0$ and variance $g^2/N$, independent of $A$.
Then $J_{ii}=0$, and for $i\neq j$,
\begin{align}
  \E\!\left[J_{ij}^2\right]
  =\frac{|\tau|g^2}{N}+\frac{(1+\tau)g^2}{N}
  =\frac{g^2}{N},
  \qquad
  \E\!\left[J_{ij}J_{ji}\right]
  =-\frac{|\tau|g^2}{N}
  =\frac{\tau g^2}{N}
\end{align}
Hence, the decomposition~\eqref{eq:supp-negtau-decomposition} exactly
reproduces the distribution of the original couplings at finite $N$, including
the covariance~\eqref{eq:supp-coupling-covariance} and $J_{ii}=0$.

Next, fixing the configuration $\bm x$ and regarding $D=D(\bm x)$ as a
deterministic diagonal matrix, we define the averaged characteristic polynomial
\begin{align}
  P_N(\epsilon;\bm x)
  :=
  \E_J\det\!\left(I-JD(\bm x)+\epsilon I\right)
  \label{eq:supp-negtau-PN-def}
\end{align}
Here $\E_J$ averages only the determinant with $D$ fixed, and no fixed-point
condition is imposed. We take $\epsilon\geq0$, so that $P_N(0;\bm x)$ represents the unregularized averaged determinant.
Using the decomposition~\eqref{eq:supp-negtau-decomposition}, we first average
over $Z$ with $A$ fixed.
In each term of the Leibniz expansion
$\det(I-AD+\epsilon I-\sqrt{1+\tau}\,ZD)
=\sum_{\sigma}\operatorname{sgn}\sigma
\prod_i(I-AD+\epsilon I-\sqrt{1+\tau}\,ZD)_{i\sigma(i)}$,
each entry of $Z$ appears at most linearly.
Since the entries of $Z$ are mutually independent with mean $0$, the average of
any term containing at least one entry of $Z$ vanishes. Therefore,
\begin{align}
  \E_Z\!\left[
    \det\!\left(I-AD+\epsilon I-\sqrt{1+\tau}\,ZD\right)
    \,\middle|\,A
  \right]
  =\det(I-AD+\epsilon I),
\end{align}
that is,
\begin{align}
  P_N(\epsilon;\bm x)
  =\E_A\det\!\left(I-AD(\bm x)+\epsilon I\right)
  \label{eq:supp-negtau-PN-A}
\end{align}
Thus, the $J$ average of the determinant at a fixed configuration can be
replaced by the $A$ average.

Moreover, $AD$ and $D^{1/2}AD^{1/2}$ have the same characteristic polynomial,
and the latter is a real antisymmetric matrix.
The nonzero eigenvalues of $AD$ are therefore purely imaginary conjugate pairs,
and, for $\epsilon\geq0$,
\begin{align}
  \det(I-AD+\epsilon I)>0
  \label{eq:supp-negtau-detA-positive}
\end{align}
A pair of purely imaginary eigenvalues $\pm\ii b$ contributes $(1+\epsilon)^2+b^2\leq(1+\epsilon)^2(1+b^2)$, and a zero eigenvalue contributes $1+\epsilon$. Hence, Eq.~\eqref{eq:supp-negtau-PN-A} gives
\begin{align}
  P_N(\epsilon;\bm x)\leq (1+\epsilon)^N P_N(0;\bm x)\quad(\epsilon\geq0),
  \qquad P_N(0;\bm x)\geq1
  \label{eq:supp-negtau-PN-poly}
\end{align}

\subsection{Self-averaging at stable fixed points and Jensen's inequality}
\label{sec:supp-negtau-comparison}

As in Sec.~\ref{sec:supp-all-fixed-points}, we introduce a self-averaging-type
assumption for the normalized log-determinant.
In this section, we assume that, for fixed $\epsilon>0$, the following holds at
stable fixed points $\bm x$:
\begin{align}
  \frac1N\log\det\!\left(I-JD(\bm x)+\epsilon I\right)
  \simeq
  \frac1N\E_A\log\det\!\left(I-AD(\bm x)+\epsilon I\right),
  \qquad (N\to\infty)
  \label{eq:supp-negtau-comparison}
\end{align}
where $\E_A$ denotes the average over the antisymmetric Gaussian matrix $A$ with
the fixed-point configuration $\bm x$ held fixed.
That is, we assume that the normalized log-determinant at stable fixed points
asymptotically coincides with the averaged log-determinant over antisymmetric
matrices.
The assumption is of self-averaging type in that the value for a single
realization of $J$ is replaced by an average, here over $A$ alone.
Unlike the self-averaging with respect to the $J$ average introduced in
Sec.~\ref{sec:supp-all-fixed-points}, this assumption posits agreement between
the normalized log-determinant at stable fixed points and the averaged
log-determinant over antisymmetric Gaussian matrices.
It also does not follow from the mere agreement of the averaged determinants in
Eq.~\eqref{eq:supp-negtau-PN-A}.

In the analysis of all fixed points, the validity of self-averaging must be
examined for fixed-point configurations that include unstable ones, but it is
not easy to sample unstable fixed points adequately in large systems.
The present assumption, in contrast, is restricted to stable fixed points,
which can be found by exploiting the time evolution of the original dynamics.
We therefore test the validity of the comparison
assumption~\eqref{eq:supp-negtau-comparison} numerically using the stable fixed
points actually obtained.
For a stable fixed point $\bm x$ obtained for a coupling matrix $J$, we fix
$D(\bm x)$ and consider the difference of the normalized log-determinants:
\begin{align}
  \Delta_N(\bm x;J,\epsilon)
  ={}&\frac1N\log\det\!\left(I-JD(\bm x)+\epsilon I\right)
  \notag\\
  &-\frac1N\E_A\log\det\!\left(I-AD(\bm x)+\epsilon I\right).
  \label{eq:supp-negtau-numerical-delta}
\end{align}
The average in the second term on the right-hand side is taken over
independently generated antisymmetric Gaussian matrices $A$, with $J$ and the
fixed-point configuration held fixed.
We denote by $\widehat\Delta_N$ the difference obtained when this average is
estimated from a finite number of samples of $A$.
This allows us to compare the two quantities actually used in the comparison
assumption while preserving the correlation between the fixed point and $J$.

In the numerical calculations, we used the activation function
$\phi(x)=\tanh x$, the coupling strength $g=3$, and
$J_{ii}=0$, and varied
$N=8,16,32,64,128,256$ for $\tau=-0.8,-0.6,-0.4$.
The regularization parameter was set to $\epsilon=0.1,0.5$.
For $N\leq64$, we used all stable fixed points stored in the fixed-point search
of Sec.~\ref{sec:supp-direct-search}.
For $N=128,256$, we used 64 realizations of $J$ for each condition. Starting
from nonzero fixed points obtained in earlier calculations that used a
different convention for the diagonal elements, we re-solved the fixed-point
equation with $J_{ii}=0$ using the Levenberg--Marquardt and Newton methods, and
also examined the stability of the origin.
In all cases, we confirmed that the maximum absolute residual of the
fixed-point equation was below $10^{-7}$ and that the maximum real part of the
eigenvalues of $JD(\bm x)$ was below $1-10^{-7}$.
In the search for nonzero fixed points with $N\geq128$, we imposed
$\|\bm x\|_2>0.15$ to distinguish them from the vicinity of the origin and used
a deduplication threshold of $10^{-5}$.
The average over $A$ was evaluated using 1024 antisymmetric Gaussian matrices
for each fixed point.
Common random numbers were used for nonzero fixed points belonging to the same
$J$, and common samples were used for the origin at the same $(N,\tau)$, since
$D=I$ there.

In this comparison, rather than selecting one fixed point per $J$, we average
over all distinct stable fixed points found.
Specifically, we evaluate the mean absolute difference as
\begin{align}
  \left\langle |\widehat\Delta_N|\right\rangle
  =
  \frac{\displaystyle\sum_J\sum_{\bm x\,\mathrm{found}}
  |\widehat\Delta_N(\bm x;J,\epsilon)|}
  {\displaystyle\sum_J\sum_{\bm x\,\mathrm{found}}1}
  \label{eq:supp-negtau-pooled-delta}
\end{align}
where the inner sum runs over the distinct stable fixed points obtained for each
$J$.
No weighting by the number of times each fixed point was reached is applied, and
the origin is included if it is stable. In addition, $\bm x$ and $-\bm x$, which
form pairs owing to the odd symmetry of $\phi$, are counted as separate fixed
points.
Since fixed points belonging to the same $J$ are not independent samples, error
bars are evaluated as one standard error from a delete-one jackknife with $J$ as
the resampling unit.
Realizations of $J$ for which no stable fixed point was obtained are also
included in the jackknife samples.

\begin{table*}[t]
  \centering
  \caption{Numbers of coupling matrices and stable fixed points used in the
    numerical test of the comparison assumption.
    For each $\tau$, the column lists the number of realizations of $J$ for which
    stable fixed points were obtained and the total number of distinct stable
    fixed points obtained, in this order.
    For $N\leq64$, all stored stable fixed points are used; for $N\geq128$, the
    entries refer to the subset obtained by the search.}
  \label{tab:supp-negtau-logdet-comparison}
  \begin{ruledtabular}
  \begin{tabular}{ccccc}
    $N$ & $J$ realizations per $\tau$ & $\tau=-0.8$ & $\tau=-0.6$ & $\tau=-0.4$ \\
    \hline
    8 & 200 & 200/213 & 174/225 & 139/227 \\
    16 & 60 & 60/62 & 47/58 & 24/44 \\
    32 & 20 & 20/20 & 13/21 & 10/22 \\
    64 & 10 & 10/10 & 4/7 & 2/4 \\
    128 & 64 & 64/64 & 17/33 & 1/2 \\
    256 & 64 & 64/64 & 12/24 & 1/2 \\
  \end{tabular}
  \end{ruledtabular}
\end{table*}
\begin{figure*}[t]
  \centering
  \includegraphics[width=0.95\textwidth]{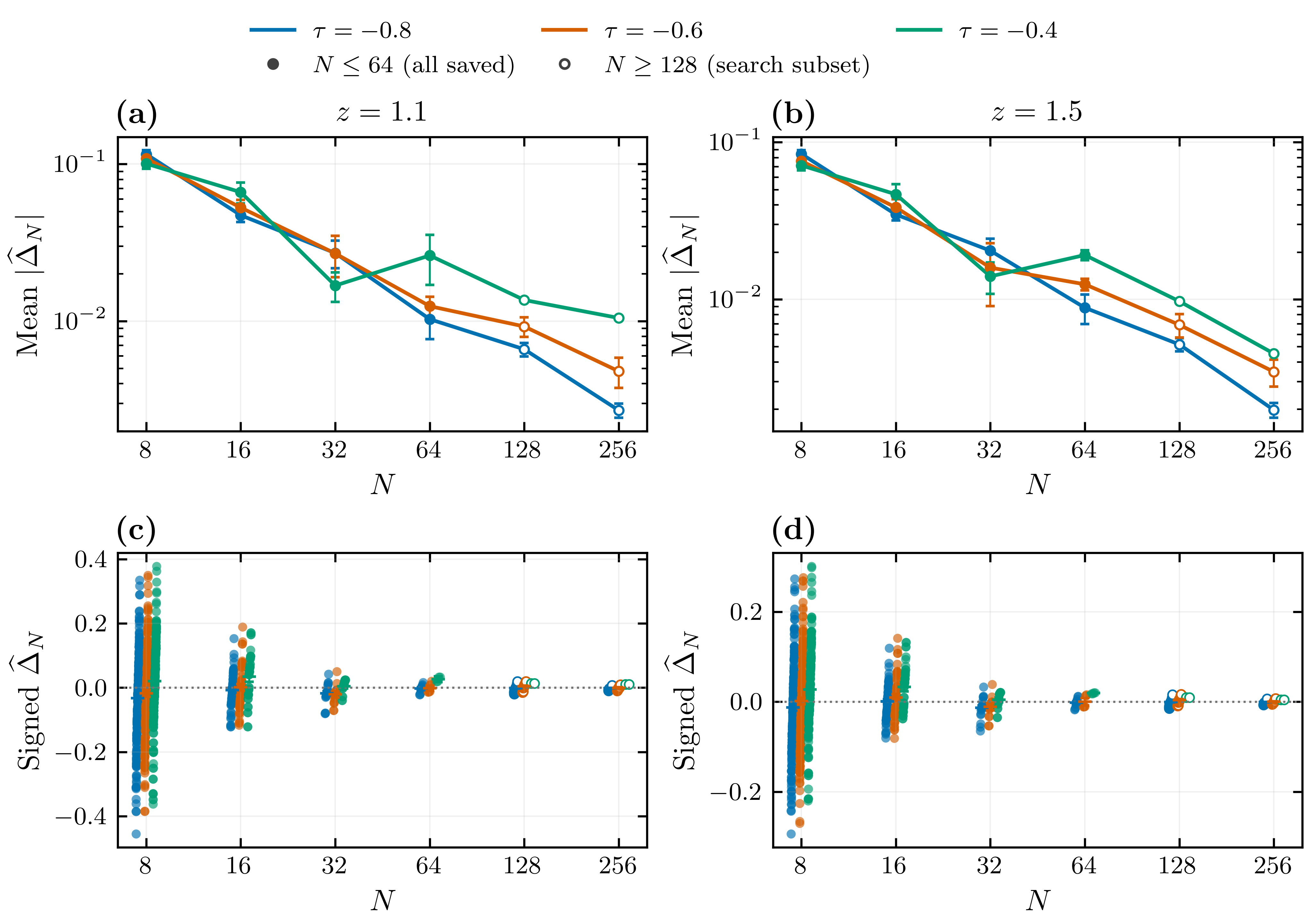}
  \caption{Comparison of the normalized log-determinants at stable fixed points
    for $g=3$ and $\phi(x)=\tanh x$; colors indicate $\tau$.
    (a), (b) Mean absolute difference defined in
    Eq.~\eqref{eq:supp-negtau-pooled-delta};
    (c), (d) signed differences $\widehat\Delta_N$ at individual stable fixed
    points.
    Filled circles correspond to all stored stable fixed points for $N\leq64$,
    and open circles to the subset of stable fixed points obtained by the search
    for $N\geq128$.
    Horizontal bars in the bottom row indicate the mean signed difference, and
    error bars indicate one standard error from the jackknife over $J$.
    Error bars are omitted when stable fixed points were obtained for only one
    $J$.
    The left and right columns correspond to $\epsilon=0.1$ and $\epsilon=0.5$,
    respectively, where $z=1+\epsilon$.}
  \label{fig:supp-negtau-logdet-comparison}
\end{figure*}

Figures~\ref{fig:supp-negtau-logdet-comparison}(a) and (b) show that, for both
values of $\epsilon$, the mean absolute difference decreases with increasing
$N$, particularly for $\tau=-0.8,-0.6$.
For example, for $\tau=-0.6$ and $\epsilon=0.1$, the mean absolute difference
decreases from $1.09\times10^{-1}$ at $N=8$ to $4.79\times10^{-3}$ at $N=256$.
Figures~\ref{fig:supp-negtau-logdet-comparison}(c) and (d) further show that
the differences at individual stable fixed points tend to concentrate around
zero.
This suggests that the decrease is not merely due to cancellation between
positive and negative differences, but that the difference between the two
normalized log-determinants becomes small at each stable fixed point.
These results support the comparison
assumption~\eqref{eq:supp-negtau-comparison}.
For $\tau=-0.4$, on the other hand, the mean absolute difference increases
temporarily at $N=64$, and, as shown in
Table~\ref{tab:supp-negtau-logdet-comparison}, stable fixed points were obtained
for only one $J$ at each of $N=128$ and $256$; the asymptotic convergence under
this condition has therefore not been sufficiently verified.
Moreover, the results for $N\geq128$ refer to a subset of the stable fixed
points, and any bias due to undiscovered fixed points is not reflected in the
error bars.
Note also that numerical tests on stable fixed points found by search guarantee
neither that the comparison assumption holds at all stable fixed points nor
that rare coupling matrices do not contribute to the annealed average.
In what follows, we proceed with the analysis assuming
Eq.~\eqref{eq:supp-negtau-comparison}.

Under the comparison assumption, Jensen's inequality and Eq.~\eqref{eq:supp-negtau-detA-positive} give
\begin{align}
  \det\!\left(I-JD(\bm x)+\epsilon I\right)
  &\asymp
  \exp\!\left[\E_A\log\det\!\left(I-AD(\bm x)+\epsilon I\right)\right]
  \notag\\
  &\leq\E_A\det\!\left(I-AD(\bm x)+\epsilon I\right)
  \notag\\
  &=P_N(\epsilon;\bm x)
  \leq (1+\epsilon)^NP_N(0;\bm x)
  \label{eq:supp-negtau-jensen}
\end{align}
where $\asymp$ denotes equivalence to exponential accuracy as $N\to\infty$, as in the previous sections.
Combining this with Eq.~\eqref{eq:supp-negtau-z-monotone}, we obtain, at fixed points,
\begin{align}
  \det\!\left(I-JD(\bm x)\right)\Theta_{\st}(\bm x;J)
  &\lesssim_{\exp}
  (1+\epsilon)^NP_N(0;\bm x)\Theta_{\st}(\bm x;J)
  \notag\\
  &\leq (1+\epsilon)^NP_N(0;\bm x)
  \label{eq:supp-negtau-main-inequality}
\end{align}
where $\lesssim_{\exp}$ denotes an upper bound to exponential accuracy.
The above comparison is used for stable fixed points, whereas for unstable
fixed points the left-hand side vanishes.
Since $P_N(0;\bm x)>0$, the stability condition can be removed in the last
inequality.

We now apply this bound to Eq.~\eqref{eq:supp-negtau-kac-rice-stable}.
In what follows, we assume that the comparison assumption can be applied to the
leading exponent of the annealed average, that is, that fixed points at which
the comparison fails do not generate a positive complexity.
Realizations of $J$ without stable fixed points do not contribute to the number
of stable fixed points.
For the contribution of ordinary saddles with $Q_{\phi}>0$, the upper bound to
be evaluated to exponential accuracy is
\begin{align}
  (1+\epsilon)^N
  \int\dd\bm x\,\rho_N(\bm x)P_N(0;\bm x)
  \label{eq:supp-negtau-afteraverage}
\end{align}
where
\begin{align}
  \rho_N(\bm x)
  :=\E_J\prod_{i=1}^{N}\delta\!\left(-x_i+\sum_jJ_{ij}\phi(x_j)\right)
  \label{eq:supp-negtau-rho-def}
\end{align}
Since $P_N(0;\bm x)$ is the averaged determinant obtained at a fixed
configuration, the only remaining $J$ average is that over the fixed-point
constraint.
Below, we obtain the action of this upper bound by a standard saddle-point
analysis. The treatment of the boundary regions $Q_{\phi}\to0$ and
$Q_{\phi}\to\infty$ is described in Sec.~\ref{sec:supp-negtau-conclusion}.

\subsection{Grassmann integral representation of $P_N(0;\bm x)$ and completing the square}
\label{sec:supp-negtau-grassmann}

To evaluate the right-hand side of Eq.~\eqref{eq:supp-negtau-afteraverage},
we first represent $P_N(0;\bm x)$ as an integral.
We introduce Grassmann variables $\bar\psi_i,\psi_i$, which mutually anticommute:
\begin{align}
  \psi_i\psi_j=-\psi_j\psi_i,\qquad
  \bar\psi_i\bar\psi_j=-\bar\psi_j\bar\psi_i,\qquad
  \psi_i\bar\psi_j=-\bar\psi_j\psi_i
\end{align}
In particular, $\psi_i^2=\bar\psi_i^2=0$. Integration is defined by
$\int\dd\psi_i=0$ and $\int\dd\psi_i\,\psi_i=1$, with the ordering of the measure chosen such that
\begin{align}
  \int\prod_i\dd\bar\psi_i\dd\psi_i\,
  \exp\!\left(-\sum_{ij}\bar\psi_iM_{ij}\psi_j\right)=\det M
\end{align}
Using this formula, we have
\begin{align}
  P_N(0;\bm x)
  =
  \int\prod_{i=1}^{N}\dd\bar\psi_i\dd\psi_i\,
  \exp\!\left(-\sum_i\bar\psi_i\psi_i\right)
  \E_J\exp\!\left(
    \sum_{i\neq j}\bar\psi_iJ_{ij}\phi'(x_j)\psi_j
  \right)
\end{align}
The coefficient $\bar\psi_i\phi'(x_j)\psi_j$ of $J_{ij}$ is Grassmann-even, so
that the Gaussian average over $J$ can be performed as usual.
Since $(\bar\psi_i\psi_j)^2=0$, the contraction of $J_{ij}$ with itself
vanishes, and only the contraction between $J_{ij}$ and $J_{ji}$ survives.
Using $\bar\psi_i\psi_j\bar\psi_j\psi_i=-\bar\psi_i\psi_i\bar\psi_j\psi_j$, we
obtain
\begin{align}
  P_N(0;\bm x)
  =
  \int\prod_{i=1}^{N}\dd\bar\psi_i\dd\psi_i\,
  \exp\!\left[
    -\sum_i\bar\psi_i\psi_i
    -\frac{\tau g^2}{2N}
    \left(\sum_i\phi'(x_i)\bar\psi_i\psi_i\right)^2
  \right]
\end{align}
The $i=j$ terms in the expansion of the square on the right-hand side vanish
because $(\bar\psi_i\psi_i)^2=0$, so that this expression is consistent with
$J_{ii}=0$.
For $\tau<0$, the coefficient $-\tau g^2/(2N)$ of the quartic term is positive.
Performing a Hubbard--Stratonovich transformation with an auxiliary variable $G$
and carrying out the Grassmann integral, we obtain
\begin{align}
  P_N(0;\bm x)
  =
  \sqrt{\frac{N|\tau|g^2}{2\pi}}
  \int_{-\infty}^{\infty}\dd G\,
  e^{N\tau g^2G^2/2}
  \prod_{i=1}^{N}
  \left(1-\tau g^2G\phi'(x_i)\right)
  \label{eq:supp-negtau-PN-HS}
\end{align}

Since $\phi'(x)\geq0$ and $\tau<0$, the absolute value of the integrand at
$G<0$ is bounded by the integrand at the corresponding $|G|$. Therefore,
\begin{align}
  P_N(0;\bm x)
  \leq
  2\sqrt{\frac{N|\tau|g^2}{2\pi}}
  \int_0^\infty\dd G\,
  e^{N\tau g^2G^2/2}
  \prod_i\left(1-\tau g^2G\phi'(x_i)\right)
  \label{eq:supp-negtau-PN-cut}
\end{align}
We evaluate this integral by the saddle-point method below.

Next, as in Sec.~\ref{sec:supp-all-fixed-points}, we Fourier-represent the delta
functions of the fixed-point constraint and perform the $J$ average according to
Eq.~\eqref{eq:supp-fixed-constraint-average}.
As in the previous sections, we neglect the terms arising from $J_{ii}=0$, which
do not contribute to the leading exponent of the complexity.
Assuming $Q_{\phi}=N^{-1}\sum_i\phi(x_i)^2>0$ and performing the Gaussian
integral over $\hat x_i$, we find, within this approximation,
\begin{align}
  \rho_N(\bm x)
  =
  \frac{1}{\sqrt{1+\tau}\,(2\pi g^2Q_{\phi})^{N/2}}
  \exp\!\left[
    -\frac{\sum_ix_i^2}{2g^2Q_{\phi}}
    +\frac{N\tau}{2(1+\tau)g^2}
    \left(
      \frac{\sum_ix_i\phi(x_i)}{NQ_{\phi}}
    \right)^2
  \right]
  \label{eq:supp-negtau-rho-tilde}
\end{align}

We have thus computed the disorder average of the upper bound. As a result, the
product of Eq.~\eqref{eq:supp-negtau-rho-tilde} and the integrand of
Eq.~\eqref{eq:supp-negtau-PN-cut} can be rewritten, by completing the square, as
\begin{align}
  &\rho_N(\bm x)\,
  e^{N\tau g^2G^2/2}
  \prod_i\left(1-\tau g^2G\phi'(x_i)\right)
  \notag\\
  &=
  \frac{1}{\sqrt{1+\tau}}
  \prod_{i=1}^{N}
  \left[
    \frac{1-\tau g^2G\phi'(x_i)}{\sqrt{2\pi g^2Q_{\phi}}}
  \right]
  \exp\!\left[
    -\frac{\sum_i\left(x_i-\tau g^2G\phi(x_i)\right)^2}{2g^2Q_{\phi}}
  \right]
  \notag\\
  &\quad\times
  \exp\!\left[
    \frac{N\tau}{2(1+\tau)g^2}
    \left(
      \frac{\sum_ix_i\phi(x_i)}{NQ_{\phi}}
      -(1+\tau)g^2G
    \right)^2
  \right]
  \label{eq:supp-negtau-square}
\end{align}
Since $-1<\tau<0$, we have
\begin{align}
  \frac{\tau}{1+\tau}<0
\end{align}
so that the last exponential factor in Eq.~\eqref{eq:supp-negtau-square} never
exceeds $1$.
Bounding this factor by $1$ and omitting prefactors that are subexponential in
$N$, we obtain the upper-bound action of Eq.~\eqref{eq:supp-negtau-afteraverage}
from the formal integral
\begin{align}
  &(1+\epsilon)^N\int_0^\infty\dd G\int\dd\bm x\,
  \prod_{i=1}^N\left[
    \frac{1-\tau g^2G\phi'(x_i)}{\sqrt{2\pi g^2Q_{\phi}}}
  \right]
  \exp\!\left[-\frac{\sum_i(x_i-\tau g^2G\phi(x_i))^2}{2g^2Q_{\phi}}\right].
  \label{eq:supp-negtau-after-square}
\end{align}
Here the upper bound concerns the leading exponent of ordinary saddles; we do not claim convergence of the unregularized integral including the endpoints.

\subsection{Introduction of the order parameter and nonpositivity of the saddle-point action}
\label{sec:supp-negtau-Q-saddle}

As in Sec.~\ref{sec:supp-all-fixed-points}, we introduce the order parameter
$Q_{\phi}$ and its conjugate variable $\widehat Q_{\phi}$. That is, we insert
\begin{align}
  1&=\int\dd Q_{\phi}\,\delta\!\left(Q_{\phi}-\frac1N\sum_i\phi(x_i)^2\right)
  \notag\\
  &=N\int\dd Q_{\phi}\int_{-\ii\infty}^{\ii\infty}\frac{\dd\widehat Q_{\phi}}{2\pi\ii}\,
  \exp\!\left[-N\widehat Q_{\phi}Q_{\phi}+\widehat Q_{\phi}\sum_i\phi(x_i)^2\right]
\end{align}
into Eq.~\eqref{eq:supp-negtau-after-square}. The integral to be evaluated to exponential accuracy then becomes
\begin{align}
  (1+\epsilon)^N\int_0^\infty\dd G\int_0^\infty\dd Q_{\phi}
  \int_{-\ii\infty}^{\ii\infty}\frac{\dd\widehat Q_{\phi}}{2\pi\ii}\,
  \exp\!\left[N\mathcal S_{\mathrm{ub}}(Q_{\phi},\widehat Q_{\phi},G)\right]
  \label{eq:supp-negtau-K-saddle-form}
\end{align}
where the action is
\begin{align}
  \mathcal S_{\mathrm{ub}}(Q_{\phi},\widehat Q_{\phi},G)
  ={}&
  -\widehat Q_{\phi}Q_{\phi}
  \notag\\
  &+\log
  \int_{-\infty}^{\infty}\dd x\,
  \frac{1-\tau g^2G\phi'(x)}{\sqrt{2\pi g^2Q_{\phi}}}
  \exp\!\left[
    -\frac{\left(x-\tau g^2G\phi(x)\right)^2}{2g^2Q_{\phi}}
    +\widehat Q_{\phi}\phi(x)^2
  \right]
  \label{eq:supp-negtau-action}
\end{align}
In Eq.~\eqref{eq:supp-negtau-K-saddle-form}, the action depending on the order
parameter appears in the exponent multiplied by $N$.
As in the previous sections, the leading exponent of this integral can
therefore be evaluated by the saddle-point method in the limit $N\to\infty$.
Below, we show that the value of the action at the saddle point is nonpositive.

We first consider the saddle point with respect to $Q_{\phi}$ and
$\widehat Q_{\phi}$ at fixed $G$.
Denoting by $\langle\cdot\rangle_{\mathrm{ub}}$ the average normalized by the
integrand of the single-site integral in Eq.~\eqref{eq:supp-negtau-action}, we
find that the saddle-point equations for $\widehat Q_{\phi}$ and $Q_{\phi}$ are
\begin{align}
  Q_{\phi}
  &=
  \left\langle\phi(x)^2\right\rangle_{\mathrm{ub}},
  \label{eq:supp-negtau-saddle-Qphi}\\
  \widehat Q_{\phi}
  &=
  \frac{
    \left\langle\left(x-\tau g^2G\phi(x)\right)^2\right\rangle_{\mathrm{ub}}
  }{2g^2Q_{\phi}^2}
  -\frac{1}{2Q_{\phi}}
  \label{eq:supp-negtau-saddle-Qhat}
\end{align}
Note that Eq.~\eqref{eq:supp-negtau-action} has the same form as the total fixed-point action~\eqref{eq:supp-all-complexity-compact} on the trivial branch $G_I=0$ with
$G_R=Q_{\hat x\phi}=G$ and $\widehat Q_{\phi}=g^2Q_{\hat x}/2$.
Indeed, in this case $\tau G_R^2-\tau Q_{\hat x\phi}^2=0$, and
Eqs.~\eqref{eq:supp-negtau-saddle-Qphi} and \eqref{eq:supp-negtau-saddle-Qhat}
coincide with Eqs.~\eqref{eq:supp-saddle-Qphi} and \eqref{eq:supp-saddle-Qhatx}.
In this section, however, $G$ is an integration variable, and the saddle-point
conditions for $G_R$ and $Q_{\hat x\phi}$ are not imposed.
This is therefore a correspondence of functional forms and does not give the
values of $\Sigma_{\fp}$ or $\Sigma_{\st}$.

Next, we examine the value of the action at the saddle point.
The purpose of this subsection is not to obtain the saddle-point value of the
action itself but to show that an upper bound on it is nonpositive.
To this end, we exploit the convexity of the action with respect to
$\widehat Q_{\phi}$.
If the action is convex in $\widehat Q_{\phi}$, its saddle-point value does not
exceed its value at any other $\widehat Q_{\phi}$.
We can therefore bound the action from above without explicitly solving the
saddle-point equations.

In particular, setting $\widehat Q_{\phi}=0$ eliminates the term proportional
to $\phi(x)^2$ in the single-site integral, which then reduces to a normalized
Gaussian integral after a change of variables.
We therefore first evaluate the action at $\widehat Q_{\phi}=0$.
Under the change of variables
\begin{align}
  \tilde x=x-\tau g^2G\phi(x),\qquad
  \frac{\dd\tilde x}{\dd x}=1-\tau g^2G\phi'(x)\geq1
  \label{eq:supp-negtau-change-of-variable}
\end{align}
the map $x\mapsto\tilde x$ is a monotonic bijection from $\mathbb R$ onto
$\mathbb R$, since $\tau<0$, $G\geq0$, and $\phi'(x)\geq0$. Therefore,
\begin{align}
  \mathcal S_{\mathrm{ub}}(Q_{\phi},0,G)
  =\log\int_{-\infty}^{\infty}
  \frac{\dd\tilde x}{\sqrt{2\pi g^2Q_{\phi}}}\,
  e^{-\tilde x^2/(2g^2Q_{\phi})}
  =0
  \label{eq:supp-negtau-S-zero}
\end{align}
On the other hand, within the range where the single-site integral converges, the second derivative of the action with respect to real $\widehat Q_{\phi}$ is
\begin{align}
  \frac{\partial^2\mathcal S_{\mathrm{ub}}}{\partial\widehat Q_{\phi}^2}
  =\left\langle\phi(x)^4\right\rangle_{\mathrm{ub}}
  -\left\langle\phi(x)^2\right\rangle_{\mathrm{ub}}^2
  \geq0
  \label{eq:supp-negtau-convex}
\end{align}
so that the action is convex in $\widehat Q_{\phi}$. Hence, at an admissible
saddle point on the real axis, the action is minimized with respect to
$\widehat Q_{\phi}$, and Eq.~\eqref{eq:supp-negtau-S-zero} gives
\begin{align}
  \inf_{\widehat Q_{\phi}\in\mathbb R}
  \mathcal S_{\mathrm{ub}}(Q_{\phi},\widehat Q_{\phi},G)
  \leq\mathcal S_{\mathrm{ub}}(Q_{\phi},0,G)=0
  \qquad(Q_{\phi}>0,\ G\geq0)
  \label{eq:supp-negtau-nonpositive}
\end{align}
where the infimum is taken over the range in which the single-site integral
converges.
Since this inequality holds for any $Q_{\phi}>0$ and $G\geq0$, the upper-bound
action is nonpositive without explicitly solving the saddle-point equations for
these variables.

\subsection{Conclusion and conditions of applicability}
\label{sec:supp-negtau-conclusion}

The above saddle-point evaluation shows that the contribution of ordinary
saddles to the stable fixed-point complexity is at most $\log(1+\epsilon)$. As
in the previous sections, we assume here that ordinary saddles give the leading
exponent of the integral.
For $Q_{\phi}\to0$ or $Q_{\phi}\to\infty$, however, the formal upper-bound
integral may diverge as a consequence of bounding the determinant from above.
By the fixed-point equation, fixed points with $Q_{\phi}=0$ are restricted to
the origin, whose contribution is at most $1$.
We assume separately that no positive complexity arises from the other
boundary regions, including $G\to\infty$.
As stated above, we also assume that the contributions of rare fixed points at
which the comparison assumption fails do not make the annealed complexity
positive.

Under these assumptions, combining the contribution of ordinary saddles with
the other nonpositive contributions, we obtain from
Eqs.~\eqref{eq:supp-negtau-K-saddle-form} and \eqref{eq:supp-negtau-nonpositive}
\begin{align}
  \Sigma_{\st}(g,\tau)
  &\leq\max\left\{0,\log(1+\epsilon)+
  \sup_{Q_{\phi}>0,\,G\geq0}\inf_{\widehat Q_{\phi}}
  \mathcal S_{\mathrm{ub}}(Q_{\phi},\widehat Q_{\phi},G)\right\}
  \notag\\
  &\leq\log(1+\epsilon)
  \label{eq:supp-negtau-good-event-bound}
\end{align}
Since this holds for any fixed $\epsilon>0$, taking $\epsilon\downarrow0$ after
$N\to\infty$ yields
\begin{align}
  \Sigma_{\st}(g,\tau)\leq0\qquad(-1<\tau<0)
  \label{eq:supp-negtau-final}
\end{align}

The result of this section shows that the monotonicity of the activation
function and the negative correlation between reciprocal couplings for $\tau<0$
render the upper-bound action for the number of stable fixed points nonpositive.
The conclusion for the annealed complexity of all stable fixed points is
obtained under the comparison assumption~\eqref{eq:supp-negtau-comparison}, the
validity of the ordinary saddle-point evaluation, and the above conditions on
exceptions to the comparison assumption and on the contributions from boundary
regions.
The terms arising from $J_{ii}=0$ are treated at the same level of
approximation as in the other sections.
The result of this section is therefore a statistical-mechanical upper bound
based on these assumptions, not an unconditional rigorous proof.

Finally, we comment on the relation to the other sections.
The result of this section does not use the EDE and does not justify the formal
extension to $\tau<0$ of the $R=1$ saddle-point equations, shown as gray dashed
lines in the numerical comparison in the main text.
Moreover, it provides an upper bound rather than the value of $\Sigma_{\st}$
itself; the basis for the classification $\Sigma_{\st}\leq0$ for $-1<\tau<0$
above the line $g=1/(1+\tau)$ in the phase diagram is
Eq.~\eqref{eq:supp-negtau-final} under the above assumptions.
Below this line, $\Sigma_{\st}=0$ follows without these assumptions, because
the quiescent state $\bm x=\bm 0$ is then a stable fixed point for $\phi=\tanh$.
As $\tau\to0^-$, $A\to0$ and $P_N(\epsilon;\bm x)\to (1+\epsilon)^N$; under the
corresponding comparison assumption and the above auxiliary conditions, the
same argument also holds for $\tau=0$, without the $G$ integral.
This is consistent with $\Sigma_{\st}(g,0)\leq0$, shown using the EDE in
Sec.~\ref{sec:supp-known-limits}.
For $\tau=-1$, on the other hand, the coefficient of $Z$ in the
decomposition~\eqref{eq:supp-negtau-decomposition} vanishes and the covariance
of $\rho_N$ degenerates in the $\bm\phi$ direction, so that the argument of this
section is not used directly.
For $\tau=-1$ with $\phi(0)=0$, the result $\Sigma_{\st}(g,-1)=0$ is proven rigorously in
Sec.~\ref{sec:supp-known-limits} from the fixed-point equation at finite $N$.
The conclusion~\eqref{eq:supp-negtau-final} of this section is consistent with
both of these endpoint results.

\section{Fixed-point structure in special limits and correspondence with known results}
\label{sec:supp-known-limits}

In this section, we examine the fixed-point structure in the special limits
$\tau=0,-1,1$, confirm the correspondence with known Kac--Rice analyses, and
establish exact properties that can be proven independently of the calculation
for general partially symmetric systems.

First, in the fully asymmetric limit $\tau=0$, the correlation between
$J_{ij}$ and $J_{ji}$ vanishes. We show that our expressions reduce to the
known Kac--Rice analysis of the canonical random neural network with
i.i.d.\ Gaussian couplings~\cite{PhysRevLett.110.118101,PhysRevResearch.7.023203}, and that the saddle-point complexity of
the stable sector is nonpositive.

Next, in the fully antisymmetric limit $\tau=-1$, we prove rigorously that, with
the additional assumption $\phi(0)=0$, the origin is the unique fixed point at
finite $N$ and is stable.

Finally, in the fully symmetric limit $\tau=1$, the fixed-point equation of the
random RNN can be rewritten independently as the stationarity condition of an
energy function.
In this case, the standard Kac--Rice method for symmetric energy landscapes can
be applied, independently of the method constructed here for partially
symmetric systems.
We confirm that the fixed-point and stable fixed-point counts obtained by the
two approaches agree and, in particular, that the known results for the
symmetric energy landscape~\cite{PhysRevX.14.031054}
are reproduced.

\subsection{Fully asymmetric limit $\tau=0$}
\label{sec:supp-tau-zero}

For $\tau=0$, the transpose correlation between $J_{ij}$ and $J_{ji}$ vanishes,
so that all terms arising from transpose contractions in the disorder average
disappear.
The action is therefore independent of
$Q_{\hat x\phi}$ and $G_R$, and
these become redundant variables. Choosing $Q_{\hat x\phi}=G_R=0$, we obtain
\begin{align}
  D_{G_I}(x)&=1+g^2G_I\phi'(x)^2,
  \\
  I_{G_I}&=
  \int\frac{\dd x}{\sqrt{2\pi g^2Q_{\phi}}}
  \exp\!\left(-\frac{x^2}{2g^2Q_{\phi}}
  +\frac{g^2Q_{\hat x}}{2}\phi(x)^2\right)
  \sqrt{1+g^2G_I\phi'(x)^2},
  \\
  \mathcal S_0(G_I)&=-\frac{g^2}{2}Q_{\hat x}Q_{\phi}
  -\frac {G_I}{2}+\log I_{G_I}.
  \label{eq:supp-tau-zero-complexity}
\end{align}
Defining the corresponding normalized average as the $\tau=0$ limit of
Eq.~\eqref{eq:supp-branch-average}, we find that the saddle-point equations for
$Q_{\phi}$ and $Q_{\hat x}$ are
\begin{align}
  Q_{\phi}
  &=
  \left\langle
    \phi(x)^2
  \right\rangle_{G_I},
  \label{eq:supp-tau-zero-Qphi}\\
  Q_{\hat x}
  &=
  \left\langle
    \frac{x^2}{g^4Q_{\phi}^2}
    -\frac{1}{g^2Q_{\phi}}
  \right\rangle_{G_I}.
  \label{eq:supp-tau-zero-Qhatx}
\end{align}

The determinant sector, on the other hand, has the trivial branch $G_I=0$ and
the nontrivial branch $G_I>0$.
On the nontrivial branch, the saddle-point condition for $G_I$,
\begin{align}
  1
  =
  g^2
  \left\langle
    \frac{
      \phi'(x)^2
    }{
      1+g^2G_I\phi'(x)^2
    }
  \right\rangle_{G_I}
  \label{eq:supp-tau-zero-GI-equation}
\end{align}
must additionally be satisfied.
On the trivial branch, we set $G_I=0$ and do not impose
Eq.~\eqref{eq:supp-tau-zero-GI-equation}.
This structure of the saddle-point equations, including the trivial and
nontrivial branches, is consistent with existing Kac--Rice analyses for
independent Ginibre couplings~\cite{PhysRevLett.110.118101,PhysRevResearch.7.023203}.
In particular, the contribution of the determinant sector in
Eq.~\eqref{eq:supp-tau-zero-complexity} and
Eq.~\eqref{eq:supp-tau-zero-GI-equation} agree with the corresponding
expressions of Stubenrauch \textit{et al.}
Moreover, the nontrivial branch $G_I>0$ corresponds to the analysis of the
regime in which the total number of fixed points grows exponentially.

Having established consistency for all fixed points, we next examine the stable
fixed-point sector, beginning with the spectral edge.
The physical root of the EDE is determined by
Eq.~\eqref{eq:supp-CN-definition}.
Substituting $\tau=0$, this equation reduces to
\begin{align}
  yB_N(\bm x,y)=0
\end{align}
In the physical domain,
\begin{align}
  B_N(\bm x,y)
  =
  \frac1N
  \sum_i
  \frac{\phi'(x_i)^2}
       {[1-y\phi'(x_i)]^2}
  >0
\end{align}
so that the physical root is uniquely
\begin{align}
  y=0
\end{align}

From Eq.~\eqref{eq:supp-REDE-from-BN}, the spectral edge is therefore
\begin{align}
  R_{\mathrm K}(\bm x)
  &=
  g\sqrt{B_N(\bm x,0)}
  \nonumber\\
  &=
  g\sqrt{
    \frac1N
    \sum_{i=1}^{N}
    \phi'(x_i)^2
  }.
  \label{eq:supp-tau-zero-circular-law}
\end{align}
That is, in the fully asymmetric limit, the spectral edge is determined solely
by the mean square of $\phi'(x_i)$; even for inhomogeneous $\phi'(x_i)$, the circular-law radius is set by this mean. In particular, for $\phi(x)=\tanh x$, the origin is a fixed point with $\phi'(0)=1$, so that $R_{\mathrm{origin}}=g$. This is consistent with the transition at $g=1$ at which nontrivial fixed points proliferate for tanh.

In the calculation of the stable fixed-point complexity for general
$0<\tau\leq1$, we approximated $\Sigma_{\st}$ by $\Sigma(1)$ using the
marginal-stability assumption.
For $\tau=0$, by contrast, the saddle-point equations simplify, so that the
entire stable region $0<R<1$ can be analyzed without this assumption.
Below, we show that the saddle-point action is nonpositive for any $0<R<1$,
confirming that the stable fixed-point complexity does not take positive
values.

For $\tau=0$, the physical root of the EDE is $y=0$, and Eq.~\eqref{eq:supp-R-saddle-lambda-R} becomes
\begin{align}
  \frac{R^2}{g^2}
  =
  \left\langle
    \phi'(x)^2
  \right\rangle_{G_I,R,0}
  \label{eq:supp-tau-zero-R-boundary}
\end{align}
First, on the nontrivial branch $G_I>0$, Eqs.~\eqref{eq:supp-R-GI-saddle} and
\eqref{eq:supp-tau-zero-R-boundary} give
\begin{align}
  1
  &=
  g^2\left\langle
    \frac{\phi'(x)^2}{D_{G_I}(x)}
  \right\rangle_{G_I,R,0}
  <
  g^2\left\langle\phi'(x)^2\right\rangle_{G_I,R,0}
  =R^2.
\end{align}
The first inequality is strict for $G_I>0$ and a nondegenerate single-site measure. The nontrivial branch therefore requires $R>1$ and does not exist in the stable region $0<R<1$. It thus suffices to consider the trivial branch.

Below, we first evaluate the saddle-point action
$\mathcal S_{G_I}^{(R)}(y)$ at fixed $R$.
Since $\Sigma(R)$ is obtained from the physical saddle-point value of this
action, showing that the action is nonpositive at all admissible saddles
implies $\Sigma(R)\leq0$.
Taking the supremum over $0<R<1$ then gives $\Sigma_{\st}\leq0$.
Since we consider the trivial branch, we set $G_I=0$. The single-site integral
and the saddle-point action at $y=0$ then follow from
Eqs.~\eqref{eq:supp-R-one-site-integral} and \eqref{eq:supp-R-action} as
\begin{align}
  I_0^{(R)}(0)
  &{}
  =\int_{-\infty}^{\infty}\dd x\,
  \gamma_{g^2Q_{\phi}}(x)
  \exp\!\left[
    \frac{g^2Q_{\hat x}}{2}\phi(x)^2
    +\lambda_R\phi'(x)^2
  \right],
  \\
  \left.\mathcal S_{G_I}^{(R)}(y)\right|_{G_I=0,y=0}
  &{}
  =-
  \frac{g^2}{2}Q_{\hat x}Q_{\phi}
  +\log I_0^{(R)}(0)
  -\lambda_R\frac{R^2}{g^2},
\end{align}
where
\begin{align}
  \gamma_{g^2Q_{\phi}}(x)
  :=
  \frac{1}{\sqrt{2\pi g^2Q_{\phi}}}
  \exp\!\left(-\frac{x^2}{2g^2Q_{\phi}}\right)
\end{align}
is the Gaussian density with variance $g^2Q_{\phi}$. For $Q_{\phi}>0$, we define the normalized measure determined by this single-site integral as
\begin{align}
  p_R(x)
  :=
  \frac{\gamma_{g^2Q_{\phi}}(x)}{I_0^{(R)}(0)}
  \exp\!\left[
    \frac{g^2Q_{\hat x}}{2}\phi(x)^2
    +\lambda_R\phi'(x)^2
  \right]
\end{align}
For any admissible real saddle, Eqs.~\eqref{eq:supp-R-saddle-Qphi} and
\eqref{eq:supp-R-saddle-lambda-R} give
$Q_{\phi}=\langle\phi(x)^2\rangle_{0,R,0}$ and
$R^2/g^2=\langle\phi'(x)^2\rangle_{0,R,0}$. Therefore,
\begin{align}
  D_{\mathrm{KL}}\!\left(p_R\,\middle\|\,\gamma_{g^2Q_{\phi}}\right)
  &:=
  \int_{-\infty}^{\infty}\dd x\,p_R(x)
  \log\frac{p_R(x)}{\gamma_{g^2Q_{\phi}}(x)}
  \notag\\
  &=-\log I_0^{(R)}(0)
  +\frac{g^2Q_{\hat x}}{2}
    \left\langle\phi(x)^2\right\rangle_{0,R,0}
  +\lambda_R
    \left\langle\phi'(x)^2\right\rangle_{0,R,0}
  \notag\\
  &=-\log I_0^{(R)}(0)
  +\frac{g^2}{2}Q_{\hat x}Q_{\phi}
  +\lambda_R\frac{R^2}{g^2}.
  \label{eq:supp-tau-zero-KL}
\end{align}
The identity~\eqref{eq:supp-tau-zero-KL} holds at any admissible real saddle without using conditions such as $\lambda_R=0$. Comparing it with the saddle-point action above, we find from the nonnegativity of the Kullback--Leibler divergence that
\begin{align}
  \left.\mathcal S_{G_I}^{(R)}(y)\right|_{G_I=0,y=0,\,\mathrm{saddle}}
  =-D_{\mathrm{KL}}\!\left(p_R\,\middle\|\,\gamma_{g^2Q_{\phi}}\right)
  \leq0.
\end{align}
Hence, the action for $0<R<1$ is nonpositive at all admissible real saddles
with a nondegenerate single-site measure.
Since we have shown above that the nontrivial branch does not exist in the
stable region, we obtain, within our Kac--Rice saddle-point analysis,
\begin{align}
  \Sigma(R)&\leq0 \qquad (0<R<1),\\
  \Sigma_{\st}(g,0)&=\sup_{0<R<1}\Sigma(R)\leq0
\end{align}
This conclusion does not rely on the marginal-stability assumption at $R=1$
and applies to the entire stable region.
For tanh, $Q_{\phi}=0$ corresponds to the degenerate measure of the fixed point at the origin and is not included in the above KL representation. Since the origin is at most a single fixed point, it makes no exponential contribution even when stable, so that this degenerate sector does not yield a positive complexity either.

This result is consistent with the known picture for the canonical fully
asymmetric random RNN, in which exponentially many fixed points appear beyond
$g=1$ but are all unstable~\cite{PhysRevLett.110.118101,PhysRevResearch.7.023203}.

\subsection{Fully antisymmetric limit $\tau=-1$}

In this subsection, in addition to the basic assumptions $\phi\in C^1(\mathbb R)$ and $\phi'(x)\geq0$ adopted throughout, we assume
\begin{align}
  \phi(0)=0
  \label{eq:supp-tau-minus-one-phi-conditions}
\end{align}
which is satisfied, for example, by $\tanh$. We first show from the saddle-point equations of the total fixed-point complexity that no saddle-point solution with $Q_{\phi}>0$ exists for $\tau=-1$.
We then substitute $Q_{\phi}=0$ directly into the single-site integral before
the $\hat x$ integration and evaluate the corresponding saddle-point action.
Finally, we prove rigorously from the fixed-point equation at finite $N$ that
the origin is the unique stable fixed point, and we confirm consistency with
the saddle-point calculation.

Substituting $\tau=-1$ into Eq.~\eqref{eq:supp-all-complexity-compact}, we find
that the saddle-point action for all fixed points becomes
\begin{align}
  \mathcal S_{-1}(G_I)
  ={}&
  \frac{g^2}{2}
  \left(
    -G_R^2-Q_{\hat x}Q_{\phi}+Q_{\hat x\phi}^2
  \right)
  -\frac{G_I}{2}+\log I_{G_I}
  \label{eq:supp-tau-minus-one-action}
\end{align}
We first consider saddle-point solutions with $Q_{\phi}>0$ for which the
single-site integral defines a positive normalized measure.
Substituting $\tau=-1$ into Eq.~\eqref{eq:supp-saddle-Qhatxphi}, we obtain
\begin{align}
  Q_{\hat x\phi}
  &=\frac{\langle x\phi(x)\rangle_{G_I}}{g^2Q_{\phi}}
    +Q_{\hat x\phi}
     \frac{\langle\phi(x)^2\rangle_{G_I}}{Q_{\phi}}
  \nonumber\\
  &=\frac{\langle x\phi(x)\rangle_{G_I}}{g^2Q_{\phi}}
    +Q_{\hat x\phi}
\end{align}
where we have used $Q_{\phi}=\langle\phi(x)^2\rangle_{G_I}$ from
Eq.~\eqref{eq:supp-saddle-Qphi} in the last equality. Hence,
\begin{align}
  \langle x\phi(x)\rangle_{G_I}=0
  \label{eq:supp-tau-minus-one-xphi-zero}
\end{align}
However, the monotonic nondecrease of $\phi$ together with $\phi(0)=0$ implies
$x\phi(x)\geq0$ for all $x$.
For the expectation under this single-site measure to vanish, $\phi(x)=0$ must
hold almost everywhere with respect to the measure, which implies
$Q_{\phi}=\langle\phi(x)^2\rangle_{G_I}=0$, contradicting $Q_{\phi}>0$.
Therefore, no such saddle-point solution with $Q_{\phi}>0$ exists on either the
trivial branch $G_I=0$ or the nontrivial branch $G_I>0$.

We therefore consider the case $Q_{\phi}=0$.
In Eq.~\eqref{eq:supp-one-site-integral}, obtained after the $\hat x$
integration, $Q_{\phi}$ appears in the denominator of the Gaussian density, so
that it cannot be substituted directly.
We therefore return to the preceding double integral,
Eq.~\eqref{eq:supp-one-site-before-Qhat-elimination}.
Substituting $\tau=-1$ and $Q_{\phi}=0$ into the saddle-point
conditions~\eqref{eq:supp-Q-hat-relations} for the conjugate variables gives
\begin{align}
  \widehat Q_{\hat x}=0,
  \qquad
  \widehat Q_{\phi}=\frac{g^2}{2}Q_{\hat x},
  \qquad
  \widehat Q_{\hat x\phi}=-g^2Q_{\hat x\phi}
\end{align}
The single-site integral therefore becomes
\begin{align}
  \left.I_\epsilon^{(0)}\right|_{Q_{\phi}=0,\,\tau=-1}
  ={}&
  \int_{-\infty}^{\infty}\dd x
  \int_{-\ii\infty}^{\ii\infty}
  \frac{\dd\hat x}{2\pi\ii}\,\sqrt{D_\epsilon(x)}\exp\!\left[
    -\hat x\bigl(x+g^2Q_{\hat x\phi}\phi(x)\bigr)
    +\frac{g^2Q_{\hat x}}{2}\phi(x)^2
  \right]
  \label{eq:supp-tau-minus-one-double-integral}
\end{align}
Since the $\hat x^2$ term has vanished, the $\hat x$ integral along the
imaginary axis yields a delta function:
\begin{align}
  \left.I_\epsilon^{(0)}\right|_{Q_{\phi}=0,\,\tau=-1}
  ={}&
  \int_{-\infty}^{\infty}\dd x\,
  \delta\!\left(x+g^2Q_{\hat x\phi}\phi(x)\right)\sqrt{D_\epsilon(x)}
  \exp\!\left[\frac{g^2Q_{\hat x}}{2}\phi(x)^2\right].
  \label{eq:supp-tau-minus-one-delta-integral}
\end{align}

In what follows, we consider the case $Q_{\hat x\phi}\geq0$; the stationary point of the trivial branch obtained below satisfies this condition.
On this branch, $x+g^2Q_{\hat x\phi}\phi(x)$ vanishes at $x=0$ because
$\phi(0)=0$. Moreover,
\begin{align}
  \frac{\dd}{\dd x}
  \left[x+g^2Q_{\hat x\phi}\phi(x)\right]
  =1+g^2Q_{\hat x\phi}\phi'(x)\geq1
\end{align}
so that the origin is its only zero, at which the derivative is positive. Therefore,
\begin{align}
  \delta\!\left(x+g^2Q_{\hat x\phi}\phi(x)\right)
  =\frac{\delta(x)}{1+g^2Q_{\hat x\phi}\phi'(0)}
\end{align}
Hence,
\begin{align}
  \left.I_\epsilon^{(0)}\right|_{Q_{\phi}=0,\,\tau=-1}
  =\frac{\sqrt{D_\epsilon(0)}}{1+g^2Q_{\hat x\phi}\phi'(0)}
\end{align}
Taking the limit $\epsilon\downarrow0$ and using the expression common to all
finite $G_I\geq0$, including the trivial branch $G_I=0$ and the nontrivial
branch $G_I>0$, we obtain
\begin{align}
  \left.I_{G_I}\right|_{Q_{\phi}=0,\,\tau=-1}
  =\frac{
    \sqrt{(1+g^2G_R\phi'(0))^2+g^2G_I[\phi'(0)]^2}
  }{1+g^2Q_{\hat x\phi}\phi'(0)}
  \label{eq:supp-tau-minus-one-I-limit}
\end{align}
This expression is obtained directly from the original double integral over
$x$ and $\hat x$, without using the Gaussian limit $Q_{\phi}\downarrow0$.

Substituting this result into Eq.~\eqref{eq:supp-tau-minus-one-action}, we find
that the boundary action at $Q_{\phi}=0$ is
\begin{align}
  \left.\mathcal S_{-1}(G_I)\right|_{Q_{\phi}=0}
  ={}&
  \frac{g^2}{2}\left(Q_{\hat x\phi}^2-G_R^2\right)
  -\frac{G_I}{2}
  \nonumber\\
  &+\frac12\log\!\left[
    (1+g^2G_R\phi'(0))^2+g^2G_I[\phi'(0)]^2
  \right]
  -\log(1+g^2Q_{\hat x\phi}\phi'(0)).
  \label{eq:supp-tau-minus-one-boundary-general-action}
\end{align}
On the nontrivial branch $G_I>0$, the formal stationarity conditions of this
boundary action with respect to $G_R$ and $G_I$ are
\begin{align}
  G_R&=\frac{\phi'(0)[1+g^2G_R\phi'(0)]}
             {[1+g^2G_R\phi'(0)]^2+g^2G_I[\phi'(0)]^2},
  &
  1&=\frac{g^2[\phi'(0)]^2}
           {[1+g^2G_R\phi'(0)]^2+g^2G_I[\phi'(0)]^2}
  \label{eq:supp-tau-minus-one-boundary-nontrivial}
\end{align}
If $\phi'(0)=0$, the second equation cannot hold; if $\phi'(0)>0$, combining the
two equations gives $g^2\phi'(0)G_R=1+g^2\phi'(0)G_R$, a contradiction.
Hence, within the range considered under $Q_{\phi}=0$, there is no stationary point with finite $G_I>0$. The only possible solution is therefore the one on the trivial branch with $Q_{\phi} = 0$.

On the trivial branch $G_I=0$, for the branch with $G_R\geq0$,
Eq.~\eqref{eq:supp-tau-minus-one-boundary-general-action} reduces to
\begin{align}
  \left.\mathcal S_{-1}(0)\right|_{Q_{\phi}=0}
  ={}&
  \frac{g^2}{2}\left(Q_{\hat x\phi}^2-G_R^2\right)
  +\log(1+g^2G_R\phi'(0))-\log(1+g^2Q_{\hat x\phi}\phi'(0))
  \label{eq:supp-tau-minus-one-boundary-action}
\end{align}
For $g>0$, the stationarity conditions for $G_R$ and $Q_{\hat x\phi}$ give
\begin{align}
  G_R=\frac{\phi'(0)}{1+g^2G_R\phi'(0)},
  \qquad
  Q_{\hat x\phi}=\frac{\phi'(0)}{1+g^2Q_{\hat x\phi}\phi'(0)}
\end{align}
On this nonnegative branch, the two coincide:
\begin{align}
  G_R=Q_{\hat x\phi}
  =\frac{2\phi'(0)}{1+\sqrt{1+4g^2\phi'(0)^2}}
  \label{eq:supp-tau-minus-one-boundary-saddle}
\end{align}
This expression also covers the case $\phi'(0)=0$.
Consequently, the two quadratic terms and the two logarithmic terms cancel,
yielding
\begin{align}
  \left.\mathcal S_{-1}(0)\right|_{Q_{\phi}=0,\,\mathrm{boundary\ saddle}}
  =0
  \label{eq:supp-tau-minus-one-boundary-zero}
\end{align}
For $g=0$, we have $J=0$, and the action also vanishes.
In this saddle-point analysis, saddle-point solutions with $Q_{\phi}>0$ are
excluded, and the saddle-point action on the trivial branch with $Q_{\phi}=0$
vanishes.
This is consistent with the result that the total fixed-point complexity
vanishes at $\tau=-1$.
Next, we prove rigorously from the fixed-point equation at finite $N$ that
there is indeed only one fixed point, confirming $\Sigma_{\fp}(g,-1)=0$.
First, since $\phi(0)=0$,
$\bm x=\bm0$ is a fixed point. On the other hand, any fixed point $\bm x$
satisfies $\bm x=J\phi(\bm x)$. Since $J^{\mathsf T}=-J$ for $\tau=-1$, we have
\begin{align}
  \frac1N\sum_{i=1}^{N}x_i\phi(x_i)
  =\frac1N\phi(\bm x)^{\mathsf T}J\phi(\bm x)
  =0
  \label{eq:supp-tau-minus-one-finite-xphi}
\end{align}
Since $\phi$ is monotonically nondecreasing with $\phi(0)=0$, each term
$x_i\phi(x_i)$ is nonnegative, and hence $\phi(x_i)=0$ for all $i$.
Substituting this back into the fixed-point equation gives
$\bm x=J\bm0=\bm0$, so that the origin is the unique fixed point.
This finite-$N$ identity is the direct counterpart of
Eq.~\eqref{eq:supp-tau-minus-one-xphi-zero}, which excluded saddle-point
solutions with $Q_{\phi}>0$.

Moreover, the Jacobian at the origin is
\begin{align}
  \mathcal J(\bm0)=-I+\phi'(0)J
\end{align}
Since $J$ is a real antisymmetric matrix, the eigenvalues of $\phi'(0)J$ are
purely imaginary, and all eigenvalues of $\mathcal J(\bm0)$ have real part
$-1$.
The origin is therefore a stable fixed point for any $N$ and $g$.
Hence, the numbers of fixed points and stable fixed points are exactly
\begin{align}
  \mathcal N_{\fp}(J)=\mathcal N_{\st}(J)=1
\end{align}
The annealed complexity of all fixed points is therefore
\begin{align}
  \Sigma_{\fp}(g,-1)
  =\lim_{N\to\infty}\frac1N\log\E_J[\mathcal N_{\fp}]
  =0
\end{align}
Moreover, since $\Sigma_{\st}\leq\Sigma_{\fp}$ and there is at least one stable
fixed point,
\begin{align}
  0\leq\Sigma_{\st}(g,-1)
  \leq\Sigma_{\fp}(g,-1)=0,
\end{align}
and hence
\begin{align}
  \Sigma_{\st}(g,-1)=0
  \label{eq:supp-tau-minus-one-zero-complexity}
\end{align}
Thus, at $\tau=-1$, we have
$\Sigma_{\fp}(g,-1)=\Sigma_{\st}(g,-1)=0$, in agreement with the vanishing of
the saddle-point action on the trivial branch with $Q_{\phi}=0$,
Eq.~\eqref{eq:supp-tau-minus-one-boundary-zero}.

Note that, for $-1<\tau<0$, we do not perform a direct analysis of the stable
fixed-point complexity based on the real-axis EDE.
For this intermediate range, in Sec.~\ref{sec:supp-negative-tau-bound}, we
constructed an upper bound without using the EDE and derived
$\Sigma_{\st}(g,\tau)\leq0$ under the comparison
assumption~\eqref{eq:supp-negtau-comparison} for the stable sector and the
conditions of applicability stated in Sec.~\ref{sec:supp-negtau-conclusion}.
This result is consistent with the absence of exponential growth of stable
fixed points at $\tau=0$ and with the existence of a unique stable fixed point
at $\tau=-1$, but it is not an unconditional proof free of these assumptions.

\subsection{Fully symmetric limit $\tau=1$ and correspondence with known results}

Finally, we examine the fully symmetric limit $\tau=1$. In this limit,
$J=J^{\mathsf T}$, and the fixed points of the random RNN can be expressed as
stationary points of a symmetric energy function.
The stationary points of the energy function can be counted using the method of Yamamura \textit{et al.}~\cite{PhysRevX.14.031054}. Below, we first establish the correspondence between fixed points and stationary points and confirm that stable fixed points correspond to minima of the energy function.
We then show that the Kac--Rice formulas for counting fixed points also
coincide in the two descriptions.
Next, we outline the method for counting stationary points used by Yamamura
\textit{et al.}~\cite{PhysRevX.14.031054} and carry out
the calculation with the same type of average as for the annealed complexity
computed in this work.
Finally, by comparing the single-site integrals and saddle-point actions, we
confirm the correspondence with our results at $\tau=1$.

We start from the fixed-point equation of the random RNN,
\begin{align}
  x_i=\sum_jJ_{ij}\phi(x_j)
\end{align}
and change variables to $z_i=\phi(x_i)$. Although we assume
$\phi\in C^1(\mathbb R)$ and $\phi'(x)\geq0$ throughout, this change of
variables requires the inverse function and second derivatives, so that in this
subsection we additionally assume $\phi'(x)>0$.
Defining the single-site potential $V$ by $V'(z)=\phi^{-1}(z)$, we consider the
energy function
\begin{align}
  \mathcal E(\bm z)
  =\sum_{i=1}^{N}V(z_i)
  -\frac12\sum_{i,j=1}^{N}J_{ij}z_iz_j
  \label{eq:supp-sym-energy}
\end{align}
where each $z_i$ ranges over $\phi(\mathbb R)$. Its gradient is
\begin{align}
  \frac{\partial\mathcal E}{\partial z_i}
  =V'(z_i)-\sum_jJ_{ij}z_j
  =\phi^{-1}(z_i)-\sum_jJ_{ij}z_j
  \label{eq:supp-sym-energy-gradient}
\end{align}
so that
\begin{align}
  \frac{\partial\mathcal E}{\partial z_i}=0
  \quad\Longleftrightarrow\quad
  x_i=\sum_jJ_{ij}\phi(x_j)
\end{align}
Hence, the fixed points of the random RNN are in one-to-one correspondence with
the stationary points of the energy function $\mathcal E$, at which its gradient
vanishes.

Next, we relate the linear stability of fixed points to the minimum condition
of the energy function. Setting
\begin{align}
  D:=\diag\!\left(\phi'(x_1),\ldots,\phi'(x_N)\right)
\end{align}
and using $V''(z_i)=1/\phi'(x_i)$, we obtain the Hessian
\begin{align}
  H:=\nabla_{\bm z}^2\mathcal E=D^{-1}-J
  \label{eq:supp-sym-hessian}
\end{align}
The Jacobian of the random RNN, on the other hand, is $\mathcal J=-I+JD$, which satisfies
\begin{align}
  D^{1/2}\mathcal JD^{-1/2}
  =-I+D^{1/2}JD^{1/2}
  =-D^{1/2}HD^{1/2}
  \label{eq:supp-sym-jacobian-hessian}
\end{align}
The left-hand side is similar to $\mathcal J$, and the right-hand side is a real
symmetric matrix, so that all eigenvalues of $\mathcal J$ are real.
Furthermore, $D>0$ and Sylvester's law of inertia imply
\begin{align}
  \lambda_k(\mathcal J)<0\quad(\forall k)
  \quad\Longleftrightarrow\quad H>0
  \label{eq:supp-sym-stable-minimum}
\end{align}
where $H>0$ means that the Hessian is positive definite.
Linearly stable fixed points are thus in one-to-one correspondence with
nondegenerate minima.

This correspondence extends to the Kac--Rice formula for counting fixed points.
Writing the fixed-point map as $F_i(\bm x)=-x_i+\sum_jJ_{ij}\phi(x_j)$, we have
$\partial\mathcal E/\partial z_i=-F_i(\bm x)$. Moreover,
\begin{align}
  \dd\bm x=\frac{\dd\bm z}{\det D},
  \qquad
  \mathcal J=-HD,
  \qquad
  |\det\mathcal J|=\det D\,|\det H|
  \label{eq:supp-sym-det-transform}
\end{align}
so that the factor $1/\det D$ from the transformation of the integration
measure cancels the factor $\det D$ in the Jacobian determinant. Therefore,
\begin{align}
  \mathcal N_{\fp}
  &={}
  \int\dd\bm x\,
  \prod_i\delta\!\left(F_i(\bm x)\right)
  |\det\mathcal J(\bm x)|
  \nonumber\\
  &={}
  \int_{\phi(\mathbb R)^N}\dd\bm z\,
  \prod_i\delta\!\left(
    \frac{\partial\mathcal E}{\partial z_i}
  \right)
  |\det H(\bm z)|
  \label{eq:supp-sym-KR-equivalence}
\end{align}
That is, the number of fixed points of the original random RNN and the number
of stationary points of the energy function coincide already at the level of
the Kac--Rice formula.

The problems of counting all fixed points and stable fixed points at $\tau=1$
have thus been reduced to counting all stationary points and minima of the
energy function, respectively.
We therefore apply the method of Yamamura \textit{et al.} to this
stationary-point counting and test our complexity at $\tau=1$ by an independent
calculation.

To count stationary points with prescribed energy and number of negative
Hessian eigenvalues, Yamamura \textit{et al.} introduced
\begin{align}
  Z_J(\beta,\mu)
  :=\sum_\alpha
  \exp\!\left[
    -\beta\mathcal E(\bm z^\alpha)
    +\mu\mathcal I(\bm z^\alpha)
  \right]
  \label{eq:supp-sym-Y-partition}
\end{align}
where $\bm z^\alpha$ denotes the stationary points and
$\mathcal I(\bm z^\alpha)$ the number of negative eigenvalues of the Hessian
there. The parameter $\beta$ controls the weight on the energy of each
stationary point, and $\mu$ that on the number of negative Hessian eigenvalues.
Since we do not select stationary points by energy, we set $\beta=0$ below.
In particular, for $\beta=\mu=0$, each stationary point has weight $1$, so that
\begin{align}
  Z_J(0,0)=\mathcal N_{\fp}(J)
  \label{eq:supp-sym-Y-zero-zero}
\end{align}
As $\mu\to-\infty$, on the other hand, stationary points with at least one
negative eigenvalue receive zero weight, and only minima, which have no
negative Hessian eigenvalues, remain.
Hence, for nondegenerate stationary points,
\begin{align}
  \lim_{\mu\to-\infty}Z_J(0,\mu)
  =\mathcal N_{\st}(J)
  \label{eq:supp-sym-Y-mu-minus-infinity}
\end{align}

Here we note how the disorder average is taken. The original paper by Yamamura
\textit{et al.} starts from the quenched quantity
$N^{-1}\E_J[\log Z_J(\beta,\mu)]$, but uses a replica-symmetric approximation
at the annealed level for the final evaluation of the number of stationary
points. What we compute in this work is also $N^{-1}\log\E_J[\mathcal N]$, and
the purpose of this subsection is to compare the two annealed averages.
We therefore compute from the outset, without going through quenched quantities
or the replica method,
\begin{align}
  \lim_{N\to\infty}\frac1N
  \log\E_J\!\left[Z_J(0,\mu)\right]
  \label{eq:supp-sym-Y-annealed-definition}
\end{align}
Aligning the type of average in this way allows the final saddle-point actions
and complexities to be compared at the level of equations.

First, for $\beta=0$, the Kac--Rice formula allows us to write $Z_J(0,\mu)$ as
\begin{align}
  Z_J(0,\mu)
  ={}&
  \int_{\phi(\mathbb R)^N}\dd\bm z\,
  \prod_i
  \delta\!\left(
    \frac{\partial\mathcal E}{\partial z_i}
  \right)
  |\det H(\bm z)|
  e^{\mu\mathcal I(\bm z)}
  \label{eq:supp-sym-Y-KR-partition}
\end{align}
Representing the stationarity conditions by Fourier integrals along the imaginary axis, we obtain
\begin{align}
  Z_J(0,\mu)
  ={}&
  \int_{\phi(\mathbb R)^N}\dd\bm z
  \int_{-\ii\infty}^{\ii\infty}
  \prod_i\frac{\dd u_i}{2\pi\ii}\,
  |\det H(\bm z)|e^{\mu\mathcal I(\bm z)}
  \nonumber\\
  &\times
  \exp\!\left[
    \sum_i u_iV'(z_i)
    -\sum_{i<j}J_{ij}(u_iz_j+u_jz_i)
  \right]
  \label{eq:supp-sym-Y-Fourier-KR}
\end{align}
Here $J_{ii}=0$, and $J_{ij}$ for $i<j$ are independent Gaussian variables
with variance $g^2/N$. At this stage, we take the $J$ average of
$Z_J(0,\mu)$. The exponent involving $J_{ij}$, combining the Gaussian weight
with the Fourier exponential, can be written by completing the square as
\begin{align}
  &-\frac{N}{2g^2}J_{ij}^2
  -J_{ij}(u_iz_j+u_jz_i)
  \nonumber\\
  &\qquad={}
  -\frac{N}{2g^2}
  \left[
    J_{ij}+\frac{g^2}{N}(u_iz_j+u_jz_i)
  \right]^2
  +\frac{g^2}{2N}(u_iz_j+u_jz_i)^2
  \label{eq:supp-sym-Y-complete-J-square}
\end{align}
Shifting $J_{ij}+N^{-1}g^2(u_iz_j+u_jz_i) \to J_{ij}$ removes the $J$ dependence from the fixed-point constraint part. However, since the Hessian determinant and the number of negative eigenvalues also depend on the same $J$, the shift of $J$ produced by completing the square cannot be neglected exactly.
Following the same approximation as Yamamura \textit{et al.}, we nevertheless
assume that the effect of this shift on the Hessian determinant and the number
of negative eigenvalues does not contribute to the leading exponent as
$N\to\infty$.
Performing the Gaussian integral under this approximation, we obtain
\begin{align}
  \E_J\ab[Z_J(0,\mu)]
  ={}&
  \int_{\phi(\mathbb R)^N}\dd\bm z
  \int_{-\ii\infty}^{\ii\infty}
  \prod_i\frac{\dd u_i}{2\pi\ii}\,
  \E_J\ab[|\det H(\bm z)|e^{\mu\mathcal I(\bm z)}]
  \nonumber\\
  &\times
  \exp\!\left[
    \sum_i u_iV'(z_i)
    +\frac{g^2}{2N}\sum_{i<j}(u_iz_j+u_jz_i)^2
  \right]
  \label{eq:supp-sym-Y-Fourier-KR-averaged}
\end{align}
The exponential factor can be rewritten as
\begin{align}
  \exp\!\left[
    \frac{g^2}{2N}\sum_{i<j}(u_iz_j+u_jz_i)^2
  \right]
  \asymp
  \exp\!\left[
    \frac{g^2}{2N}
    \left\{
      \left(\sum_i u_i^2\right)
      \left(\sum_j z_j^2\right)
      +\left(\sum_i u_iz_i\right)^2
    \right\}
  \right]
  \label{eq:supp-sym-Y-annealed-J-average}
\end{align}
where in the last step we have used the fact that the diagonal correction
associated with $J_{ii}=0$ does not contribute to the $O(N)$ action.
Only the site sums
$\sum_i u_i^2$, $\sum_i z_i^2$, and $\sum_i u_iz_i$ appear in the exponent of
Eq.~\eqref{eq:supp-sym-Y-annealed-J-average}.
Hence, by extracting these sums as order parameters and introducing the
corresponding constraints, the interactions arising from the fixed-point
condition can be decomposed into integrals over $(z_i,u_i)$ at each site.
This step is carried out explicitly below.
We have thus dealt with the $J$ dependence arising from the Fourier representation of the stationarity conditions.

Next, we evaluate the absolute Hessian determinant and the weight of the number
of negative eigenvalues that remain in the Kac--Rice formula.
Below, we evaluate the Hessian sector under the approximation described above
and then combine it with the single-site integral of the fixed-point condition.
We first express $|\det H|e^{\mu\mathcal I}$ appearing in the Kac--Rice formula
in terms of complex determinants.
At this stage, we fix $\bm z$ and denote the eigenvalues of $H$ by
$\lambda_1,\ldots,\lambda_N$. If $H$ is nonsingular, taking the complex
logarithm of each eigenvalue from above and below the real axis gives
\begin{align}
  \log|\det H|
  &=\frac12\lim_{\epsilon\downarrow0}
  \left[\log\det(H+\ii\epsilon I)
       +\log\det(H-\ii\epsilon I)\right],
  \notag\\
  \mathcal I(\bm z)
  &=\frac1{2\pi\ii}\lim_{\epsilon\downarrow0}
  \left[\log\det(H+\ii\epsilon I)
       -\log\det(H-\ii\epsilon I)\right]
  \label{eq:supp-sym-Y-index-logdet}
\end{align}
Here each $\log\det$ does not simply denote the principal logarithm of the
complex number $\det(H\pm\ii\epsilon I)$. Rather, it denotes
$\sum_k\log(\lambda_k\pm\ii\epsilon)$, the sum of the principal logarithms of
the individual eigenvalues, with the branch chosen such that, as $\epsilon\downarrow0$,
\begin{align}
  \log(\lambda_k+\ii0)-\log(\lambda_k-\ii0)
  &=2\pi\ii\quad(\lambda_k<0),
  \notag\\
  \log(\lambda_k+\ii0)-\log(\lambda_k-\ii0)
  &=0\quad(\lambda_k>0)
\end{align}
The difference in the above expression therefore gives the number of negative
eigenvalues, and the real part of the sum gives $\log|\det H|$.
Although Yamamura \textit{et al.} use a different convention for the
integration contour of the logarithm, here we adopt the above branch, for
which the index is a nonnegative integer.

Using this relation and $\det H=(-1)^{\mathcal I}|\det H|$, we find that, for
nonsingular $H$,
\begin{align}
  |\det H|e^{\mu\mathcal I}
  ={}&\det H\lim_{\epsilon\downarrow0}
  \exp\Bigg\{
    \left(\frac12+\frac{\mu}{2\pi\ii}\right)
    \left[
      \log\det(H+\ii\epsilon I)
      -\log\det(H-\ii\epsilon I)
    \right]
  \Bigg\}
  \label{eq:supp-sym-Y-weight-signed-det}
\end{align}
What is needed in the following is the average of the right-hand side of this
exact identity over $J$. We therefore first write
\begin{align}
  &\E_J\!\left[|\det H|e^{\mu\mathcal I}\right]
  \notag\\
  &\quad=\lim_{\epsilon\downarrow0}
  \E_J\!\left[
    \det H\,\exp\!\left\{
    \left(\frac12+\frac{\mu}{2\pi\ii}\right)
    \left[
      \log\det(H+\ii\epsilon I)
      -\log\det(H-\ii\epsilon I)
    \right]
  \right\}\right]
  \label{eq:supp-sym-Y-exact-joint-average}
\end{align}
Here $\det H$ and the two complex determinants appear simultaneously.
Since all of them depend on the same $J$, this joint average cannot be
factorized exactly into a product of averages of the individual determinants.

Following the assumption used by Yamamura \textit{et al.}, we therefore
introduce a factorization approximation that neglects these correlations.
Specifically, when evaluating the large-$N$ exponent, we approximate
\begin{align}
  &\E_J\!\left[\det H\,
    e^{\left(\frac12+\frac{\mu}{2\pi\ii}\right)
       [\log\det(H+\ii\epsilon I)
        -\log\det(H-\ii\epsilon I)]}
  \right]
  \notag\\
  &\quad\overset{\mathrm{approx.}}{\sim}
  \E_J[\det H]\,
  \exp\!\left\{
    \left(\frac12+\frac{\mu}{2\pi\ii}\right)
    \left[
      \log\E_J[\det(H+\ii\epsilon I)]
      -\log\E_J[\det(H-\ii\epsilon I)]
    \right]
  \right\}
  \label{eq:supp-sym-Y-complex-factorization}
\end{align}
This is an assumption involving the interchange of the $J$ average with
noninteger powers; there is no identity of the form $\E_J[X^a]=(\E_J X)^a$.
In particular, the right-hand side cannot be used as it stands when
$\E_J[\det H]=0$ or when the branches of the complex logarithm differ.
In what follows, we assume that the leading exponent of the saddle continuously
connected from complex $\zeta$ can be selected.
This assumption is distinct from the earlier approximation that neglected the
correlation between the Fourier factor of the fixed-point condition and the
Hessian determinant.

The right-hand side of Eq.~\eqref{eq:supp-sym-Y-complex-factorization} shows
that what is needed is the evaluation of
$\E_J[\det(H-\zeta I)]$ for general complex $\zeta$.
Once computed, this result applies to the three cases $\zeta=0$ and
$\zeta=\pm\ii\epsilon$, providing the ingredients for evaluating the original
$\E_J[|\det H|e^{\mu\mathcal I}]$.
Below, we first obtain the $J$ average of the ordinary determinant using
Grassmann integration and determine the physical saddle $t(\zeta)$ through its
correspondence with the resolvent.
We then substitute this saddle into the right-hand side of the factorization
approximation and explicitly compute the absolute determinant and the
Hessian-index weight.

To facilitate the $J$ average of the ordinary determinant, we first use the
Grassmann integral representation
\begin{align}
  \det(H-\zeta I)
  =\int D\bar\psi D\psi\,
  \exp\!\left[
    \bar\psi(H-\zeta I)\psi
  \right]
  \label{eq:supp-sym-Y-Grassmann-determinant}
\end{align}
where $\psi_i,\bar\psi_i$ are mutually anticommuting Grassmann variables satisfying
\begin{align}
  \psi_i\psi_j=-\psi_j\psi_i,\qquad
  \bar\psi_i\psi_j=-\psi_j\bar\psi_i,\qquad
  \bar\psi_i\bar\psi_j=-\bar\psi_j\bar\psi_i,\qquad
  \psi_i^2=\bar\psi_i^2=0
\end{align}
We use the convention
$\int\dd\bar\psi_i\dd\psi_i\,\bar\psi_i\psi_i=1$.
When the exponential is expanded in the Grassmann variables, only the terms
containing each $\bar\psi_i\psi_i$ exactly once survive the integration, so
that the above expression gives the determinant.
The advantage of this representation is that $J$, contained in $H$, appears
linearly in the exponent, so that the Gaussian disorder average can be
performed.
Substituting $H_{ij}=V''(z_i)\delta_{ij}-J_{ij}$ and using
$J_{ij}=J_{ji}$ and $J_{ii}=0$, we find that the exponent becomes
\begin{align}
  &\sum_i\bigl(V''(z_i)-\zeta\bigr)\bar\psi_i\psi_i-\sum_{i<j}J_{ij}
  \bigl(\bar\psi_i\psi_j+\bar\psi_j\psi_i\bigr)
\end{align}
Since the $J_{ij}$ with $i<j$ are independent zero-mean Gaussian variables,
computing each average gives
\begin{align}
  \E_J\!\left[
    \exp\!\left[
      -\sum_{i<j}J_{ij}
      (\bar\psi_i\psi_j+\bar\psi_j\psi_i)
    \right]
  \right]&=\exp\!\left[
    \frac{g^2}{2N}\sum_{i<j}
    (\bar\psi_i\psi_j+\bar\psi_j\psi_i)^2
  \right]\notag\\
  &\quad=\exp\!\left[
    -\frac{g^2}{2N}
    \left(\sum_i\bar\psi_i\psi_i\right)^2
  \right]
\end{align}
where the last equality uses the anticommutation relations of the Grassmann
variables and $(\bar\psi_i\psi_i)^2=0$.
Thus, the quartic Grassmann interaction generated by the $J$ average also
takes the form of the square of a site sum.

Next, we apply a Hubbard--Stratonovich transformation to express this quartic
term as an integral over $t$. Omitting normalization constants, we have
\begin{align}
  &\exp\!\left[
    -\frac{g^2}{2N}
    \left(\sum_i\bar\psi_i\psi_i\right)^2
  \right]\propto
  \int_{-\ii\infty}^{\ii\infty}\dd t\,
  \exp\!\left[
    \frac{Nt^2}{2g^2}
    -t\sum_i\bar\psi_i\psi_i
  \right]
\end{align}
The $J$-averaged determinant is therefore
\begin{align}
  \E_J\!\left[\det(H-\zeta I)\right]\propto
  &\int_{-\ii\infty}^{\ii\infty}\dd t\,
  \exp\!\left(\frac{Nt^2}{2g^2}\right)
  \int D\bar\psi D\psi\,
  \exp\!\left[
    \sum_i\bigl(V''(z_i)-\zeta-t\bigr)
    \bar\psi_i\psi_i
  \right].
\end{align}
At this stage, the Grassmann variables at different sites appear
independently, so that the Grassmann integral equals
$\prod_i[V''(z_i)-\zeta-t]$. Therefore,
\begin{align}
  &\E_J\!\left[\det(H-\zeta I)\right]\propto
  \int_{-\ii\infty}^{\ii\infty}\dd t\,
  \exp\!\left[
    \frac{Nt^2}{2g^2}
    +\sum_i\log\bigl(V''(z_i)-\zeta-t\bigr)
  \right].
\end{align}
The disorder average of the ordinary determinant has thus been expressed as a one-dimensional integral.
Since the exponent is $O(N)$, the saddle-point method applies as $N\to\infty$, and the saddle-point equation reads
\begin{align}
  t(\zeta)
  =\frac{g^2}{N}\sum_i
  \frac{1}{V''(z_i)-\zeta-t(\zeta)}
  \label{eq:supp-sym-Y-resolvent-saddle}
\end{align}
Note, however, that what we have obtained so far is the disorder average of the
ordinary determinant, not that of the absolute determinant.
Moreover, since the nonlinear saddle-point equation can have multiple
solutions, the branch continuously connected to the original integration
contour must be selected.

This saddle-point equation can be related to the resolvent of the Hessian.
Defining the Hessian resolvent as
\begin{align}
  R_H(\zeta)
  =\frac1N\Tr(H-\zeta I)^{-1}
  \label{eq:supp-sym-Y-Hessian-resolvent}
\end{align}
we find that the large-$N$ resolvent of the symmetric random matrix at a fixed
configuration $\bm z$ satisfies Pastur's self-consistent equation
\begin{align}
  R_H(\zeta)
  =\frac1N\sum_i
  \frac{1}{V''(z_i)-\zeta-g^2R_H(\zeta)}
  \label{eq:supp-sym-Y-Pastur-resolvent}
\end{align}
This is the Pastur equation~\cite{Pastur1972} for the sum
of a diagonal matrix and a Wigner-type random matrix.
The form used here also agrees with the Hessian analysis of Yamamura
\textit{et al.}~\cite{PhysRevX.14.031054}.
Comparing it with Eq.~\eqref{eq:supp-sym-Y-resolvent-saddle}, which has the same form, we obtain, for the physical branch analytically continued from infinity,
\begin{align}
  t(\zeta)=g^2R_H(\zeta)
  \label{eq:supp-sym-Y-t-equals-resolvent}
\end{align}
Hence, $t(\zeta)$ is proportional to the Hessian resolvent and describes the
spectral density, in particular its behavior near zero eigenvalue.
This identification holds for the saddle point and the physical branch of the
resolvent at large $N$; it is not an identity for individual realizations of
$J$ at finite $N$.

We have thus obtained the $J$ average of a single ordinary determinant and the
interpretation of its saddle $t(\zeta)$ as a resolvent.
We now return to the factorization approximation,
Eq.~\eqref{eq:supp-sym-Y-complex-factorization}.
To evaluate it, we write the saddle-point value of the above Grassmann--HS
integral explicitly:
\begin{align}
  \log\E_J[\det(H-\zeta I)]
  &\simeq\frac{N}{2g^2}t(\zeta)^2
  +\sum_i\log\!\left[V''(z_i)-\zeta-t(\zeta)\right]
  \label{eq:supp-sym-Y-logdet-saddle}
\end{align}
We write the two physical branches as $\epsilon\downarrow0$ as
\begin{align}
  t(+\ii0)&=t_R+\ii t_I,
  &t(-\ii0)&=t_R-\ii t_I,
  &t_I&\ge0
  \label{eq:supp-sym-Y-two-branches}
\end{align}
where $t_I\ge0$ corresponds to $\operatorname{Im}(H-\ii0)^{-1}\ge0$.
If $t_I>0$, the origin lies inside the continuous spectrum, whereas
$t_I=0$ corresponds to the case in which the continuous spectral density
vanishes at the origin.

With this in mind, in the following calculation we abbreviate the logarithmic
averages for the two branches as
\begin{align}
  \mathcal F_+&:=\lim_{\epsilon\downarrow0}
  \log\E_J[\det(H+\ii\epsilon I)],
  &\mathcal F_-&:=\lim_{\epsilon\downarrow0}
  \log\E_J[\det(H-\ii\epsilon I)]
\end{align}
and compute each of them. Note that $\mathcal F_+$ corresponds to $\zeta=-\ii0$
and $\mathcal F_-$ to $\zeta=+\ii0$.
Keeping $V''(z_i)-t_R$ for each $i$, we obtain from
Eq.~\eqref{eq:supp-sym-Y-logdet-saddle}
\begin{align}
  \mathcal F_+
  &\simeq\frac{N}{2g^2}(t_R-\ii t_I)^2
  +\sum_i\log\left[V''(z_i)-t_R+\ii t_I\right],
  \notag\\
  \mathcal F_-
  &\simeq\frac{N}{2g^2}(t_R+\ii t_I)^2
  +\sum_i\log\left[V''(z_i)-t_R-\ii t_I\right]
  \label{eq:supp-sym-Y-conjugate-actions}
\end{align}
For the logarithm of the bare $\E_J[\det H]$ in
Eq.~\eqref{eq:supp-sym-Y-complex-factorization}, we adopt the analytic
continuation from the $H-\ii0$ side and identify it with $\mathcal F_-$.

With this choice of branch, the logarithm of
Eq.~\eqref{eq:supp-sym-Y-complex-factorization} becomes
\begin{align}
  \log\E_J\!\left[|\det H|e^{\mu\mathcal I}\right]
  &\quad\simeq \mathcal F_-
    +\left(\frac12+\frac{\mu}{2\pi\ii}\right)
    (\mathcal F_+-\mathcal F_-)
  \notag\\
  &\quad=\frac12(\mathcal F_++\mathcal F_-)
    +\frac{\mu}{2\pi\ii}(\mathcal F_+-\mathcal F_-)
  \label{eq:supp-sym-Y-mu-combined-action}
\end{align}
In this way, the average of the ordinary determinant computed above is used to
evaluate the absolute determinant and the index weight.

We first compute the $\mu$-independent part.
For the sum of the two complex-conjugate quadratic terms,
\begin{align}
  \frac12\left[(t_R+\ii t_I)^2+(t_R-\ii t_I)^2\right]
  =t_R^2-t_I^2
\end{align}
and for the logarithmic terms,
\begin{align}
  &\frac12\left\{
   \log\left[V''(z_i)-t_R+\ii t_I\right]
   +\log\left[V''(z_i)-t_R-\ii t_I\right]
  \right\}
  \notag\\
  &\qquad=\frac12\log\left\{[V''(z_i)-t_R]^2+t_I^2\right\}
  \notag\\
  &\qquad=\log\sqrt{[V''(z_i)-t_R]^2+t_I^2}
\end{align}
Therefore,
\begin{align}
  \frac12(\mathcal F_++\mathcal F_-)
  &\simeq\frac{N}{2g^2}(t_R^2-t_I^2)
  +\sum_i\log\sqrt{[V''(z_i)-t_R]^2+t_I^2}
  \label{eq:supp-sym-Y-modulus-explicit}
\end{align}
We denote the single-site factor appearing in this expression by
\begin{align}
  \sqrt{[V''(z)-t_R]^2+t_I^2}
  \label{eq:supp-sym-Y-determinant-factor}
\end{align}
This square root arises from adding the logarithmic terms of
$\mathcal F_+$ and $\mathcal F_-$; it does not appear in general in the average
of $\det H$ alone.

Next, we compute the part proportional to $\mu$.
Taking the difference of Eqs.~\eqref{eq:supp-sym-Y-conjugate-actions}, we obtain
\begin{align}
  \mathcal F_+-\mathcal F_- &\simeq
  \frac{N}{2g^2}\left[(t_R-\ii t_I)^2-(t_R+\ii t_I)^2\right]+\sum_i\log
   \frac{V''(z_i)-t_R+\ii t_I}
        {V''(z_i)-t_R-\ii t_I}
  \notag\\
  &\quad=-\frac{2\ii Nt_Rt_I}{g^2}
   +2\ii\sum_i\operatorname{Arg}\left[V''(z_i)-t_R+\ii t_I\right]
  \label{eq:supp-sym-Y-index-difference}
\end{align}
where $\operatorname{Arg}$ denotes the argument in the range
$0<\operatorname{Arg}<\pi$ for $t_I>0$, and the branch of the logarithm of the
ratio is tracked as the difference of the individual logarithms.
Dropping the contribution of the quadratic terms would lead to an incorrect
evaluation of the index.
Writing the argument for $t_I>0$ as
\begin{align}
  \operatorname{Arg}(a+\ii t_I)
  =\frac\pi2-\arctan\left(\frac{a}{t_I}\right)
  \qquad(a\in\mathbb R)
\end{align}
we find that the part of Eq.~\eqref{eq:supp-sym-Y-mu-combined-action}
proportional to $\mu$ is
\begin{align}
  \frac{\mu}{2\pi\ii}(\mathcal F_+-\mathcal F_-)
  &\simeq\mu\sum_i\overline{\mathcal I}(z_i),
  \notag\\
  \overline{\mathcal I}(z)
  &:=\frac12-\frac1\pi
    \arctan\!\left(\frac{V''(z)-t_R}{t_I}\right)
    -\frac{t_Rt_I}{\pi g^2}
  \label{eq:supp-sym-Y-local-index-general}
\end{align}
This $\overline{\mathcal I}(z)$ expresses the large-$N$ saddle-point action as a
sum over sites; it is not an exact count of the negative eigenvalues of the
finite-$N$ matrix assigned to individual sites.
As $t_I\downarrow0$, for $V''(z)-t_R\neq0$,
\begin{align}
  \overline{\mathcal I}(z)
  &\longrightarrow\Theta\!\left(t_R-V''(z)\right)
  \label{eq:supp-sym-Y-local-index}
\end{align}
This is the leading term on the $t_I=0$ branch.
In the limit $\mu\to-\infty$, which selects minima, $\mu t_I$ remains finite,
so that we retain this correction below.

In summary, under the complex-determinant factorization approximation and the
saddle-point selection of Yamamura \textit{et al.},
\begin{align}
  \log\E_J\!\left[|\det H|e^{\mu\mathcal I}\right]\simeq \frac{N}{2g^2}(t_R^2-t_I^2)
   +\sum_i\left\{
     \log\sqrt{[V''(z_i)-t_R]^2+t_I^2}
     +\mu\overline{\mathcal I}(z_i)
   \right\}
  \label{eq:supp-sym-Y-weighted-det-average-final}
\end{align}
This corresponds to Eq.~(S-27) of Yamamura \textit{et al.}
The factorization used so far is an assumption; $\E_J[|\det H|e^{\mu\mathcal I}]$
has not been derived rigorously from the averaged ordinary determinant alone.
Moreover, this expression evaluates the Hessian sector at fixed $\bm z$;
combining it with the Fourier part of the fixed-point condition below also
involves the approximation, mentioned earlier, of neglecting correlations with
the fixed-point condition.

Next, we combine the $J$ average of the fixed-point condition with the
evaluation of the Hessian sector.
We introduce $N^{-1}\sum_i z_i^2$ and $N^{-1}\sum_i u_i z_i$, which appear in
the exponent of Eq.~\eqref{eq:supp-sym-Y-annealed-J-average}, as the order
parameters $Q_{zz}$ and $Q_{uz}$, respectively.
Denoting the corresponding conjugate variables by $\widehat Q_{zz}$ and
$\widehat Q_{uz}$, we impose their definitions via delta functions and then
perform the Gaussian integral over $u_i$ at each site.
This procedure is the same as in Sec.~\ref{sec:supp-all-fixed-points}.
At this stage, $Q_{uz}$ and $\widehat Q_{uz}$ are kept as independent
integration variables.
Combining this with Eq.~\eqref{eq:supp-sym-Y-weighted-det-average-final}, we
find that the averaged partition function is, to exponential accuracy at large
$N$,
\begin{align}
  &\E_J[Z_J(0,\mu)] \notag \\
  &\asymp{}
  \int\dd Q_{zz}\,\dd Q_{uz}\,
  \dd\widehat Q_{zz}\,\dd\widehat Q_{uz}
  \,\dd t_R\,\dd t_I\,
  \notag\\
  &\quad \exp\!\Bigg\{N\Bigg[
    -\widehat Q_{zz}Q_{zz}
    +\frac{g^2}{2}Q_{uz}^2
    -\widehat Q_{uz}Q_{uz}
    +\frac{t_R^2-t_I^2}{2g^2}
  \Bigg]\Bigg\}
  \bigl(\mathcal Z_{\mathrm{site}}\bigr)^N
  \label{eq:supp-sym-Y-annealed-full-integral}
\end{align}
where the single-site integral is
\begin{align}
  \mathcal Z_{\mathrm{site}}
  ={}&\frac1{\sqrt{2\pi g^2Q_{zz}}}
  \int_{\phi(\mathbb R)}\dd z\,
  \sqrt{[V''(z)-t_R]^2+t_I^2}\exp\!\left[
    -\frac{[V'(z)+\widehat Q_{uz}z]^2}{2g^2Q_{zz}}
    +\widehat Q_{zz}z^2
    +\mu\overline{\mathcal I}(z)
  \right]
  \label{eq:supp-sym-Y-site-final}
\end{align}
and $\overline{\mathcal I}(z)$ is given by
Eq.~\eqref{eq:supp-sym-Y-local-index-general}.
In Eq.~\eqref{eq:supp-sym-Y-annealed-full-integral}, the terms
$-\widehat Q_{zz}Q_{zz}+g^2Q_{uz}^2/2-\widehat Q_{uz}Q_{uz}$ arise from the order
parameters of the fixed-point constraint and their conjugates, whereas
$(t_R^2-t_I^2)/(2g^2)$ and the Hessian-determinant factor in the single-site
integral arise from Eq.~\eqref{eq:supp-sym-Y-weighted-det-average-final}.

In Eq.~\eqref{eq:supp-sym-Y-annealed-full-integral}, the action depending on the
macroscopic variables appears in the exponent multiplied by $N$. Applying the
saddle-point method as $N\to\infty$, we first obtain
\begin{align}
  &\lim_{N\to\infty}\frac1N\log\E_J[Z_J(0,\mu)]
  \notag\\
  &\simeq \extr_{Q_{zz},Q_{uz},\widehat Q_{zz},\widehat Q_{uz},t_R,t_I}
  \Bigg[
    -\widehat Q_{zz}Q_{zz}
    +\frac{g^2}{2}Q_{uz}^2
    -\widehat Q_{uz}Q_{uz}
    +\frac{t_R^2-t_I^2}{2g^2}
    +\log\mathcal Z_{\mathrm{site}}
  \Bigg]
\end{align}
Here the single-site integral $\mathcal Z_{\mathrm{site}}$ does not depend
explicitly on $Q_{uz}$, so that the saddle-point condition for $Q_{uz}$ is
\begin{align}
  0=g^2Q_{uz}-\widehat Q_{uz},
  \qquad
  \widehat Q_{uz}=g^2Q_{uz}
\end{align}
Only after using this condition do we eliminate $Q_{uz}$:
\begin{align}
  \frac{g^2}{2}Q_{uz}^2-\widehat Q_{uz}Q_{uz}
  =-\frac{\widehat Q_{uz}^{\,2}}{2g^2}
\end{align}
The saddle-point action after elimination is therefore
\begin{align}
  &\lim_{N\to\infty}\frac1N\log\E_J[Z_J(0,\mu)]\simeq
  \extr_{Q_{zz},\widehat Q_{zz},\widehat Q_{uz},t_R,t_I}
  \Bigg[
    -\widehat Q_{zz}Q_{zz}
    -\frac{\widehat Q_{uz}^{\,2}}{2g^2}
    +\frac{t_R^2-t_I^2}{2g^2}
    +\log\mathcal Z_{\mathrm{site}}
  \Bigg]
  \label{eq:supp-sym-Y-grand-potential}
\end{align}
Below, we compare this annealed saddle-point action with our results, first
for all fixed points and then for minima.

We first consider $\mu=0$.
By Eq.~\eqref{eq:supp-sym-Y-zero-zero}, this case counts all stationary points,
that is, all fixed points of the random RNN.
At $\mu=0$, the index weight in $\mathcal Z_{\mathrm{site}}$ vanishes, and the
change of variables $z=\phi(x)$ gives $V'(z)=x$,
$V''(z)=1/\phi'(x)$, and $\dd z=\phi'(x)\dd x$.
The determinant factor therefore transforms as
\begin{align}
  &\dd z\,
  \sqrt{[V''(z)-t_R]^2+t_I^2}=\dd x\,
  \sqrt{[1-t_R\phi'(x)]^2+t_I^2\phi'(x)^2}
  \label{eq:supp-sym-Y-general-factor-x}
\end{align}
Comparing this with the determinant factor in
Eq.~\eqref{eq:supp-one-site-integral} for $\tau=1$, we obtain the correspondence
\begin{align}
  t_R=g^2G_R,
  \qquad
  t_I^2=g^2G_I
  \label{eq:supp-sym-Y-determinant-map}
\end{align}
The order parameters of the fixed-point constraint correspond as
\begin{align}
  Q_{zz}&=Q_\phi,
  &Q_{uz}&=-Q_{\hat x\phi},
  \notag\\
  \widehat Q_{zz}&=\frac{g^2}{2}Q_{\hat x},
  &\widehat Q_{uz}&=-g^2Q_{\hat x\phi}
  \label{eq:supp-sym-Y-order-parameter-map}
\end{align}
Here $Q_{zz}=Q_\phi$ follows from $z_i=\phi(x_i)$.
Since $u_i$, which represents the gradient constraint, and $\hat x_i$, which
represents the original fixed-point constraint, are related by
$u_i=-\hat x_i$, we have $Q_{uz}=-Q_{\hat x\phi}$.
For the conjugate variables, we have used the saddle-point conditions
$\widehat Q_{uz}=g^2Q_{uz}$ and
$\widehat Q_{zz}=g^2(\sum_i u_i^2)/(2N)$.

Indeed, the exponent of the single-site integral becomes
\begin{align}
  &-\frac{[V'(z)+\widehat Q_{uz}z]^2}{2g^2Q_{zz}}
  +\widehat Q_{zz}z^2={}
  -\frac{[x-g^2Q_{\hat x\phi}\phi(x)]^2}{2g^2Q_\phi}
  +\frac{g^2Q_{\hat x}}2\phi(x)^2
  \label{eq:supp-sym-Y-exponent-match}
\end{align}
so that $\mathcal Z_{\mathrm{site}}$ at $\mu=0$ coincides with our $I_{G_I}$.
For the macroscopic action, we likewise obtain
\begin{align}
  &-\widehat Q_{zz}Q_{zz}
  -\frac{\widehat Q_{uz}^{\,2}}{2g^2}
  +\frac{t_R^2-t_I^2}{2g^2}={}
  \frac{g^2}{2}
  \left(G_R^2-Q_{\hat x}Q_\phi-Q_{\hat x\phi}^2\right)
  -\frac12G_I
  \label{eq:supp-sym-Y-global-match}
\end{align}
which is the $\tau=1$ limit of Eq.~\eqref{eq:supp-all-complexity-compact}.
Hence, under the above correspondence of variables, the annealed saddle-point
action for all stationary points obtained at $\mu=0$ coincides with the
annealed saddle-point action for all fixed points obtained in this work.

Next, we take $\mu\to-\infty$ to count minima.
In the finite-$N$ definition, Eq.~\eqref{eq:supp-sym-Y-partition}, only
stationary points with $\mathcal I=0$ survive.
In the Hessian sector of this limit, $t_I\to0$, but $t_I=0$ must not be substituted from the outset: since $t_I$ vanishes as $\mu \to -\infty$, the product $\mu t_I$ can remain finite, as has indeed been reported~\cite{PhysRevX.14.031054}.
Following Yamamura \textit{et al.}, we therefore set, as $\mu\to-\infty$,
\begin{align}
  t_I=-\frac{\pi\lambda}{\mu}+o(|\mu|^{-1}),
  \qquad \lambda\geq0
  \label{eq:supp-sym-Y-minimum-scaled-tI}
\end{align}
and represent by $\lambda$ the order parameter that remains finite as $\mu t_I$. For $V''(z)\neq t_R$, Eq.~\eqref{eq:supp-sym-Y-local-index-general} can be expanded as
\begin{align}
  \overline{\mathcal I}(z)
  ={}&\Theta(t_R-V''(z))
  +\frac{t_I}{\pi}
   \left(\frac{1}{V''(z)-t_R}-\frac{t_R}{g^2}\right)
  +O(t_I^3)
  \label{eq:supp-sym-Y-minimum-index-expansion}
\end{align}
Hence, as $\mu\to-\infty$,
\begin{align}
  &\sqrt{[V''(z)-t_R]^2+t_I^2}\,
   e^{\mu\overline{\mathcal I}(z)}
  \notag\\
  &\qquad\longrightarrow
  \max\!\left\{0,V''(z)-t_R\right\}
  \exp\!\left[
    \lambda\left(\frac{t_R}{g^2}-\frac{1}{V''(z)-t_R}\right)
  \right]
  \label{eq:supp-sym-Y-minimum-factor}
\end{align}

Below, we use the physical branch $V''(z)>t_R$ and consider saddles away from
the singularity at $V''(z)=t_R$.
The single-site integral then becomes
\begin{align}
  \mathcal Z_{\min}
  ={}&\frac1{\sqrt{2\pi g^2Q_{zz}}}
  \int_{\phi(\mathbb R)}\dd z\,
  \max\!\left\{0,V''(z)-t_R\right\}
  \nonumber\\
  &\times
  \exp\!\left[
    -\frac{[V'(z)+\widehat Q_{uz}z]^2}{2g^2Q_{zz}}
    +\widehat Q_{zz}z^2
    -\frac{\lambda}{V''(z)-t_R}
  \right]
  \label{eq:supp-sym-Y-minimum-site}
\end{align}
We denote by $\mathcal S_{\min}^{(\mathrm Y)}$ and $\Sigma_{\min}^{(\mathrm Y)}(g)$,
respectively, the saddle-point action and the complexity of minima obtained by
applying the method of Yamamura \textit{et al.} to the annealed average.
Since $\lambda t_R/g^2$ has been extracted from the single-site integral, we
define
\begin{align}
  \mathcal S_{\min}^{(\mathrm Y)}
  :={}&-\widehat Q_{zz}Q_{zz}
  -\frac{\widehat Q_{uz}^{\,2}}{2g^2}
  +\frac{t_R^2}{2g^2}
  +\frac{\lambda t_R}{g^2}
  +\log\mathcal Z_{\min},
  \nonumber\\
  \Sigma_{\min}^{(\mathrm Y)}(g)
  &\simeq
  \extr_{Q_{zz},\widehat Q_{zz},\widehat Q_{uz},t_R,\lambda}
  \mathcal S_{\min}^{(\mathrm Y)}
  \label{eq:supp-sym-Y-minimum-complexity}
\end{align}
where $\lambda$ is the saddle-point variable after the limit, introduced in
Eq.~\eqref{eq:supp-sym-Y-minimum-scaled-tI}.

Next, we show that our complexity at $\tau = 1$ coincides with $\Sigma_{\min}^{(\mathrm Y)}(g)$.
Substituting $\tau=1$ into Eqs.~\eqref{eq:supp-stable-final-action} and
\eqref{eq:supp-stable-final-one-site}, we obtain
\begin{align}
  \left.\mathcal S_{\st}\right|_{\tau=1}
  ={}&\frac{g^2}{2}
  \left(G_R^2-Q_{\hat x}Q_{\phi}-Q_{\hat x\phi}^2\right)
  -\frac{\lambda_R}{g^2}
  +\log\left.I_{\st}\right|_{\tau=1},
  \label{eq:supp-sym-Y-ede-action-tau1}
\end{align}
\begin{align}
  \left.I_{\st}\right|_{\tau=1}
  ={}&\int_{-\infty}^{\infty}
  \frac{\dd x}{\sqrt{2\pi g^2Q_{\phi}}}
  \max\!\left\{0,1-g^2G_R\phi'(x)\right\}
  \nonumber\\
  &\times\exp\!\Biggl[
  -\frac{[x-g^2Q_{\hat x\phi}\phi(x)]^2}{2g^2Q_{\phi}}
  +\frac{g^2Q_{\hat x}}2\phi(x)^2
  \nonumber\\
  &\qquad
  +\lambda_y\left[g^2G_RO_B(x;g^2G_R)-O_A(x;g^2G_R)\right]
  +\lambda_RO_B(x;g^2G_R)
  \Biggr].
  \label{eq:supp-sym-Y-ede-site-tau1}
\end{align}
The saddle-point conditions obtained by substituting $\tau=1$ into
Eq.~\eqref{eq:supp-stable-final-saddles} read, with
$O_A=O_A(x;g^2G_R)$ and $O_B=O_B(x;g^2G_R)$,
\begin{align}
  Q_{\phi}
  &=\langle\phi(x)^2\rangle_{\st},
  \\
  Q_{\hat x\phi}
  &=\left\langle
       \frac{[x-g^2Q_{\hat x\phi}\phi(x)]\phi(x)}{g^2Q_{\phi}}
     \right\rangle_{\st},
  \\
  Q_{\hat x}
  &=\left\langle
       \frac{[x-g^2Q_{\hat x\phi}\phi(x)]^2}{g^4Q_{\phi}^2}
       -\frac1{g^2Q_{\phi}}
     \right\rangle_{\st},
  \\
  0&=g^2G_R\langle O_B\rangle_{\st}-\langle O_A\rangle_{\st},
  \\
  \frac1{g^2}&=\langle O_B\rangle_{\st},
  \\
  0&=2(g^2G_R\lambda_y+\lambda_R)
      \langle O_AO_B\rangle_{\st}
  \label{eq:supp-sym-Y-ede-two-constraints}
\end{align}
Hence, if $\langle O_AO_B\rangle_{\st}>0$,
\begin{align}
  G_R=\langle O_A\rangle_{\st},
  \qquad
  \lambda_R=-g^2G_R\lambda_y
  \label{eq:supp-sym-Y-ede-zero-multipliers}
\end{align}

We now convert the single-site integral of
Eq.~\eqref{eq:supp-sym-Y-ede-site-tau1} obtained in this work into the $z$
representation via $z=\phi(x)$ and compare it with
Eq.~\eqref{eq:supp-sym-Y-minimum-site}, obtained from the method of Yamamura
\textit{et al.}
First, using Eq.~\eqref{eq:supp-sym-Y-ede-zero-multipliers}, we find that the
terms proportional to $O_B$ in the exponent of the single-site integral cancel,
leaving only $-\lambda_yO_A(x;g^2G_R)$.
Moreover, the $\tau=1$ limit of Eq.~\eqref{eq:supp-y-equals-GR} is
\begin{align}
  y=g^2G_R
  \label{eq:supp-sym-Y-ede-y-GR-tau1}
\end{align}
Hence, our single-site factor can be written as
\begin{align}
  \Theta\!\left(1-g^2G_R\phi'(x)\right)
  \left|1-g^2G_R\phi'(x)\right|
  =\max\!\left\{0,1-g^2G_R\phi'(x)\right\}
  \label{eq:supp-sym-Y-local-factor-match}
\end{align}
Using $\dd z=\phi'(x)\dd x$ and $V''(z)=1/\phi'(x)$ under the assumption
$\phi'(x)>0$ made in this subsection, we find that the integration measure and
the determinant factor on our side become
\begin{align}
  &\dd x\,\max\!\left\{0,1-g^2G_R\phi'(x)\right\}=\dd z\,\max\!\left\{0,V''(z)-g^2G_R\right\}
  \label{eq:supp-sym-Y-local-factor-x}
\end{align}
The same change of variables transforms the exponent as
\begin{align}
  &-\frac{[x-g^2Q_{\hat x\phi}\phi(x)]^2}{2g^2Q_{\phi}}
  +\frac{g^2Q_{\hat x}}2\phi(x)^2
  -\lambda_yO_A(x;g^2G_R)
  \nonumber\\
  &\qquad={}
  -\frac{[V'(z)-g^2Q_{\hat x\phi}z]^2}{2g^2Q_{\phi}}
  +\frac{g^2Q_{\hat x}}2z^2
  -\frac{\lambda_y}{V''(z)-g^2G_R}
\end{align}
Therefore, setting $\lambda=\lambda_y$ in addition to the correspondence of
variables given in Eqs.~\eqref{eq:supp-sym-Y-determinant-map} and
\eqref{eq:supp-sym-Y-order-parameter-map}, we obtain
\begin{align}
  \left.I_{\st}\right|_{\tau=1}=\mathcal Z_{\min}
  \label{eq:supp-sym-Y-ede-tilted-site}
\end{align}
Furthermore, $-\lambda_R/g^2=\lambda_yG_R=\lambda t_R/g^2$, and using
Eq.~\eqref{eq:supp-sym-Y-global-match}, we obtain
\begin{align}
  \left.\mathcal S_{\st}\right|_{\tau=1}
  = \left.\mathcal S_{\min}^{(\mathrm Y)}\right|_{\mathrm{map},\,\lambda=\lambda_y}
  \label{eq:supp-sym-Y-ede-action-difference}
\end{align}
This equality holds at corresponding saddles satisfying
Eq.~\eqref{eq:supp-sym-Y-ede-zero-multipliers}.

Differentiating the Yamamura-type action with respect to $\lambda$ and $t_R$
yields, at a marginal saddle with $\lambda>0$,
$G_R=\langle O_A\rangle_{\st}$ and
$g^2\langle O_B\rangle_{\st}=1$, in agreement with the EDE constraints in
Eq.~\eqref{eq:supp-sym-Y-ede-two-constraints}.
The saddle-point equations for the remaining three $Q$ variables are also
identical, since the single-site integrals coincide.
Therefore, on the corresponding marginal physical branch at $\tau=1$, the
saddle-point actions and saddle-point equations of the two methods coincide,
and
\begin{align}
  \Sigma_{\min}^{(\mathrm Y)}(g)
  =\Sigma_{\st}(g,1)
  \label{eq:supp-sym-Y-min-st-comparison}
\end{align}
This shows that our stable fixed-point complexity is consistent, in the fully
symmetric limit, with the Kac--Rice calculation for the symmetric energy
landscape.
Note, however, that what we have confirmed here is the agreement of the
corresponding marginal saddles; this does not guarantee the selection of the
dominant saddle for all $g$ or the validity of the marginal-stability
assumption, which we check numerically in Sec.~\ref{sec:supp-marginal}.

\section{Direct fixed-point search in finite-size systems}
\label{sec:supp-direct-search}

In this section, we describe the numerical methods used to search directly for
fixed points in finite-size partially symmetric random RNNs and to compare the
number and stability of fixed points with the theoretical results.
For the fixed-point search, we adapted the code released by Stubenrauch
\textit{et al.} on Zenodo~\cite{Stubenrauch2025Zenodo} for their study of
chaotic neural networks~\cite{PhysRevResearch.7.023203}.
We modified the code to handle partially symmetric couplings, sweeps over
$\tau$, multiple system sizes, and the stability classification used here.
Below, we describe the generation of coupling matrices, the initial conditions
and number of searches, the deduplication of fixed points, and the evaluation
of statistics actually adopted in this work.

\subsection{Numerical setup}

For the direct calculations in the main text, we used $\phi(x)=\tanh x$ and
$g=3$, and examined
\begin{align}
  N\in\{8,16,32,64\},
  \qquad
  \tau=-1,-0.9,\ldots,1
  \label{eq:supp-direct-grid}
\end{align}
To track the same disorder realization smoothly along $\tau$, we generated the
coupling matrix from independent symmetric and antisymmetric matrices
$S$ and $A$ as
\begin{align}
  J(\tau)
  =
  \frac{g}{\sqrt N}
  \left(
    \sqrt{\frac{1+\tau}{2}}S
    +\sqrt{\frac{1-\tau}{2}}A
  \right)
  \label{eq:supp-J-generation}
\end{align}
The independent entries $S_{ij}=S_{ji}$ and $A_{ij}=-A_{ji}$ for $i<j$ follow
the standard normal distribution, and we set $J_{ii}=0$. This construction
satisfies Eq.~\eqref{eq:supp-coupling-covariance}.

The number of disorder realizations for each size and the number of initial
conditions per $(J,\tau)$ are listed in Table~\ref{tab:supp-direct-settings}.

\begin{table}[b]
  \caption{Production settings for the direct fixed-point search.}
  \label{tab:supp-direct-settings}
  \begin{ruledtabular}
  \begin{tabular}{rcc}
    $N$ & Disorder realizations & Initial conditions per $(J,\tau)$\\
    \hline
    8  & 200 & $1.2\times10^4$\\
    16 & 60  & $3.0\times10^4$\\
    32 & 20  & $1.2\times10^6$\\
    64 & 10  & $1.25\times10^7$
  \end{tabular}
  \end{ruledtabular}
\end{table}

Each component of the initial conditions was drawn independently from
\begin{align}
  x_i^{(0)}\sim\mathcal N(0,\sigma_0^2),
  \qquad
  \sigma_0\in\{1,10,200\}
  \label{eq:supp-initial-conditions}
\end{align}
cycling evenly through the three scales. For each realization and
initial-condition index, we used random-number sequences independent of $\tau$,
so as not to increase the sampling noise unnecessarily in comparisons across
$\tau$.

\subsection{Fixed-point search and deduplication}

We solved the nonlinear equation
\begin{align}
  \bm F(\bm x)=-\bm x+J\tanh\bm x=\bm0
  \label{eq:supp-direct-root-equation}
\end{align}
by the Levenberg--Marquardt method with the analytic Jacobian
\begin{align}
  \frac{\partial F_i}{\partial x_j}
  =-\delta_{ij}+J_{ij}\operatorname{sech}^2x_j
  \label{eq:supp-direct-root-jacobian}
\end{align}
with a maximum of $2000$ iterations and an internal tolerance of
$10^{-10}$, and accepted only solutions satisfying
\begin{align}
  \|\bm F(\bm x^*)\|_2\leq10^{-8}
  \label{eq:supp-direct-residual}
\end{align}
.

During the search, solutions within a Euclidean distance of $10^{-6}$ were
merged locally. After all search batches were combined, the candidates were
refined once more with the root solver, and solutions within a distance of
$10^{-5}$ were identified as the same fixed point.
Since tanh is odd, $-\bm x^*$ is a solution whenever $\bm x^*$ is; we therefore
explicitly added sign-reversed pairs and counted the origin only once.
Furthermore, using fixed points obtained at adjacent values of $\tau$ for the
same $J$ as initial conditions, we performed continuation once in increasing
and once in decreasing order of $\tau$.
This procedure supplements roots with narrow basins of attraction that are
difficult to capture with random initial conditions alone.

\subsection{Stability classification and evaluation of statistics}

For each fixed point, we computed all eigenvalues of the Jacobian in Eq.~\eqref{eq:supp-jacobian} and, using
\begin{align}
  \alpha_{\max}(\bm x^*)
  :=\max_k\operatorname{Re}\lambda_k(\mathcal J(\bm x^*))
  \label{eq:supp-alpha-max}
\end{align}
classified the fixed point as
\begin{align}
  \text{stable}:&\quad \alpha_{\max}<-10^{-8},
  \nonumber\\
  \text{marginal}:&\quad |\alpha_{\max}|\leq10^{-8},
  \nonumber\\
  \text{unstable}:&\quad \alpha_{\max}>10^{-8}
  \label{eq:supp-stability-classification}
\end{align}
Denoting by $n_{a,s}$ the number of fixed points in sector $s$ for disorder
realization $a=1,\ldots,M$, the finite-$N$ estimator of the annealed complexity
for each sector $s\in\{\mathrm{fp},\mathrm{st}\}$ is
\begin{align}
  \widehat\Sigma_{s,N}
  =
  \frac1N\log\!\left(\frac1M\sum_{a=1}^{M}n_{a,s}\right)
  \label{eq:supp-direct-annealed-complexity}
\end{align}
Errors were evaluated by a delete-one-$J$ jackknife, removing one disorder realization at a time.

For fixed-point observables, we used the fixed-point-weighted pooled mean, which corresponds to the Kac--Rice count,
\begin{align}
  \overline O_{\fp}
  =
  \frac{\sum_a\sum_{\alpha=1}^{n_a}O(\bm x^{a,\alpha})}
  {\sum_an_a}
  \label{eq:supp-pooled-mean}
\end{align}
For each fixed point, we stored the following quantities:
\begin{align}
  Q_{\phi}&=N^{-1}\sum_i\tanh^2x_i,
  &
  q_x&=N^{-1}\sum_ix_i^2,
  &
  q_{x\phi}&=N^{-1}\sum_ix_i\tanh x_i,
  \nonumber\\
  d_1&=N^{-1}\sum_i\operatorname{sech}^{2}x_i,
  &
  d_2&=N^{-1}\sum_i\operatorname{sech}^{4}x_i,
  &
  \alpha_{\max}&=\max_k\operatorname{Re}\lambda_k(\mathcal J).
  \label{eq:supp-direct-saved-observables}
\end{align}
The theoretical order parameters were reconstructed from
\begin{align}
  Q_{\hat x\phi}
  &=
  \frac{\langle x\tanh x\rangle}
  {g^2(1+\tau)Q_{\phi}},
  \\
  Q_{\hat x}Q_{\phi}
  &=
  \frac{\langle x^2\rangle}{g^4Q_{\phi}}
  -\tau(\tau+2)Q_{\hat x\phi}^2-\frac1{g^2},
  \\
  Q_{\hat x}
  &=\frac{\langle x^2\rangle}{g^4Q_{\phi}^2}
  -\frac{\tau(\tau+2)Q_{\hat x\phi}^2+g^{-2}}{Q_{\phi}}
  \label{eq:supp-direct-order-reconstruction}
\end{align}
For $\tau=-1$, the first equation degenerates, so that $Q_{\hat x\phi}$ and
$Q_{\hat x}$ are not reported.

\subsection{Diagnostics of the exhaustiveness of the fixed-point search}

The number of fixed points obtained by direct search may be underestimated owing
to undiscovered roots.
We therefore checked the saturation of the number of roots with increasing
search effort, as well as the dependence on the initial-condition
distributions, $\tau$ continuation, and the deduplication threshold.
In addition, we used the following indicators to diagnose the exhaustiveness of
the search.

Denoting by $h_\alpha$ the hit count, i.e., the number of times the search
converged to fixed point $\alpha$, by $f_1,f_2$ the numbers of roots with
$h_\alpha=1,2$, and by $S_{\mathrm{obs}}$ the number of roots observed in the
direct search, we diagnosed the exhaustiveness of the search using the sample
coverage and the Chao1 estimator of the total number of roots,
\begin{align}
  \widehat C
  &=1-\frac{f_1}{\sum_\alpha h_\alpha},
  \label{eq:supp-sample-coverage}\\
  \widehat S_{\mathrm{Chao1}}
  &=
  \begin{cases}
    S_{\mathrm{obs}}+\dfrac{f_1^2}{2f_2},&f_2>0,\\[2mm]
    S_{\mathrm{obs}}+\dfrac{f_1(f_1-1)}2,&f_2=0
  \end{cases}
  \label{eq:supp-chao1}
\end{align}
Furthermore, we confirmed robustness to changes in the initial-condition
variance $\sigma_0$, the completeness of sign-reversed pairs, and the agreement
between forward and backward $\tau$ continuation.

These diagnostics do not constitute a mathematical proof of complete
enumeration. In particular, in regions where the number of fixed points grows
exponentially, undiscovered roots may still lead to an underestimation of the
complexity. Therefore, at points where the coverage decreases, we required as
an acceptance criterion not only the number of roots but also the stability of
pooled observables such as $Q_{\phi}$ with respect to the search effort.

\bibliographystyle{apsrev4-2}
\bibliography{main}

\end{document}